\documentclass[11pt,a4paper]{article}
\usepackage[a4paper,top=2.6cm,bottom=2.6cm,left=2.7cm,right=2.7cm]{geometry}
\usepackage[T1]{fontenc}
\usepackage{lmodern}
\usepackage{amsmath,amssymb,amsthm,mathtools,bm}
\usepackage{microtype}
\usepackage{booktabs,array,tabularx,multirow,longtable}
\usepackage{graphicx}
\usepackage{tikz}
\usetikzlibrary{arrows.meta,positioning,calc,fit,shapes.geometric,patterns,decorations.pathreplacing}
\usepackage{algorithm,algpseudocode}
\usepackage[numbers,sort&compress]{natbib}
\usepackage{xcolor}
\definecolor{aspblue}{HTML}{2B5D9B}
\definecolor{asporange}{HTML}{D9772E}
\definecolor{aspgreen}{HTML}{3C8C5C}
\definecolor{aspred}{HTML}{B83A3A}
\definecolor{aspgrey}{HTML}{7A7A7A}
\usepackage[colorlinks=true,linkcolor=aspblue,citecolor=aspblue,urlcolor=aspblue]{hyperref}
\usepackage[capitalise,noabbrev]{cleveref}
\makeatletter\providecommand{\theHALG@line}{\thealgorithm.\arabic{ALG@line}}\makeatother
\usepackage{enumitem}
\setlist{itemsep=1pt,topsep=3pt}
\usepackage[labelsep=colon]{caption}
\usepackage{titlesec}
\titleformat{\section}{\normalfont\bfseries}{\thesection.}{0.5em}{}
\titleformat{\subsection}{\normalfont\itshape}{\thesubsection.}{0.5em}{}
\titleformat{\subsubsection}{\normalfont\itshape}{\thesubsubsection.}{0.5em}{}
\titlespacing*{\section}{0pt}{14pt plus 3pt}{6pt}
\titlespacing*{\subsection}{0pt}{10pt plus 2pt}{4pt}
\renewcommand{\thesubsection}{\thesection.\arabic{subsection}}
\theoremstyle{plain}
\newtheorem{theorem}{Theorem}
\newtheorem{proposition}{Proposition}
\newtheorem{lemma}{Lemma}
\newtheorem{corollary}{Corollary}
\theoremstyle{definition}
\newtheorem{definition}{Definition}
\newtheorem{assumption}{Assumption}
\theoremstyle{remark}
\newtheorem{remark}{Remark}
\crefname{assumption}{Assumption}{Assumptions}
\crefname{algorithm}{Algorithm}{Algorithms}

\newcommand{\cL}{\mathcal L}
\newcommand{\cR}{\mathcal R}
\newcommand{\cK}{\mathcal K}
\newcommand{\cD}{\mathcal D}
\newcommand{\cP}{\mathcal P}
\newcommand{\R}{\mathbb R}
\newcommand{\dd}{\,\mathrm d}
\DeclareMathOperator{\diam}{diam}

\DeclareMathOperator{\row}{row}
\DeclareMathOperator{\tr}{tr}

\begin{document}
\begin{center}
{\LARGE Admissible-set physics: certified prediction and\\[4pt] experiment design without model selection}\\[16pt]
{\large Altaf Ahmad Lone$^{a}$, R.\,T.\ Durai Prabhakaran$^{a}$, Xiaoying Zhuang$^{b}$, Timon Rabczuk$^{c,d,*}$}\\[10pt]
{\small\itshape
$^{a}$Department of Mechanical Engineering, Indian Institute of Technology Jammu, Jammu, 181221, India\\
$^{b}$Institute of Photonics, Department of Mathematics and Physics, Leibniz Universit\"at Hannover, Hannover, Germany\\
$^{c}$Fudan University, Shanghai, China\\
$^{d}$Institute of Structural Mechanics, Bauhaus-Universit\"at Weimar, Weimar, 99423, Germany}
\end{center}
\renewcommand{\thefootnote}{\fnsymbol{footnote}}
\footnotetext[1]{Corresponding author. \emph{Email address:} timon.rabczuk@uni-weimar.de (Timon Rabczuk)}
\renewcommand{\thefootnote}{\arabic{footnote}}

\vspace{4pt}\noindent\rule{\textwidth}{0.4pt}
\noindent\textbf{Abstract}\par\smallskip\noindent
Experiments fix the physics of a structure only up to a set of admissible descriptions, yet predictions usually rest on one selected model. We introduce admissible-set physics (ASP), which keeps the set and connects constitutive-set and constitutive-fibre mechanics. The set may hold constitutive laws, material, damage and load fields, prestress, contact and the instrument, treating model-form and parameter uncertainty alike. A prediction is the exact range of a target over all descriptions compatible with the data, bounded by witnesses, which attain values, and certificates, which prove no compatible description goes further; an experiment is valued by the worst-case width it leaves. Two principles of mechanics make certificates computable from few finite element solves: positivity of energy makes the reduced energy jointly concave in material and load, placing witnesses in compatible fields; equilibrium places certificates in equilibrated fields and bounds buckling loads over every hidden degradation field. What is measured decides the rate of certification: for a restrained thermoelastic strip with modulus contrast $\delta$, cold characterisation with $N$ readings certifies the buckling temperature at the algebraic rate $\Theta(\delta^2/N^2)$, whereas $N$ warm compliance readings certify it at the factorial rate $\exp[-2N\log N+O(N)]$, both sharp against adaptive testing. The same principles identify when certified prediction escapes the curse of dimensionality. Eight case studies include hyperelastic laws under up to 160 independent load patches, a contact plate certified over whole material and traction fields, and a perforated plate certified from strain data without identifying its damage. In five the certificate cost is independent of the number of uncertain variables; for hyperelastic laws it is constant over the tested range. Every certified number is independently confirmed.

\par\noindent\rule{\textwidth}{0.4pt}
\vspace{6pt}

\section{Introduction}\label{sec:intro}

A computed structural prediction rests on many modelling decisions: a constitutive law and its parameters, the spatial distribution of stiffness and damage, the applied loads, the supports and the prestress, the contact conditions, and the way an instrument converts a physical response into a number. Experiments rarely fix these decisions. They narrow them to a set of descriptions, all consistent with the governing physics and with the data. The question an engineer must answer before relying on a computation is therefore not which description is correct, but which predictions the available evidence supports, and which experiment would support them better. This paper develops a framework, admissible-set physics (ASP), that answers both questions with certificates. It treats model-form and parameter uncertainty alike, returns certified upper and lower bounds on engineering quantities of interest from a small number of finite element solutions, and connects our earlier constitutive-set and constitutive-fibre mechanics in one formulation. Two principles of mechanics, positivity of energy and equilibrium, are what make the answers computable, and they also identify when certified prediction escapes the curse of dimensionality.

\paragraph{Model selection and its uncertainty.}
The classical route selects a parametric model, calibrates it and reports its prediction, possibly with a posterior distribution over its parameters~\cite{kennedy2001,stuart2010}. Probabilistic uncertainty quantification then propagates the distribution, usually by sampling or surrogate models~\cite{vubac2016,hamdia2015}. Both steps are conditional on the selected model form, they need a prior that the data do not supply, and the cost of sampling grows with the dimension of the uncertain description. A validation statement that holds for one calibrated model, or on average under an assumed prior, is not a statement about the physical system. A statement that holds for every description the evidence admits is.

\paragraph{Set-based descriptions.}
A different line of work describes what is known by a set. Convex models of uncertainty, anti-optimisation and interval finite elements bound structural responses over sets of parameters~\cite{benhaim1990,elishakoff2010,moens2011,faes2020}, and vertex theorems give exact eigenvalue bounds when the matrices depend monotonically on the parameters~\cite{qiu2005}. Optimal uncertainty quantification extremises a quantity of interest over all models and measures consistent with stated information and proves finite-dimensional reductions~\cite{owhadi2013}, and has been carried to nonlinear partial differential equations and experimental design~\cite{mckerns2020}. In approximation theory, optimal recovery and information-based complexity give the smallest worst-case error with which a functional can be estimated from finitely many measurements of an element of a known class~\cite{micchelli1977,traub1988}. Model-free data-driven mechanics replaces the constitutive law by the material data set~\cite{kirchdoerfer2016}. In mechanics, a posteriori output bounds and the error in constitutive relation provide certificates for linear outputs from equilibrated stress fields~\cite{paraschivoiu1997,ladeveze2005}, and validated numerics provides computer-assisted proofs for nonlinear equations~\cite{rump2010,nakao2019}. The classical bounds on the effective moduli of composites rest on the analytic structure of the effective tensor in the phase moduli~\cite{bergman1978,milton2002}.

\paragraph{Experiments near instability.}
Critical loads are the targets for which experiments matter most and are least informative in the usual sense. Since Southwell~\cite{southwell1932}, buckling loads have been estimated by extrapolating subcritical response, and the vibration correlation technique extends this to imperfection-sensitive shells~\cite{abramovich2021,singer1998}. These extrapolations are empirical: they carry no guarantee, and the question of how fast a subcritical test programme can determine a critical load, and how the answer depends on what is measured, has not been posed as a mathematical problem. Goal-oriented optimal experimental design selects experiments for a prediction rather than for parameters~\cite{attia2018}, but within a probabilistic model and for a fixed model form.

\paragraph{Companion work.}
Constitutive-set mechanics (CSM)~\cite{lone2026csm} carries an admissible set of constitutive laws through variational mechanics: the set enters only through the support function of the strain-occupation measure of a mechanical state, so that every state certifies an upper bound on the equilibrium energy. Constitutive-fibre mechanics (CFM)~\cite{lone2026cfm} computes the range of a quantity of interest over the fibre of constitutive functions consistent with a test programme, and identifies the constitutive directions that the tests leave hidden. Both are tied to constitutive uncertainty, and neither has a theory of how fast experiments certify a prediction. ASP connects them: the CSM set energy is its positivity principle applied to constitutive laws, and the CFM hidden directions are its information theory restricted to one constitutive fibre.

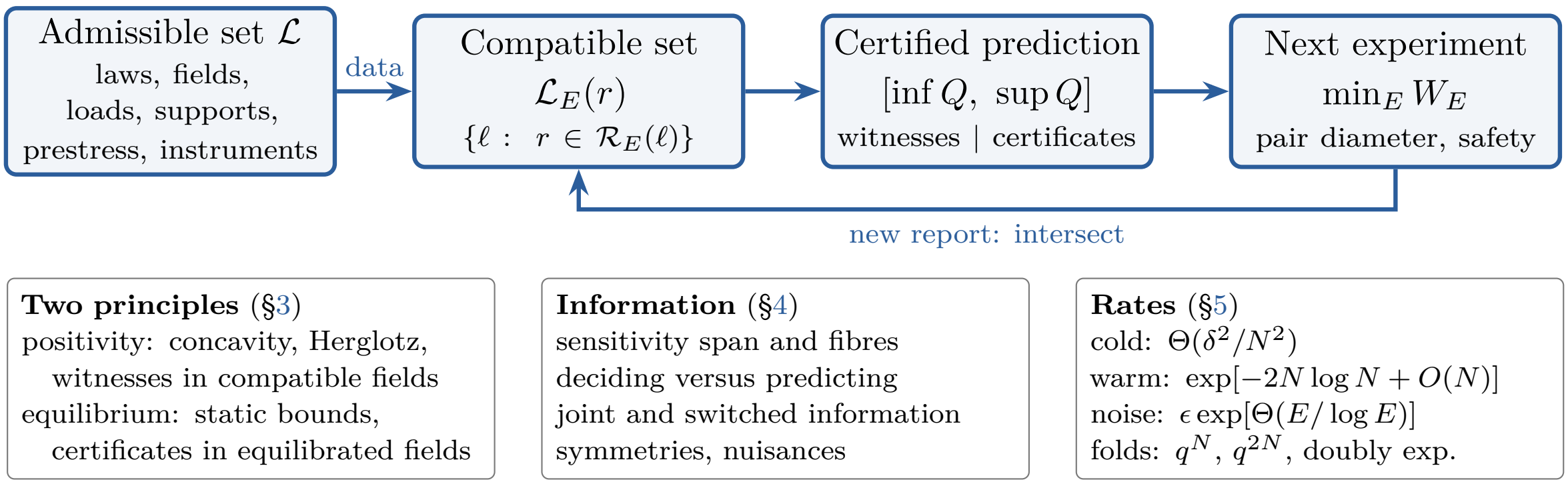
\begin{figure}[t]
\centering
\begin{tikzpicture}[
  box/.style={draw=aspblue, very thick, rounded corners=3pt, fill=aspblue!6, align=center, minimum height=1.5cm, text width=3.05cm, font=\small, inner sep=3pt},
  sub/.style={draw=aspgrey, rounded corners=2pt, fill=white, align=left, text width=4.55cm, minimum height=1.75cm, font=\scriptsize, inner sep=4pt},
  arr/.style={-{Stealth[length=2.6mm]}, very thick, aspblue}]
\node[box] (L) at (1.6,0) {Admissible set $\cL$\\[1pt]{\scriptsize laws, fields, loads, supports,\\[-2pt] prestress, instruments}};
\node[box] (C) at (5.65,0) {Compatible set\\[1pt]$\cL_E(r)$\\[-1pt]{\scriptsize $\{\ell:\ r\in\cR_E(\ell)\}$}};
\node[box] (I) at (9.7,0) {Certified prediction\\[1pt]$[\inf Q,\ \sup Q]$\\[-1pt]{\scriptsize witnesses $|$ certificates}};
\node[box] (E) at (13.75,0) {Next experiment\\[1pt]$\min_E W_E$\\[-1pt]{\scriptsize pair diameter, safety}};
\draw[arr] (L) -- node[above,font=\scriptsize]{data} (C);
\draw[arr] (C) -- (I);
\draw[arr] (I) -- (E);
\draw[arr] (E.south) -- ++(0,-0.4) -| node[pos=0.25,below,font=\scriptsize]{new report: intersect} (C.south);
\node[sub] (T) at (2.4,-2.85) {\textbf{Two principles} (\S\ref{sec:principles})\\ positivity: concavity, Herglotz,\\ \quad witnesses in compatible fields\\ equilibrium: static bounds,\\ \quad certificates in equilibrated fields};
\node[sub] (N) at (7.7,-2.85) {\textbf{Information} (\S\ref{sec:information})\\ sensitivity span and fibres\\ deciding versus predicting\\ joint and switched information\\ symmetries, nuisances};
\node[sub] (Rt) at (13.0,-2.85) {\textbf{Rates} (\S\ref{sec:rates})\\ cold: $\Theta(\delta^2/N^2)$\\ warm: $\exp[-2N\log N+O(N)]$\\ noise: $\epsilon\exp[\Theta(E/\log E)]$\\ folds: $q^N$, $q^{2N}$, doubly exp.};
\end{tikzpicture}
\caption{The ASP loop and the structure of the paper. Descriptions are never selected. The compatible set is carried forward and only its consequence for the target is certified. The lower row lists what makes each arrow computable and the section where it is developed.}
\label{fig:loop}
\end{figure}

\paragraph{The question of this paper.}
We introduce \emph{admissible-set physics} (ASP). The admissible set $\cL$ collects every physical description allowed by physics and data, and it is never reduced to one member. A prediction is the exact range of the target over the compatible descriptions, and each end point carries a \emph{witness}, a compatible description that attains a value, and a \emph{certificate}, a proof that no compatible description goes further. The same objects price an experiment before it is run: its value is the worst-case width of the prediction it would leave. The method is the loop
\[
\text{data}\ \longrightarrow\ \text{admissible set}\ \longrightarrow\ \text{certified prediction}\ \longrightarrow\ \text{next experiment},
\]
closed by mechanics rather than by sampling (\cref{fig:loop}). The admissible set extends the constitutive sets of CSM and CFM to every physical ingredient, including material and damage fields, loads, contact, prestress and the measuring instrument, and the targets extend from energies to displacements, signed readings, critical loads and decisions. Three questions decide whether the loop is useful. The first is the curse of dimensionality: sampling or enumerating an admissible set of many uncertain variables, or of whole fields, is hopeless, so the question is under which mechanics conditions a prediction can be certified at a cost independent of the dimension of the set. The second is which property of an experiment decides how much it can certify, and the third is how fast a target can be certified as readings accumulate.

\paragraph{Contributions.}
The paper makes the following contributions.
\begin{enumerate}[label=\arabic*.,leftmargin=1.5em]
\item \emph{Formulation} (\cref{sec:formulation}). Certified prediction over admissible physics, with witnesses and certificates as dual objects, and the value of an experiment, fixed or adaptive, as the largest target difference between descriptions that it cannot distinguish. CSM and CFM are instances.
\item \emph{Two principles} (\cref{sec:principles}). Positivity of energy makes the reduced energy jointly concave in material and load, makes every collocated compliance a multivariate Herglotz function, and places witnesses in compatible fields; order, corner dominance and the elimination of whole material fields follow. Equilibrium places certificates in equilibrated fields: a static lower bound on the buckling load over every hidden degradation field, which positivity alone cannot give; a signed-stress certificate; and a rule by which a second load case or a symmetry of the specimen makes the unknown damage cancel from the certificate.
\item \emph{Information} (\cref{sec:information}). The objects that decide what an experiment can certify: the span of sensitivities over every mode the admissible set can activate, with sharp reading counts for laminated shells; the separation between deciding a threshold and predicting a value; the growth of the critical mode; symmetries of description and instrument; the non-separability of joint information; and the two channels through which information crosses an active-set switch.
\item \emph{Rates for critical loads} (\cref{sec:rates}). Cold characterisation of a restrained thermoelastic strip certifies its buckling temperature at the algebraic rate $\Theta(\delta^2/N^2)$, whereas warm compliance readings certify it at the factorial rate $\exp[-2N\log N+O(N)]$, sharply and against adaptive testing, with a matching precision floor, a two-dimensional analogue with redistributed prestress, and sharp safe-testing rates for folds.
\item \emph{Methodology and case studies} (\cref{sec:method,sec:cases}). Algorithms for the loop and eight case studies, among them an admissible set of hyperelastic laws under high-dimensional dead loads, a contact plate whose certificate covers every measurable material field and every traction field in a band, and a perforated plate whose buckling load is certified from noisy strain measurements without identifying its damage. \Cref{tab:cases} relates the dimension of each admissible set, from a few variables to infinitely many, to the cost of its certificate and to the mechanics structure that makes the cost independent of the dimension.
\end{enumerate}
The ingredients of these results are classical. The novelty claimed lies in their mechanical content and in the combinations stated with each result; historical priority has not been established by an exhaustive review. Every certified number in \cref{sec:cases} was confirmed by an independent computation, and agreement between computations that share an error source is not counted as confirmation (\cref{app:verification}).

\paragraph{Outline.}
\Cref{sec:formulation} defines admissible and compatible sets, certified predictions and the value of an experiment. \Cref{sec:principles} develops the two principles and the certification mechanisms that follow from them. \Cref{sec:information} treats information and \cref{sec:rates} the rates for critical loads. \Cref{sec:method} collects the algorithms, \cref{sec:cases} presents the case studies, and \cref{sec:discussion,sec:conclusions} discuss scope, open questions and conclusions. Proofs are given in \cref{app:proofs}, model derivations in \cref{app:models} and the verification record in \cref{app:verification}.

\section{Admissible sets and certified prediction}\label{sec:formulation}

This section introduces the objects of ASP in the order in which a mechanics problem supplies them: descriptions, experiments, compatible sets, certified predictions, and the value of an experiment. \Cref{tab:notation} collects the notation.

\subsection{Descriptions and admissible sets}

A \emph{description} $\ell$ specifies everything needed to define a mechanical response: constitutive laws and material fields, loads, supports, prestress and contact conditions, geometry where it is uncertain, and the measurement model. The \emph{admissible set} $\cL$ collects the descriptions allowed by physics: thermodynamic admissibility, positivity and bounds, regularity, symmetry and conservation.

\begin{assumption}[State selection]\label{ass:selection}
Each description determines the mechanical state, or the set of states, on which readings and targets are evaluated: by energy minimisation, stationarity with a stability condition, or an irreversible evolution law. When several states are admissible and the selection rule is itself uncertain, the state is included in the description.
\end{assumption}

\Cref{ass:selection} is the only structural assumption at this level. It makes the response a function of the description, possibly multivalued and possibly history dependent. Examples below include a modulus field $\mu\in L^\infty(\Omega)$ with $|\mu-1|\le\delta$ that scales both bending and membrane stiffness, a laminate described by its extension, coupling and bending matrices, a set of hyperelastic strain-energy densities together with the amplitudes of many dead-load patches, a degradation field together with the membrane stress it carries, and the bulk and surface coefficients of a flexoelectric beam together with the gain and offset of its voltmeter.

\subsection{Experiments, reports and compatible sets}

An experiment $E$ maps a description to a set of possible reports $\cR_E(\ell)$. The set contains every report the experiment can produce under $\ell$ when all allowed measurement errors and nuisance parameters vary. A report $r$ is observed. The target is a scalar functional $Q(\ell)$ of the selected state.

\begin{definition}[Compatible set and certified prediction]\label{def:compatible}
The compatible set of an observed report $r$ is $\cL_E(r)=\{\ell\in\cL:\ r\in\cR_E(\ell)\}$. The certified prediction is the smallest interval containing every compatible value,
\[
I_E(r)=\Bigl[\inf_{\ell\in\cL_E(r)}Q(\ell),\ \sup_{\ell\in\cL_E(r)}Q(\ell)\Bigr].
\]
A \emph{witness} is a compatible description, whose value lies in $I_E(r)$. A \emph{certificate} is a proven bound $Q(\ell)\le U$ (or $\ge L$) for all $\ell\in\cL_E(r)$.
\end{definition}

\begin{proposition}[Two-sided enclosure]\label{prop:enclosure}
Let $\ell_1,\ell_2$ be witnesses, and let $L\le Q\le U$ be certificates on $\cL_E(r)$. Then
\[
[\,Q(\ell_1)\wedge Q(\ell_2),\ Q(\ell_1)\vee Q(\ell_2)\,]\ \subseteq\ I_E(r)\ \subseteq\ [L,U].
\]
The gap $U-\max Q(\ell_i)$ (and $\min Q(\ell_i)-L$) bounds the error of each certificate.
\end{proposition}
\begin{proof}
The inner inclusion follows because each witness is compatible. The outer inclusion holds because the certificates hold for every compatible description.
\end{proof}

\Cref{prop:enclosure} is elementary, but it fixes the discipline of the method. An optimiser over $\cL$ that returns only feasible iterates produces witnesses and never bounds. A certificate is credible only when witnesses show it is not loose. Throughout the paper both are reported.

\begin{remark}[Refutation]
If $\cL_E(r)=\varnothing$, no admissible description explains the data. This is an output of the method: the declared admissible set is refuted. It is detected by a certificate of infeasibility, never by the failure of an optimiser.
\end{remark}

\subsection{The value of an experiment}

\begin{theorem}[Value of an experiment~\cite{micchelli1977,traub1988}]\label{thm:value}
The worst-case width left by experiment $E$ is
\[
W_E:=\sup_{r}\diam I_E(r)=\sup\bigl\{|Q(\ell_1)-Q(\ell_2)|:\ \ell_1,\ell_2\in\cL,\ \cR_E(\ell_1)\cap\cR_E(\ell_2)\neq\varnothing\bigr\}.
\]
The smallest worst-case error achievable by any estimate built from the report is $W_E/2$, attained by the midpoint of $I_E(r)$.
\end{theorem}
\begin{proof}
If $\ell_1,\ell_2$ can produce a common report $r$, both lie in $\cL_E(r)$, so $|Q(\ell_1)-Q(\ell_2)|\le\diam I_E(r)\le W_E$. Conversely, the diameter of each $I_E(r)$ is the supremum of $|Q(\ell_1)-Q(\ell_2)|$ over pairs in $\cL_E(r)$, and such pairs share the report $r$.

For the radius, the midpoint estimate errs by at most $\tfrac12\diam I_E(r)$. Conversely, any estimate $\hat Q(r)$ errs by at least half the separation of a pair sharing $r$.
\end{proof}

\Cref{thm:value} makes the value of an experiment a property of \emph{pairs} of descriptions. An experiment is valuable exactly when it separates descriptions whose predictions differ. A single computed scenario cannot reveal this; a pair always can.

\paragraph{Adaptive experiments.}
Experiments are often chosen sequentially. A policy $\pi$ chooses experiment $E_k$ from the reports $r_1,\dots,r_{k-1}$, and stops after at most $N$ steps. A description $\ell$ together with a policy produces a set of possible report traces. The adaptive worst-case width is
\[
W_N^{\rm ad}=\inf_{\pi}\ \sup_{\ell\in\cL}\ \sup_{\tau}\ \diam\{Q(\ell'):\ \ell'\in\cL\ \text{can produce the trace}\ \tau\ \text{under}\ \pi\},
\]
where $\tau$ ranges over the traces $\ell$ can produce under $\pi$. Fixed designs are the policies that ignore the reports, so $W_N^{\rm ad}\le W_N^{\rm fixed}$.

\begin{lemma}[Indistinguishable pairs]\label{lem:pairs}
Suppose that for every policy $\pi$ there are $\ell_1,\ell_2\in\cL$ and a trace $\tau$ that both can produce under $\pi$, with $|Q(\ell_1)-Q(\ell_2)|\ge w$. Then $W_N^{\rm ad}\ge w$.

The hypothesis holds in particular if there is a reference $\ell_1$, fixed before the policy runs, such that every trace of $\ell_1$ under every policy can also be produced by some $\ell_2$ with $|Q(\ell_1)-Q(\ell_2)|\ge w$.
\end{lemma}
\begin{proof}
Both descriptions lie in the compatible set of the common trace.
\end{proof}

All lower bounds in this paper are proved by \cref{lem:pairs}: an explicit pair of admissible descriptions that the experiment cannot tell apart. For adaptive policies the construction must follow the trace the policy actually produces. This is why the reference description is fixed first and the alternative is built after the policy has run on it.

\begin{remark}[Shared nuisances]\label{rem:nuisance}
A nuisance common to several readings, such as a meter gain, belongs to the joint report set. Removing it from each reading separately enlarges the set of compatible pairs, and with it the width. Conversely, an exact symmetry of the description--instrument pair produces indistinguishable pairs for every policy; see \cref{sec:info-symmetry}.
\end{remark}

\subsection{Constitutive-set and constitutive-fibre mechanics as instances}\label{sec:csm-cfm}

The two earlier methods are the energy-reading case and the tangent case of the formulation above.

\begin{proposition}[CSM]\label{prop:csm}
Let $\ell=\psi$ range over a set $P$ of strain-energy densities. Let the target be the equilibrium energy $Q(\psi)=\inf_z\Pi(z;\psi)$, with $\Pi(z;\psi)=\langle\psi,m(z)\rangle+c(z)$, where $m(z)$ is the strain-occupation measure of the kinematically admissible state $z$. Then for every state $z$,
\[
\sup_{\psi\in P}Q(\psi)\ \le\ \sigma_P(m(z))+c(z),\qquad \sigma_P(m)=\sup_{\psi\in P}\langle\psi,m\rangle .
\]
If $P$ is convex and compact and $z\mapsto\Pi(z;\psi)$ is convex, equality holds after taking the infimum over $z$.
\end{proposition}
\begin{proof}
For every $\psi\in P$, $Q(\psi)\le\Pi(z;\psi)\le\sigma_P(m(z))+c(z)$. Under the stated hypotheses the function $\Pi$ is convex in $z$ and affine in $\psi$, so Sion's minimax theorem exchanges $\sup_\psi$ and $\inf_z$.
\end{proof}
\noindent Every state is thus a certificate of an upper bound, and the material set enters only through its support function in the directions that states occupy~\cite{lone2026csm}.

\begin{proposition}[CFM]\label{prop:cfm}
Let the readings $M:\cL\to\R^r$ and the target $Q$ be $C^1$ near a compatible description $\ell_0$ in a Banach space of descriptions. Suppose admissible perturbations form a ball of radius $\rho$, and the reports are exact. Then the compatible width satisfies
\[
\diam I=2\rho\ \sup\{\langle dQ(\ell_0),h\rangle:\ \|h\|\le1,\ dM(\ell_0)h=0\}+o(\rho).
\]
\end{proposition}
\begin{proof}
The linearised compatible set is $\ell_0+(\ker dM(\ell_0)\cap\rho B)$. The target varies on it by the stated support value, and the remainder is $o(\rho)$ by differentiability, together with a surjectivity argument on a complement of the kernel.
\end{proof}
\noindent The hidden directions of CFM are those in $\ker dM$ on which $dQ$ does not vanish~\cite{lone2026cfm}.

\Cref{prop:cfm} is local. \Cref{sec:information} shows that, for critical loads, the local picture can be misleading: second-order effects and changes of the critical mode decide the width.

\begin{table}[t]
\centering\small
\caption{Principal notation. Symbols whose meaning is local to a section are listed with that section.}\label{tab:notation}
\begin{tabularx}{\textwidth}{>{\raggedright\arraybackslash}p{2.9cm}X>{\raggedright\arraybackslash}p{2.1cm}}
\toprule
Symbol & Meaning & Where\\
\midrule
$\cL$, $\ell$ & admissible set of physical descriptions; a description & throughout\\
$E$, $\cR_E(\ell)$, $r$ & experiment; set of reports it can produce under $\ell$; observed report & throughout\\
$\cL_E(r)$, $I_E(r)$ & compatible set; certified prediction interval & throughout\\
$Q$ & target functional (energy, displacement, critical load, verdict) & throughout\\
$W_E$, $W_N$ & worst-case width of an experiment; after $N$ readings (fixed or adaptive) & throughout\\
$p$, $t$, $\lambda$ & material coefficients; load amplitudes; load factor & \S\ref{sec:positivity}\\
$\Phi$, $C$ & reduced (minimised) energy; collocated compliance & \S\ref{sec:positivity}, \S\ref{sec:rates}\\
$a$, $N$, $g$ & bending modulus; membrane prestress (compression positive); degradation field & \S\ref{sec:equilibrium}, \S\ref{sec:case-kirsch}\\
$h$, $\chi$ & barrier function; stress-to-stiffness ratio & \S\ref{sec:equilibrium}\\
$\mu$, $a=1/\mu$, $\delta$ & modulus field; reciprocal modulus; pointwise contrast & \S\ref{sec:information}, \S\ref{sec:rates}\\
$N$ & number of readings & \S\ref{sec:information}, \S\ref{sec:rates}\\
$K_E$, $K_G$ & elastic (bending) and geometric stiffness of a stability pencil & \S\ref{sec:information}--\S\ref{sec:rates}\\
$s_j$, $w_j$, $P_j$ & inverse poles; spectral weights; $j$-th critical load & \S\ref{sec:rates}\\
$\sigma_D$ & support function of a set $D$ & \S\ref{sec:information}\\
$q$, $m$, $M$ & curvature ratio $1-m/M$; curvature bounds of a fold & \S\ref{sec:rates-fold}\\
\bottomrule
\end{tabularx}
\end{table}

\section{Two principles: positivity and equilibrium}\label{sec:principles}

The admissible set is typically high- or infinite-dimensional: a modulus per element, a function per material point, a load per boundary patch. Sampling or enumerating it is hopeless, and an optimiser over the set produces witnesses but never bounds (\cref{prop:enclosure}). Every certificate in this paper derives from two principles of mechanics. Positivity of the energy makes the reduced energy concave in the material and the load, places witnesses in compatible displacement fields and yields order, analyticity in the load and the elimination of whole material fields (\cref{sec:positivity,sec:consequences}). Equilibrium places certificates in equilibrated stress fields and yields lower bounds that positivity alone cannot give, in particular for buckling over hidden degradation (\cref{sec:equilibrium}). \Cref{tab:mechanisms} at the end of the section lists the resulting mechanisms, the principle behind each and its cost.

\subsection{Positivity of energy}\label{sec:positivity}

Let $V$ be a real Hilbert space of displacements, let $K_1,\dots,K_n$ be positive semidefinite forms on $V$ with $\sum_kK_k$ positive definite, let $G$ be a symmetric form (the geometric stiffness of a prestress), and let $f_1,\dots,f_m\in V^*$ be load patterns. For material coefficients $p\in\R^n_{\ge0}$, a load factor $\lambda$ and load amplitudes $t\in\R^m$, put $K(p)=\sum_kp_kK_k$, $A(p,\lambda)=K(p)-\lambda G$ and $f(t)=\sum_jt_jf_j$. Let $\cK\subseteq V$ be a closed convex set of kinematically admissible states; $\cK=V$ without unilateral constraints, and $\cK$ is a translated cone for contact. The potential energy
\[
\Pi(u;p,\lambda,t)=\tfrac12\,u^{\mathsf T}A(p,\lambda)u-f(t)^{\mathsf T}u
\]
is affine in $(p,\lambda,t)$ for every fixed state $u$. This single observation is the source of the structure below.

\begin{proposition}[Reduced energy]\label{prop:reduced}
Let $\cD$ be the set of $(p,\lambda)$ with $A(p,\lambda)$ positive definite on $V$, and let $\Phi(p,\lambda,t)=\inf_{u\in\cK}\Pi(u;p,\lambda,t)$. Then:
\begin{enumerate}[label=(\roman*)]
\item $\Phi$ is jointly concave on $\cD\times\R^m$;
\item $\Phi$ is nondecreasing in every $p_k$;
\item at a point where the minimiser $u_*$ is unique, $\partial\Phi/\partial p_k=\tfrac12u_*^{\mathsf T}K_ku_*$, $\partial\Phi/\partial\lambda=-\tfrac12u_*^{\mathsf T}Gu_*$ and $\partial\Phi/\partial t_j=-f_j^{\mathsf T}u_*$.
\end{enumerate}
The same holds at finite strain for $\Pi(u;c,t)=\sum_kc_k\int W_k(\nabla u)-f(t)^{\mathsf T}u$ with nonnegative densities $W_k$, provided $\Phi$ is taken as the global minimum over $u$.
\end{proposition}
\begin{proof}
For fixed $u$, $\Pi$ is affine in the parameters, and an infimum of affine functions is concave. Since $u^{\mathsf T}K_ku\ge0$ (or $W_k\ge0$), $\Pi$ is nondecreasing in each $p_k$ (or $c_k$) for every $u$, and so is the infimum. Part (iii) is Danskin's theorem~\cite{danskin1967}.
\end{proof}

Part (iii) says that every sensitivity of the reduced energy is an \emph{occupation measure}: the energy that a material element, a constitutive basis function or a load pattern carries in the equilibrium state. This is the support-function structure of CSM~\cite{lone2026csm} and the representer structure of CFM~\cite{lone2026cfm}, and in \cref{sec:information} the same measures decide which targets an experiment determines. Without constraints, positivity gives more than concavity.

\begin{theorem}[Herglotz structure]\label{thm:herglotz}
Let $\cK=V$, let $G$ be positive semidefinite, and let $C(p,\lambda)=f^{\mathsf T}A(p,\lambda)^{-1}f$ for a fixed load $f$. Then $C$ extends analytically to the product domain $\{\operatorname{Im}p_k>0\ \text{for all }k,\ \operatorname{Im}\lambda<0\}$, on which $\operatorname{Im}C\le0$; $-C$ is therefore a Herglotz function of the material coefficients and of $-\lambda$. It is homogeneous of degree $-1$ in $(p,\lambda)$. In particular, $\lambda\mapsto C(p,\lambda)$ is a Stieltjes function whose poles are the critical loads, and at $\lambda=0$ the negative compliance is a Herglotz function of the moduli.
\end{theorem}
\begin{proof}
On the product domain, $\operatorname{Im}A=\sum_k(\operatorname{Im}p_k)K_k+|\operatorname{Im}\lambda|G\succeq(\min_k\operatorname{Im}p_k)\sum_kK_k\succ0$, so $y^*Ay$ has positive imaginary part for $y\ne0$ and $A$ is invertible. With $f=Ay$, $f^{\mathsf T}A^{-1}f=y^{\mathsf T}Ay$ for the complex-symmetric $A$, and its conjugate form gives $\operatorname{Im}C=-y^*(\operatorname{Im}A)\,y\le0$. Homogeneity is immediate.
\end{proof}

The Stieltjes representation in the load factor is the basis of the warm readings of \cref{sec:rates}; with a signed prestress the representation persists with positive weights and poles of both signs. The material slice is the analytic structure from which Bergman and Milton derived bounds on the effective moduli of composites from partial information~\cite{bergman1978,milton2002}. ASP thus uses the same positivity on both slices: classical composite bounds are its material slice and the rates for critical loads are its load slice. Positivity also fixes where witnesses and certificates live.

\begin{proposition}[Witnesses, certificates and critical loads]\label{prop:wc}
Let $(p,\lambda)\in\cD$ and $c\in\R$.
\begin{enumerate}[label=(\roman*)]
\item $C(p,\lambda)\le c$ if and only if $\begin{pmatrix}A(p,\lambda)&f\\ f^{\mathsf T}&c\end{pmatrix}\succeq0$, a linear matrix inequality in $(p,\lambda,c)$.
\item $C(p,\lambda)\ge c$ if and only if $2f^{\mathsf T}u-u^{\mathsf T}A(p,\lambda)u\ge c$ for some $u\in V$; for fixed $u$ the left side is affine in $(p,\lambda)$.
\item The critical load $\lambda_{\rm cr}(p)=\inf\{u^{\mathsf T}K(p)u/u^{\mathsf T}Gu:\ u^{\mathsf T}Gu>0\}$ is concave in $p$, and each superlevel set $\{p:\ \lambda_{\rm cr}(p)\ge\lambda\}=\{p:\ A(p,\lambda)\succeq0\}$ is a linear matrix inequality.
\end{enumerate}
\end{proposition}
\begin{proof}
(i) is the Schur complement. (ii) follows from $C=\sup_u(2f^{\mathsf T}u-u^{\mathsf T}Au)$, attained at $u=A^{-1}f$. In (iii) each quotient is affine in $p$, and an infimum of affine functions is concave; the superlevel description restates positivity of the pencil.
\end{proof}

Part (ii) is a compatible displacement acting as a witness. Part (i) is the algebraic form of the complementary energy: for $K(p)=\sum_ep_eB_e^{\mathsf T}D_eB_e$,
\[
C(p)=\min\Bigl\{\textstyle\sum_ep_e^{-1}\sigma_e^{\mathsf T}D_e^{-1}\sigma_e:\ \sum_eB_e^{\mathsf T}\sigma_e=f\Bigr\},
\]
so that an upper bound is an equilibrated stress~\cite{paraschivoiu1997,ladeveze2005}. We use the slogan that \emph{witnesses live in compatible fields and certificates in equilibrated fields}; it is the organising principle of this section, of the contact certificate below and of the static theorem of \cref{sec:equilibrium}.

\subsection{Consequences: order, field elimination and the type of the reading}\label{sec:consequences}

\paragraph{Order.}
The cheapest structure is order: if the target is monotone in the description, the extremes sit at the ends of the compatible set.

\begin{proposition}[Corner principle]\label{prop:corner}
Let $\cL$ carry a partial order, let $Q$ be isotone, and let the compatible set be the order interval $[\ell_-,\ell_+]$. Then $I=[Q(\ell_-),Q(\ell_+)]$, and both endpoints are attained.
\end{proposition}

The proposition is trivial; the work lies in proving order. The adjoint provides the proof.

\begin{lemma}[Adjoint sign]\label{lem:adjoint}
Let $u(a)$ solve $F(u,a)=0$ with $\partial_uF$ invertible along a path in parameter space, and let $Q=q^{\mathsf T}u$. Then
\[
\partial_{a_j}Q=-z^{\mathsf T}\partial_{a_j}F(u,a),\qquad (\partial_uF)^{\mathsf T}z=q .
\]
If this expression has a certified sign for all $a$ in a box, $Q$ is monotone in $a_j$ on the box.
\end{lemma}
\begin{proof}
Differentiate $F(u(a),a)=0$ to get $\partial_uF\,\partial_{a_j}u=-\partial_{a_j}F$, and pair with $z$.
\end{proof}

For energy readings the sign is supplied by positivity: by \cref{prop:reduced} the compliance is antitone in every stiffness coefficient and the minimised energy is isotone, with no computation. For other readings it must be certified, at finite strain along the selected branch (\cref{sec:case-stvk}).

\paragraph{Irreversible histories.}
For unilateral or damaging networks whose incremental problem is a linear complementarity problem with a Z-matrix (cooperative interaction), the least solution is isotone in the data~\cite{cottle1972}. Applying this increment by increment shows that the two corner histories enclose every history of every description in an order interval. This holds over the whole irreversible loading path, at the cost of two history computations.

\paragraph{Order near the extreme.}
Order is often present only near the extremal description. A quadratic comparison then suffices.

\begin{theorem}[Corner dominance]\label{thm:dominance}
Let $x=0$ be a candidate maximiser of $Q$ on the box $0\le x_j\le d_j$, $d_j>0$. Suppose a certified comparison
\[
Q(x)-Q(0)\le -c^{\mathsf T}x+x^{\mathsf T}Mx
\]
holds on the box, with $c_j>0$ and $M=M^{\mathsf T}$. Let $D=\operatorname{diag}(c_j/d_j)$. If $\lambda_{\max}(D^{-1/2}MD^{-1/2})<1$, then $x=0$ is the strict global maximiser on the box.
\end{theorem}
\begin{proof}
Let $\lambda=\max\{0,\lambda_{\max}(D^{-1/2}MD^{-1/2})\}<1$. For feasible $x$,
\[
x^{\mathsf T}Mx\le\lambda\, x^{\mathsf T}Dx=\lambda\sum_jc_jx_j^2/d_j\le\lambda\, c^{\mathsf T}x,
\]
because $0\le x_j\le d_j$. The comparison is then at most $-(1-\lambda)c^{\mathsf T}x<0$ for every nonzero feasible $x$.
\end{proof}

For a linear reciprocal system the comparison follows from the resolvent identity with the trial state and its adjoint. Its first-order part is the adjoint sign and its second-order part is a mutual-compliance term. \Cref{sec:case-contact} uses the same comparison for the load variables of a contact plate.

\begin{remark}[Where order breaks]\label{rem:shielding}
Order fails when one uncertain ingredient feeds two competing mechanisms. The prototype is \emph{shielding}, a positive off-diagonal interaction by which softening one region unloads another. In unilateral damage networks with shielding, exact certification encodes combinatorial problems, and for the elastic redistribution kernel, whose angular mean vanishes, positive integrable certificates of an onset load cease to exist. The same dichotomy between cooperative and competing mechanisms reappears in thermal buckling (\cref{thm:redistribution}), in bulk stability at finite strain (\cref{thm:bulk}) and in the switch effects of the contact plate (\cref{sec:case-contact}).
\end{remark}

\paragraph{Elimination of material fields.}
Many certificates have the form $Q(\mu)\le B(\mu;\xi)$, valid for every material field $\mu$. Here $\xi$ is a witness: a trial displacement, an equilibrated stress or a test mode. If the dependence of $B$ on $\mu$ is \emph{pointwise} and convex, the field can be eliminated without any parametrisation.

\begin{theorem}[Box and fixed-mean support]\label{thm:support}
Let $\Omega$ carry a finite nonatomic measure, $a<b$, and let $h(x,s)$ be measurable in $x$, and convex and continuous in $s\in[a,b]$, with integrable endpoint values. Then
\[
\sup_{a\le\mu\le b}\int_\Omega h(x,\mu(x))\dd x=\int_\Omega\max\{h(x,a),h(x,b)\}\dd x .
\]
With a prescribed mean, the supremum is attained by a threshold choice: $\mu=b$ on the set where the secant slope $[h(x,b)-h(x,a)]/(b-a)$ is largest, and $\mu=a$ elsewhere. In particular, for $|m|\le\delta$ with $\int m=0$,
\[
\sup_m\int_\Omega m\,g\dd x=\delta\,\inf_{\beta\in\R}\int_\Omega|g-\beta|\dd x,
\]
attained at a median $\beta$ of $g$.
\end{theorem}
\begin{proof}
For $s\in[a,b]$ convexity gives $h(x,s)\le\frac{b-s}{b-a}h(x,a)+\frac{s-a}{b-a}h(x,b)$. The chord is affine in $s$, and its pointwise maximum over $[a,b]$ is at an endpoint, where it is exact. This proves the first identity.

With a mean constraint $\int\mu=\bar\mu$, maximise the chord minus $\beta(\mu-\bar\mu)$. Pointwise, the endpoint $b$ is optimal where the secant slope exceeds $\beta$. Choosing $\beta$ as a quantile of the slope distribution, and filling part of the tie set (possible by nonatomicity), meets the constraint and maximises the integral. The last formula is the case $h=mg$, linear in $m$, for which $\beta$ is a median of $g$.
\end{proof}

The fixed-mean statement is the bathtub principle~\cite{liebloss2001}. Its role here is to turn any witness that is pointwise convex in the material into a certificate over \emph{every measurable field} in the class. No discretisation of the field is needed and no parameter count enters. Pointwise convexity is not an accident: a certificate built from an equilibrated stress $\Sigma$ enters through the complementary energy $\int\mu^{-1}|\Sigma|^2_{C_0^{-1}}$, convex in $\mu$, and a witness built from a compatible displacement $H$ through $\int\mu|e(H)|^2_{C_0}$, affine in $\mu$.

\paragraph{Contact: a compatible witness and an equilibrated certificate together.}
The prime example is unilateral contact. Let $u$ solve a linear elastic contact problem with stiffness $C$, load $f$, normal trace $T$, gap $g$ and reaction $\lambda_c\ge0$, complementary to $Tu+g\ge0$. Let $q$ be a linear reading.

\begin{proposition}[Reflected-load contact bound]\label{prop:contact}
Let $t>0$. Let $H$ be kinematically admissible with $TH+tg\ge0$, and let $\xi\ge0$ be complementary to $TH+tg$. Let $\Sigma$ be a stress field equilibrating $tf+q+T^*\xi$. Then
\[
q(u)\le B_C:=\frac{1}{4t}\Bigl[\|\Sigma\|^2_{C^{-1}}+\|e(H)\|^2_C-2(tf-q)(H)+2t\langle\xi,g\rangle\Bigr],
\]
with the exact identity
\[
4t\,\bigl(B_C-q(u)\bigr)=\|\Sigma-Ce(2tu-H)\|^2_{C^{-1}}+4t\langle\lambda_c,TH+tg\rangle+4t\langle\xi,Tu+g\rangle .
\]
\end{proposition}
\begin{proof}
Expand $\|\Sigma-Ce(2tu-H)\|^2_{C^{-1}}$. Test the equilibrium of $\Sigma$ with $2tu-H$. Test the equilibrium of the contact solution, $\langle Ce(u),e(v)\rangle=f(v)+\langle\lambda_c,Tv\rangle$, with $u$ and $H$. Then use $\langle\lambda_c,Tu\rangle=-\langle\lambda_c,g\rangle$ and $\langle\xi,TH\rangle=-t\langle\xi,g\rangle$. All three terms on the right are nonnegative, which proves the bound.
\end{proof}

The bound pairs an equilibrated field $\Sigma$ with a compatible field $H$, exactly as \cref{prop:wc} pairs its two sides, and it requires no assumption on the active contact set, which may differ across the admissible set. With $C=\mu C_0$ and witnesses $(H,\Sigma,\xi)$ independent of $\mu$, the material enters pointwise through
\[
\frac{S_\Sigma(x)}{\mu(x)}+\mu(x)A_H(x),\qquad S_\Sigma=|\Sigma|^2_{C_0^{-1}}\ge0,\quad A_H=|e(H)|^2_{C_0}\ge0,
\]
which is convex in $\mu$.

\begin{corollary}[Contact certificate over every field]\label{cor:contact}
Under the hypotheses of \cref{prop:contact}, $\sup_{a\le\mu\le b}q(u_\mu)$ is bounded by the value of $B_C$ with $S_\Sigma/\mu+\mu A_H$ replaced pointwise by $\max\{S_\Sigma/a+aA_H,\ S_\Sigma/b+bA_H\}$. With a mean constraint, it is bounded by the threshold rule of \cref{thm:support}.
\end{corollary}

\paragraph{What the reading permits.}
For energy readings one end point of the certified interval is at a corner, by \cref{prop:reduced}, and the other is a concave maximisation, a convex problem, whose optimiser may be an interior material. Critical loads of pencils with fixed prestress share this structure by \cref{prop:wc}(iii): the upper end point is a convex feasibility problem and the lower end point over a polytope is attained at a vertex. Signed readings and redistributed prestress break it, and correlated certificates repair it. When the geometric stiffness also depends affinely on the description, concavity weakens to quasi-concavity, which still suffices.

\begin{proposition}[Quasi-concavity~\cite{boyd1994}]\label{prop:quasiconcave}
For a stability pencil $K_E(\ell)-tK_G(\ell)$ with $K_E\succ0$ and both forms affine in $\ell$ on a convex set, the critical load $t_{\rm cr}(\ell)=\sup\{t\ge0:\ K_E(\ell)-tK_G(\ell)\succeq0\}$ is quasi-concave.
\end{proposition}
\begin{proof}
Each superlevel set $\{\ell:\ t_{\rm cr}(\ell)\ge t\}=\{\ell:\ K_E(\ell)-tK_G(\ell)\succeq0\}$ is a linear matrix inequality in $\ell$, hence convex.
\end{proof}

\paragraph{Signed readings.}
A probe $q\neq f$ gives $q^{\mathsf T}K^{-1}f$. By polarisation this is a difference of two compliances at the same $K$. Bounding the two compliances independently discards their correlation, and a sandwich on the response matrix recovers it.

\begin{theorem}[Signed two-port enclosure]\label{thm:twoport}
Let $L\preceq H\preceq U$ bound a symmetric $2\times2$ response matrix, and let $\Delta=U-L$. The sharp interval for $H_{12}$ implied by the sandwich is
\[
\tfrac12(U_{12}+L_{12})\pm\tfrac12\sqrt{\Delta_{11}\Delta_{22}} .
\]
\end{theorem}
\begin{proof}
Every admissible $H$ can be written $H=L+\tfrac12\Delta+\tfrac12\Delta^{1/2}S\Delta^{1/2}$ with $-I\preceq S\preceq I$ on the range of $\Delta$. With $a=\Delta^{1/2}e_1$ and $b=\Delta^{1/2}e_2$, we get $H_{12}=L_{12}+\tfrac12\Delta_{12}+\tfrac12a^{\mathsf T}Sb$ and $|a^{\mathsf T}Sb|\le\|a\|\|b\|=\sqrt{\Delta_{11}\Delta_{22}}$. A symmetric reflection mapping $b/\|b\|$ to $\pm a/\|a\|$ attains both signs.
\end{proof}

\paragraph{Indeterminate thermal prestress.}
Thermal buckling of a restrained body breaks the joint affinity in $(p,\lambda)$: the prestress is redistributed by the same stiffness field that controls bending, so the geometric stiffness depends on the material through an inverse.

Let $C_\mu=\mu C_0$ act on a closed space $\mathcal E$ of compatible in-plane strains, with $\langle x,y\rangle_\mu=\int\mu\,C_0x:y$, and let $\Pi_\mu$ be the $\langle\cdot,\cdot\rangle_\mu$-orthogonal projection onto $\mathcal E$. With free thermal strain $a$ and the strain $b_w$ induced by a test deflection $w$, the geometric form is $G_\mu(w)=\langle(I-\Pi_\mu)a,b_w\rangle_\mu$.

\begin{theorem}[Exact signed redistribution]\label{thm:redistribution}
Put $r_x=(I-\Pi_1)x$ and $F_x(e)=\langle(\mu-1)r_x,e\rangle_1$ for $e\in\mathcal E$, and let $A_\mu:\mathcal E\to\mathcal E^*$ be the compatible membrane operator. Then
\[
\langle(I-\Pi_\mu)x,(I-\Pi_\mu)y\rangle_\mu=\langle r_x,r_y\rangle_\mu-\langle F_x,A_\mu^{-1}F_y\rangle .
\]
If $|\mu-1|\le\delta<1$, $X=\|r_x\|_1\|r_y\|_1$ and $Y=\langle r_x,r_y\rangle_1$, the mutual term satisfies
\[
-\frac{\delta^2}{2(1-\delta)}(X-Y)\ \le\ \langle F_x,A_\mu^{-1}F_y\rangle\ \le\ \frac{\delta^2}{2(1-\delta)}(X+Y).
\]
\end{theorem}
\begin{proof}
Since $r_x\perp_1\mathcal E$, the defect $(I-\Pi_\mu)x-r_x$ lies in $\mathcal E$ and solves $A_\mu e=-F_x$. Substituting $(I-\Pi_\mu)x=r_x-A_\mu^{-1}F_x$, and using the equation for $A_\mu^{-1}F_y$, gives the identity.

For the bound, polarise: $4\langle F_x,A_\mu^{-1}F_y\rangle=\|\theta F_x+\theta^{-1}F_y\|^2_{A_\mu^{-1}}-\|\theta F_x-\theta^{-1}F_y\|^2_{A_\mu^{-1}}$. Since $F$ and $r$ are linear, $\theta F_x\pm\theta^{-1}F_y=F_{\theta x\pm\theta^{-1}y}$. The Reuss estimate, obtained by relaxing compatibility in $\|F_z\|^2_{A_\mu^{-1}}=\sup_{e\in\mathcal E}\{2F_z(e)-\langle e,e\rangle_\mu\}$, gives $\|F_z\|^2_{A_\mu^{-1}}\le\int(\mu-1)^2\mu^{-1}|r_z|^2_{C_0}\le\frac{\delta^2}{1-\delta}\|r_z\|_1^2$. Bounding the positive square in this way and dropping the negative one gives $4\langle F_x,A_\mu^{-1}F_y\rangle\le\frac{\delta^2}{1-\delta}(\theta^2\|r_x\|_1^2+\theta^{-2}\|r_y\|_1^2+2Y)$, and minimising over $\theta$ gives the upper bound. The lower bound follows by exchanging the roles of the two squares.
\end{proof}

The bound keeps the alignment $Y$ between thermal and test strains, and it holds whatever the sign of the mutual term. In this precise sense thermal buckling with indeterminate prestress is a \emph{signed} problem: the bending and redistribution channels are correlated through one field. The critical temperature is homogeneous of degree zero in $\mu$, so a common scaling of both channels leaves it unchanged. \Cref{sec:case-plate} turns this into certified intervals.

\paragraph{Nonlinear equilibrium branches.}
At finite strain the pointwise material tangent can be indefinite while the compatible structural tangent remains positive. Certificates must therefore work on compatible fields.

\begin{theorem}[Compatible branch enclosure]\label{thm:branch}
Let $V_h$ be a finite-dimensional compatible displacement space with norm $\|\cdot\|_G$. Suppose that for every admissible $\ell$ the potential $\Pi_\ell$ is twice differentiable, and that a predictor $w_\ell$ satisfies
\[
\|\nabla\Pi_\ell(w_\ell)\|_{G^{-1}}\le\epsilon,\qquad \nabla^2\Pi_\ell(w_\ell+e)\succeq kG\quad\text{for}\ \|e\|_G\le R,\qquad kR>\epsilon .
\]
Then the ball $\{\|u-w_\ell\|_G\le R\}$ contains exactly one stationary point. It is a strict local minimiser, and $\|u_\ell-w_\ell\|_G\le\epsilon/k$. If the hypotheses hold with common constants on a connected admissible set, and the predictor depends continuously on $\ell$, the minimisers form a continuous branch through the anchored nominal equilibrium.
\end{theorem}
\begin{proof}
On the sphere $\|e\|_G=R$, the radial derivative of $\Pi_\ell(w_\ell+e)$ is at least $kR^2-\epsilon R>0$, so the minimum over the closed ball is interior and stationary. Strong convexity on the ball gives uniqueness. Integrating $\nabla\Pi_\ell$ from $w_\ell$ to $u_\ell$ gives $k\|u_\ell-w_\ell\|_G^2\le\epsilon\|u_\ell-w_\ell\|_G$. Continuity follows by passing to limits of bounded local solutions, which the common margin keeps interior.
\end{proof}

\Cref{thm:branch} is validated numerics~\cite{rump2010,nakao2019} on compatible fields. In practice the Hessian margin is certified by a contraction constant $\eta<1$ relative to a reference tangent $K_0$. This gives the sandwich $(1-\eta)K_0\preceq\nabla^2\Pi_\ell\preceq(1+\eta)K_0$ on the enclosure, and with it existence, stability and two-sided bounds on readings and true tangent sensitivities over the whole admissible set (\cref{sec:case-stvk}).

\subsection{Equilibrium}\label{sec:equilibrium}

Positivity gives one side of every interval cheaply: the energy side, the corner side, the side attained by a compatible witness. The other side of a buckling interval asks for a lower bound on the critical load over every hidden degradation field, and positivity cannot supply it. A pointwise bound of the prestress by the bending stiffness is not enough either: a stress field matched pointwise to the bending stiffness but not equilibrated can leave compression in an island surrounded by a fully degraded ring, which decouples the island from its supports and drives the critical load to zero. Equilibrium excludes this. The certificates of this subsection are equilibrated stress fields, in the same sense in which the static theorem of limit analysis certifies a collapse load from below by an equilibrated, admissible stress field~\cite{drucker1952}.

\paragraph{Setting.}
Let $\Omega\subset\R^2$ be a bounded Lipschitz plate domain whose boundary is divided into a supported part $\Gamma_D$, on which the deflection vanishes, and a free part $\Gamma_F$. The bending work satisfies $B(u)\ge\int_\Omega a\,|D^2u|^2$ for a measurable bending modulus $a\ge0$, and the membrane prestress at unit load is a symmetric tensor field $N$, compression positive, with geometric work $G_N(u)=\int_\Omega\nabla u\cdot N\nabla u$. The critical load is $P_{\rm cr}=\inf\{B(u)/G_N(u):\ G_N(u)>0\}$ over deflections $u\in H^2(\Omega)$ with $u=0$ on $\Gamma_D$. A tensor field $T$ is \emph{equilibrated} if $\operatorname{div}T=0$ in $\Omega$ and $Tn=0$ on $\Gamma_F$, in the weak sense. For equilibrated $T$, integration by parts gives
\begin{equation}\label{eq:gibp}
G_T(u)=-\int_\Omega u\,T:D^2u .
\end{equation}

\begin{theorem}[Static lower bound for buckling]\label{thm:static}
Let $N$ be equilibrated with $0\preceq N\preceq\chi aI$ a.e.\ for some $\chi>0$, and let $h>0$ in $\Omega$ satisfy $-N:D^2h\ge\lambda\,h\tr N$ for some $\lambda>0$. Then $B(u)\ge(\lambda/\chi)\,G_N(u)$ for every admissible $u$, so $P_{\rm cr}\ge\lambda/\chi$. If $\Omega$ lies in a disc of radius $R$, the choice $h=\cos(\pi|x-x_0|/2R)$ gives
\[
P_{\rm cr}\ \ge\ \frac{\pi^2}{4R^2\chi}.
\]
The bound holds for every measurable bending modulus $a$, including fields that vanish on sets of positive measure, and for every equilibrated stress in the stated range.
\end{theorem}
\begin{proof}
For equilibrated $N\succeq0$ and $v=u/h$, the ground-state identity
\begin{equation}\label{eq:picone}
G_N(u)=\int_\Omega h^2\,\nabla v\cdot N\nabla v+\int_\Omega\frac{-N:D^2h}{h}\,u^2
\end{equation}
holds, the boundary terms vanishing because $u=0$ on $\Gamma_D$ and $Nn=0$ on $\Gamma_F$. Hence $G_N(u)\ge\lambda\int\tr N\,u^2$. Since every eigenvalue $\nu$ of $N$ lies in $[0,\chi a]$, $\nu^2\le\chi a\nu$ and $|N|_F^2\le\chi a\tr N$. By \eqref{eq:gibp} and the Cauchy--Schwarz inequality,
\[
G_N(u)\le\Bigl(\int a|D^2u|^2\Bigr)^{1/2}\Bigl(\int\frac{|N|_F^2}{a}u^2\Bigr)^{1/2}\le B(u)^{1/2}\Bigl(\chi\int\tr N\,u^2\Bigr)^{1/2}\le B(u)^{1/2}\Bigl(\frac{\chi}{\lambda}G_N(u)\Bigr)^{1/2},
\]
with the convention that the integrand vanishes where $a=0$, where $N=0$. For the disc, $-D^2h\succeq(\pi/2R)^2hI$: the radial curvature gives equality and the tangential curvature uses $\sin t\ge t\cos t$ on $[0,\pi/2]$.
\end{proof}

The ratio $\chi$ measures how far the prestress outruns the bending stiffness pointwise; nothing else about the degradation enters. The general form is sharp: for a plate strip hinged at $x=0,L$ and free at its long edges, with $a=a(y)$ and $N=a(y)\,e_x\otimes e_x$, the stress is equilibrated with $\chi=1$, the barrier $h=\sin(\pi x/L)$ gives $\lambda=(\pi/L)^2$, and $\sin(\pi x/L)$ attains this value, even when some strips are fully degraded. Equilibrium is also what prevents isolated compression.

\begin{lemma}[Virial]\label{lem:virial}
If $N$ is equilibrated in a region $\omega$ and $Nn=0$ on $\partial\omega$, then $\int_\omega N=0$. In particular, an equilibrated compression field $N\succeq0$ that vanishes on a ring around an island vanishes in the island.
\end{lemma}
\begin{proof}
Test $\operatorname{div}N=0$ with the affine fields $x_ie_j$: $\int_\omega N_{ij}=\int_{\partial\omega}x_iN_{jk}n_k=0$. A positive semidefinite tensor with zero integral vanishes a.e.
\end{proof}

The lemma has a second reading: a plate under boundary loads that are not purely compressive carries tensile as well as compressive membrane stress, so the hypothesis $N\succeq0$ of \cref{thm:static} fails for the stress itself. Two devices recover a certificate for signed stress.

\begin{proposition}[Equilibrated majorant]\label{prop:majorant}
If $M$ is equilibrated, $M\succeq N$ and $0\preceq M\preceq\chi aI$, then $P_{\rm cr}(N)\ge\lambda/\chi$ for every barrier $h$ with $-M:D^2h\ge\lambda h\tr M$.
\end{proposition}
\begin{proof}
$G_N\le G_M$, and \cref{thm:static} applies to $M$.
\end{proof}

\begin{theorem}[Signed-stress certificate]\label{thm:signed}
Let $S$ and $H=2S-pN$ be equilibrated, with $H\succeq0$, $S=0$ where $a=0$, and let $h>0$ satisfy
\begin{equation}\label{eq:signedbarrier}
-H:D^2h\ \ge\ \frac{|S|_F^2}{a}\,h\qquad\text{a.e. in }\Omega .
\end{equation}
Then $B(u)\ge p\,G_N(u)$ for every admissible $u$, so $P_{\rm cr}\ge p$. The stress $N$ may have either sign.
\end{theorem}
\begin{proof}
By \eqref{eq:gibp} for $S$ and the inequality $2xy\le x^2+y^2$, $2G_S(u)\le B(u)+\int|S|_F^2u^2/a$. By \eqref{eq:picone} for $H$ and \eqref{eq:signedbarrier}, $G_H(u)\ge\int|S|_F^2u^2/a$. Hence $B(u)\ge2G_S(u)-G_H(u)=pG_N(u)$.
\end{proof}

For a fixed barrier, condition \eqref{eq:signedbarrier} is the pointwise linear matrix inequality
\[
\begin{pmatrix}-H:D^2h & \sqrt h\,s^{\mathsf T}\\ \sqrt h\,s & aI_3\end{pmatrix}\succeq0,\qquad s=(S_{11},S_{22},\sqrt2S_{12}),
\]
affine in $(S,H,p)$ and in $a$: the best certified load over an equilibrated basis is a semidefinite program, and robustness over an admissible set of moduli and stresses is a robust semidefinite program. The certificate needs the stress $N$, which is not observed when the degradation is hidden. When the stiffness loss is a scalar field $g$ that multiplies membrane and bending stiffness alike, measured strain determines $N$ up to that field, and a second load case makes the field cancel.

\begin{corollary}[Reference-load cancellation]\label{cor:reference}
Let a hidden field $0\le g\le1$ scale both stiffnesses, so that $a=kg$ with known $k>0$ and the two membrane states are $N_i=gQ_i$, $i=0,1$, where $Q_i$ are the stresses computed from the measured strains with the intact law. Both $N_0$ and $N_1$ are equilibrated because they are actual stress states. If for some $\beta>0$ and $h>0$
\begin{equation}\label{eq:reference}
Q_0\succeq0,\qquad -Q_0:D^2h\ \ge\ \frac{p}{4\beta k}\,|Q_1+\beta Q_0|_F^2\,h ,
\end{equation}
then $P_{\rm cr}(N_1)\ge p$, for every hidden field $g$, with no lower bound on $g$ and without identifying it.
\end{corollary}
\begin{proof}
Take $S=\tfrac p2(N_1+\beta N_0)$ and $H=2S-pN_1=p\beta N_0$, both equilibrated. Multiplying \eqref{eq:reference} by $p\beta g$ gives \eqref{eq:signedbarrier}, since $|S|_F^2/a=p^2g|Q_1+\beta Q_0|_F^2/(4k)$. Where $g=0$ both sides vanish.
\end{proof}

The rule $S=\tfrac p2(N_1+\beta N_0)$ is not a fixed certificate field; it is an affine rule applied to the actual equilibrated states, which is what lets one barrier serve every hidden field. When the strains are known only within bands, \eqref{eq:reference} is imposed for every pair $(Q_0,Q_1)$ in the bands; for a relative band on $Q_0$ about a positive field and an absolute band on $Q_1$ this reduces to one scalar inequality per point (\cref{app:proofs}). Without the reference load, the same role can be played by a symmetry of the specimen.

\begin{proposition}[Symmetry averaging]\label{prop:average}
Let $\Omega$ and $\Gamma_F$ be invariant under a compact group of rotations and reflections $\{R\}$ with Haar measure $\dd R$. If $T$ is equilibrated, so is $\bar T(x)=\int R^{\mathsf T}T(Rx)R\,\dd R$, and $\bar T$ is invariant. Positive semidefiniteness and every bound $T\preceq\chi aI$ with invariant $a$ are preserved.
\end{proposition}
\begin{proof}
Divergence and normal traction commute with rigid changes of frame, and the constraints are convex.
\end{proof}

On an annular specimen, averaging a measured signed stress over the angle gives an axisymmetric equilibrated field whose positivity follows from radial equilibrium; with angular control of the damage it supplies the positive reference that \cref{cor:reference} needs from a single test (\cref{sec:case-kirsch}).

The three results share one logic. The witness side of a buckling interval is a compatible deflection, cheap and attainable; the certificate side is an equilibrated stress paired with a barrier, uniform over every hidden degradation field, and the data enter only through the equilibrated states they reveal. \Cref{sec:case-kirsch} applies them to a perforated plate.

\begin{table}[t]
\centering\small
\caption{Certification mechanisms, the principle each rests on, and its cost. None depends on the number of uncertain variables.}\label{tab:mechanisms}
\begin{tabularx}{\textwidth}{>{\raggedright\arraybackslash}p{3.3cm}>{\raggedright\arraybackslash}p{1.9cm}>{\raggedright\arraybackslash}X>{\raggedright\arraybackslash}p{2.4cm}>{\raggedright\arraybackslash}p{2.6cm}}
\toprule
Mechanism & Principle & Applies when & Cost & Used in\\
\midrule
Concavity, occupation (Props.~\ref{prop:reduced}, \ref{prop:wc}) & positivity & energy readings; affine pencils & set energy by alternating solves & hyperelastic set\\
Order (Prop.~\ref{prop:corner}, Lem.~\ref{lem:adjoint}) & positivity & certified adjoint sign; cooperative interaction & two solves & contact plate; StVK axial load\\
Corner dominance (Thm.~\ref{thm:dominance}) & positivity & order only near the extreme & one solve, one eigenvalue & contact plate\\
Field elimination (Thm.~\ref{thm:support}, Prop.~\ref{prop:contact}) & both & witness pointwise convex in the material & one witness pair, any field & contact plate\\
Quasi-concavity (Prop.~\ref{prop:quasiconcave}) & positivity & affine stability pencil & LMI bisection; vertices & laminated shells\\
Signed enclosure (Thms.~\ref{thm:twoport}, \ref{thm:redistribution}) & positivity & signed reading; redistributed prestress & response sandwich & thermoelastic plate\\
Branch enclosure (Thm.~\ref{thm:branch}) & positivity & nonlinear equilibrium, positive compatible tangent & validated solve per chart & StVK plate\\
Static buckling bound (Thm.~\ref{thm:static}, Prop.~\ref{prop:majorant}) & equilibrium & equilibrated compression bounded by bending stiffness & one barrier & perforated plate\\
Signed stress, reference load (Thm.~\ref{thm:signed}, Cor.~\ref{cor:reference}) & equilibrium & signed stress; hidden scalar degradation & one robust SDP & perforated plate\\
\bottomrule
\end{tabularx}
\end{table}

\section{Information: what an experiment can certify}\label{sec:information}

By \cref{thm:value}, the value of an experiment is the largest target difference between descriptions it cannot distinguish. This section identifies the mechanical objects that decide which pairs an experiment separates. Affine readings are classical and serve as the reference. Critical loads, where the target is a minimum over modes, bring in the span of sensitivities over every mode the admissible set can activate, the separation between deciding a threshold and predicting a value, and the growth of the critical mode. Two further effects concern combinations of data: information from different sources does not combine by intersecting what each certifies separately, and information crosses a change of active set only through specific channels. Throughout, choosing the next experiment by sensitivity alignment or by parameter identifiability alone can be misleading.

\subsection{Affine readings}\label{sec:info-affine}

Let $K$ be a compact convex set of descriptions in a vector space, and let target and readings be affine with linear parts $q$ and $M$. Let the errors range over a compact convex set $E$, independent of the description, and put $D=K-K$.

\begin{proposition}[Support-plus-noise duality~\cite{micchelli1977}]\label{prop:recovery}
The worst-case width is
\[
W_M(K)=\inf_{z}\ \bigl\{\sigma_D(q-M^{*}z)+\sigma_{E-E}(z)\bigr\}.
\]
\end{proposition}
\begin{proof}[Proof sketch]
By \cref{thm:value}, $W_M(K)=\sup\{q(h):\ h\in D,\ Mh\in E-E\}$. This is a convex program, and its Lagrangian dual with multiplier $z$ for the constraint $Mh\in E-E$ is the stated infimum. Strong duality holds because the feasible set contains $h=0$ in the relative interior of the constraint.
\end{proof}

The first term, $\sigma_D(q-M^*z)$, is the \emph{unresolved sensitivity}: the part of the target sensitivity not represented by the readings, measured in the metric of admissible differences. The second, $\sigma_{E-E}(z)$, is the amplification of measurement error by the combination $z$.
If a minimising combination $z\cdot Mx$ can be acquired directly by one instrument with error radius $\sigma_E(z)$, that single reading has the worst-case value of the whole bundle. This is the physical form of the linearity of optimal algorithms~\cite{traub1988}.

Two consequences matter for design. Alignment of sensitivities alone does not rank experiments, since gain and noise enter through $\sigma_{E-E}$. And the value of experiments is not submodular: on $K=[-1,1]^3$ with target $x_1$, the exact readings $x_1+x_2$ and $x_2$ each leave width $2$ and the reading $x_1+x_3/4$ alone leaves $\tfrac12$, yet the first two together pin $x_1$ exactly. A greedy design that starts with the individually best reading cannot reach this.

\subsection{Fibres of nonlinear readings}\label{sec:info-fibres}

For nonlinear readings, the global span of target sensitivities is no longer the right object. Measuring $Q$ itself is a trivial counterexample. The relevant object is the \emph{fibre} of the measurement map: the set of descriptions that produce the same report.

\begin{proposition}[Local determination]\label{prop:fibre}
Let $M:U\to\R^r$ and $Q:U\to\R$ be $C^1$ on an open set $U\subset\R^d$, and let $dM$ have constant rank $s$ near $\ell_0$. Then $Q$ is constant on the local fibres of $M$ near $\ell_0$ if and only if $dQ(\ell)\in\row dM(\ell)$ for all $\ell$ near $\ell_0$.
\end{proposition}
\begin{proof}
By the constant-rank theorem there are local coordinates $(y,\eta)\in\R^s\times\R^{d-s}$ in which $M$ depends only on $y$, and the fibres are the slices $y=\mathrm{const}$. Then $Q$ is constant on the slices if and only if $\partial_\eta Q=0$. This is equivalent to $dQ$ annihilating $\ker dM$, that is, $dQ\in\row dM$.
\end{proof}

If the condition fails at a point, the implicit function theorem produces arbitrarily close pairs with identical reports and different targets. These are the \emph{hidden directions} of CFM (\cref{prop:cfm}). In the nonlinear setting the condition must be checked along the whole fibre, not only at the reference.

\subsection{Critical loads and the sensitivity span}\label{sec:info-span}

A critical load is a minimum over modes, $Q=\min_if_i$. Different admissible descriptions can make different modes critical. The relevant invariant is then the span of the sensitivities of all modes that the admissible set can \emph{activate}.

\begin{theorem}[Activation rank]\label{thm:activation}
Let $U\subset\R^d$ be connected and open, let $Y:U\to\R^r$ be a fixed real-analytic observation bundle, and let $Q=\min_if_i$ with real-analytic branches $f_i$. Suppose finitely many branches are each the unique minimiser on a nonempty open subset $U_i\subset U$, and their differentials span $\R^d$ at one point. If $Q$ is constant on every fibre of $Y$, then $r\ge d$.
\end{theorem}
\begin{proof}
Let $s=\max_U\operatorname{rank}dY$. The set $U^*$ where the rank equals $s$ is open, and it is dense because its complement is the common zero set of the $s$-minors, which are analytic and not all identically zero. On the nonempty open set $U_i\cap U^*$ the constant-rank theorem gives level manifolds with tangent spaces $\ker dY$, and constancy of $Q=f_i$ on them gives $df_i\in\row dY$ there. This condition is the vanishing of all $(s+1)$-minors of the matrix with rows $dY$ and $df_i$. These minors are analytic on the connected set $U$ and vanish on an open set, so they vanish identically. Hence at every point of $U^*$ all $df_i$ lie in the $s$-dimensional space $\row dY$. The span hypothesis holds on a neighbourhood of the given point by continuity, and this neighbourhood meets $U^*$. Therefore $d\le s\le r$.
\end{proof}

The theorem is a counting statement about \emph{exact} prediction from a fixed bundle. It says that predicting the minimum of many branches costs as much as identifying the space their sensitivities span. It does not limit approximate certification, which \cref{sec:rates} quantifies.

\paragraph{Application: laminated cylindrical shells.}
For a homogeneous laminate on a Donnell cylinder of radius $R$ and thickness $h$, let $(A,B,D)$ be the normalised extensional, coupling and bending matrices. Let $u=(u_x,u_y)$ be a unit wave direction and $v=Rh|k|^4/k_x^2$ the scaled wave number. Put $b=(u_x^2,u_y^2,2u_xu_y)$ and $c=(u_y^2,u_x^2,-u_xu_y)$.

\begin{proposition}[Modal load]\label{prop:donnell}
The normalised modal buckling load under axial compression is
\begin{equation}\label{eq:donnell}
P(u,v)=vF(u)+\frac{(1+vH(u))^2}{vS(u)},\qquad S=c^{\mathsf T}A^{-1}c,\quad H=c^{\mathsf T}A^{-1}Bb,\quad F=b^{\mathsf T}(D-B^{\mathsf T}A^{-1}B)b .
\end{equation}
In particular, the critical load depends on the laminate only through three quartic forms on the unit circle, whatever the number of plies.
\end{proposition}
\noindent The derivation condenses the in-plane amplitudes exactly; see \cref{app:donnell}. \Cref{sec:case-shell} confirms \eqref{eq:donnell} against a brute-force condensation to machine precision.

A homogeneous quartic on the circle is determined by its values at five directions, and $vP$ is a quadratic polynomial in $v$. This gives the reading counts below.

\begin{corollary}[Sharp counts for cold modal readings]\label{cor:counts}
Consider cold modal pressure readings, each of which returns $P(u,v)$ at one wave vector. Readings at five slopes and three radial scales recover $(S,H,F)$ and determine the critical load with width $O(\epsilon)$ uniformly in thickness; symmetric laminates ($B=0$) need five slopes and two scales, ten readings, and symmetric orthotropic laminates three slopes and two scales, six readings. For exact prediction from any fixed analytic bundle these counts cannot be reduced, because nearby admissible laminates activate different lattice modes whose sensitivities span the full quartic space (\cref{thm:activation}).
\end{corollary}

Two exact obstructions show why both angular and radial diversity are needed. With fewer than five directions, a bending quartic vanishing at the probed slopes leaves every reading unchanged but lowers the critical load by an amount independent of thickness (\cref{fig:shell}). At a single radial scale $v_0$, the perturbation $S\to S(1+\xi)$, $F\to F(1+2\xi)/(1+\xi)$ of the isotropic reference leaves $P(u,v_0)$ unchanged in every direction while the continuum critical load changes by the factor $\sqrt{1+2\xi}/(1+\xi)$. The second effect is of second order, so any rule based on first-order sensitivity alignment misses it.

\subsection{Deciding a threshold versus predicting a value}\label{sec:info-threshold}

\begin{proposition}[Threshold quartic]\label{prop:threshold}
Let $P_{\rm cont}=\min_{|u|=1,\,v>0}P(u,v)$ with \eqref{eq:donnell} and $S>0$. For $\lambda>0$,
\[
P_{\rm cont}\ge\lambda\iff Q_\lambda(u):=F(u)+\lambda H(u)-\tfrac{\lambda^2}{4}S(u)\ \ge0\quad\text{for all }|u|=1 .
\]
\end{proposition}
\begin{proof}
Minimising $P(u,\cdot)$ over $v>0$ gives $p(u)=2\bigl[H+\sqrt{H^2+SF}\bigr]/S$, the positive root of $F+pH-p^2S/4=0$. The quadratic $p\mapsto F+pH-p^2S/4$ is nonnegative exactly between its roots. Since $\lambda>0$ exceeds the negative root, $\lambda\le p(u)$ is equivalent to $Q_\lambda(u)\ge0$.
\end{proof}

The verdict ``safe at $\lambda$'' is the sign of a single quartic, which is linear in the laminate data. It is decided by five readings that measure $Q_\lambda$ in five directions, for example mixed-control coupon readings. Fewer than five cannot decide it, whereas predicting the value needs fifteen.

The same separation appears in finite-strain stability. In a frame-indifferent continuum constructed so that its antiplane tangent is $A-tB$, with $A$ and $B$ unknown symmetric $2\times2$ matrices, stability at a prescribed compression $\theta$ is decided by the three entries of $A-\theta B$, even against adaptive linear probes, whereas predicting the onset needs all six entries.

\subsection{Growth of the critical mode}\label{sec:info-growth}

A reading at the nominal critical mode measures that mode exactly. Under perturbation, however, the minimum may move to a neighbouring mode.

\begin{proposition}[Growth-order law]\label{prop:growth}
In a chart $s\ge0$ about the nominal critical mode, suppose the load gap grows at least like $c\,s^k$ with $k>1$, and an unseen admissible perturbation tilts it by at most $\rho s$. Then the critical load drops by at most $C\rho^{k/(k-1)}$, with $C=(k-1)k^{-k/(k-1)}c^{-1/(k-1)}$.
\end{proposition}
\begin{proof}
Minimise $cs^k-\rho s$ over $s\ge0$.
\end{proof}

The exponent is sharp in each of three cases. For a gapped mode, $k=2$, the drop is of order $\rho^2$, the Schur-complement correction used in \cref{sec:case-plate}. For a flat minimum, $k=4$, the laminate with bending quartic $F_\rho(u)=\tfrac19+\kappa u_y^4-\rho u_x^3u_y$ has every axial reading equal to the reference. With $\rho_j=4\kappa/j^3$, on the thin sequence $Rh=3/(j^2+1)^2$ its critical load drops by exactly $9\kappa/(j^2+1)^2$, of order $\rho_j^{4/3}$. A hyperelastic analogue with a quartically flat acoustic minimum gives the drop $\tfrac{3}{4^{4/3}}\rho^{4/3}$, while the entire nominal-direction acoustic matrix is unchanged. For an isotropic tie, $k=\infty$, every direction is critical and the drop is of order $\rho$.
A certificate from a nominal-mode reading therefore needs independent control of the growth away from the critical mode. Agreement of sensitivities is not enough.

\subsection{Symmetries and invisible channels}\label{sec:info-symmetry}

Some ambiguities survive every number of readings.

\begin{proposition}[Exact symmetry]\label{prop:symmetry}
Let $g:\cL\to\cL$ satisfy $\cR_E(g\ell)=\cR_E(\ell)$ for every allowed experiment $E$. Then every policy, fixed or adaptive, of any length leaves width at least $\sup_\ell|Q(g\ell)-Q(\ell)|$.
\end{proposition}
\begin{proof}
By induction on the trace, $\ell$ and $g\ell$ produce the same reports under every policy; apply \cref{lem:pairs}.
\end{proof}

\begin{proposition}[Electromechanical gain symmetry]\label{prop:gain}
For the linear coupled enthalpy $\Pi(u,\phi)=\tfrac12a(u,u)+b(u,\phi)-\tfrac12c(\phi,\phi)-L(u)$ with homogeneous electrical conditions, the transformation
\[
b\mapsto tb,\qquad c\mapsto t^2c,\qquad \phi\mapsto\phi/t
\]
leaves $\Pi$ invariant. Every displacement is unchanged and every voltage is divided by $t$.
\end{proposition}
\begin{proof}
Substitute: $tb(u,\phi/t)=b(u,\phi)$ and $t^2c(\phi/t,\phi/t)=c(\phi,\phi)$.
\end{proof}

Combined with a voltmeter of unknown gain $\gamma\mapsto t\gamma$, \cref{prop:gain} reproduces every record at every specimen size and every load. Size effects therefore cannot replace an independent electrical reference (\cref{sec:case-flexo}).

\paragraph{Boundary channels.}
Bulk tests can be blind to boundary physics. The density $W_\alpha(F)=\tfrac12|F|^2+\alpha\det F$ has the same rank-one tangent for every $\alpha$, since $\det$ is a null Lagrangian. With a straight traction-free edge, however, the infimum of the second variation over compatible fields is exactly $1-\alpha$. The edge mode $v=e^{-ky}(\cos kx,-\sin kx)$ has $\det\nabla v=-\tfrac12|\nabla v|^2$. The stability verdict therefore flips at $\alpha=1$ while every bulk reading is unchanged; this is quasiconvexity at the boundary~\cite{ballmarsden1984}. A boundary-sensitive work reading is required.

\subsection{Joint information}\label{sec:info-joint}

Data from different sources are usually combined by intersecting what each certifies: a material test gives one interval for the critical load, a response test another, and the certified interval is their intersection. This discards information whenever the two sources constrain the same description through different functionals. Positivity shows how much.

Let the inverse critical load be the top eigenvalue $s=1/T_{\rm cr}$ of a bounded positive self-adjoint operator $B$ (for a strip, $B=D^{-1/2}aD^{-1/2}$ with $D$ the normalised string operator and $a$ the reciprocal bending modulus), and let $e$ be a unit probe. Write $B$ in blocks along $e\oplus e^\perp$ with diagonal entries $b=\langle e,Be\rangle$ and $Q$, and off-diagonal block $v$, and suppose $0\preceq Q\preceq D_+I$ with $D_+<s$. A cold test bounds the occupation $b$, which is linear in the material. A warm test at a safe load $t<1/s$ reads the collocated compliance and hence $H=(1-F_t^{-1})/t$ with $F_t=\langle e,(I-tB)^{-1}e\rangle$.

\begin{proposition}[Joint cold--warm certificate]\label{prop:joint}
Under these assumptions,
\begin{equation}\label{eq:schur}
H=b+t\,\langle v,(I-tQ)^{-1}v\rangle,\qquad s=b+\langle v,(sI-Q)^{-1}v\rangle ,
\end{equation}
and $s\ge H$. If $b\ge b_-$ and $H\le H_+<1/t$, then $s\le S$ for every $S\in[H_+,1/t]$ with $(S-H_+)(S-D_+)\ge(H_+-b_-)(1/t-S)$, so that $T_{\rm cr}\in[1/S,1/H_-]$ whenever also $H\ge H_-$.
\end{proposition}
\begin{proof}
The first identity is the Schur complement of $I-tB$ at $e$; the second is the $e$-component of the eigenvalue equation, whose $e$-component cannot vanish since $s>D_+$. In the spectral representation of $Q$ with the positive measure $\mu$ of $v$, the two kernels satisfy $1/(s-q)-t/(1-tq)=(1/t-s)\,t/[(s-q)(1-tq)]$, which is nonnegative and at most $(1/t-s)/(s-D_+)$ times $t/(1-tq)$. Subtracting the identities gives $s-H\le(H-b)(1/t-s)/(s-D_+)$, monotone in the stated directions.
\end{proof}

The cold datum $b$ and the warm datum $H$ enter the same Schur complement, so the joint certificate can be strictly narrower than the intersection of the two separately certified intervals, as it is in the instances of \cref{sec:case-strip}. There a two-phase specimen with a known volume fraction and one compliance reading at $t=0.4$ is certified with a width $2.54$ times smaller than the best possible warm-only certificate for a strip, and $1.57$ times smaller for a square plate, with physical witnesses establishing the separate widths. The proposition also prices the next test: the larger root $S$ is nonincreasing in $t$, so a reading at a higher jointly safe load contracts both ends of the same certificate.

\subsection{Information across a switch}\label{sec:info-switch}

Contact, lift-off and damage change the active set during a test programme, and a measurement taken before the switch must certify a target after it. Two channels carry information across, and each can be absent. Consider a pinned strip with reciprocal bending modulus $a$, $1-\delta\le a\le1+\delta$, $\int a=1$, under a dead compression $T$, an end-moment probe $b(T)$ and a unilateral rotational stop $\theta\ge d$ with reaction $r\ge0$. With $C_a(T)$ the free end compliance, complementarity gives
\[
\theta=\max\{d,\ b\,C_a(T)\},\qquad r=\max\{d/C_a(T)-b,\ 0\}.
\]

\begin{proposition}[Two channels across a switch]\label{prop:switch}
\begin{enumerate}[label=(\roman*)]
\item \emph{Observation channel.} If $d=0$, every engaged report is $(\theta,r)=(0,-b)$ for every admissible field, under any adaptive sequence of engaged tests; the critical load is not narrowed at all. If $d>0$ is known, the engaged reaction returns $C_a(T)=d/(b+r)$, so the warm rate of \cref{thm:warm} transfers to readings taken before lift-off. A reaction error $\epsilon_R<d/(2\overline C)$ gives a compliance error at most $2\overline C^2\epsilon_R/d$, and this order is sharp.
\item \emph{Link channel.} If after the switch the modulus may soften, $a^-\le a^+\le(1+\eta)a^-$, and $[L,U]$ is the exact interval of $P(a^-)$ compatible with the pre-switch record, then the exact interval of the post-switch critical load is $[L/(1+\eta),U]$. Its width exceeds the pre-switch width by $\eta L/(1+\eta)$, whatever the pre-switch data.
\end{enumerate}
\end{proposition}
\begin{proof}
(i) follows from the complementarity formulas: for $d=0$ the engaged reports do not depend on $a$, and for $d>0$ they determine $C_a$. The error bound follows from $C=d/(b+r)$ with $b+r\ge d/\overline C$, and sharpness from a pair of fields whose compliances differ by a constant times $\epsilon_R/d$ throughout the window. (ii) The reciprocal Rayleigh maximum is increasing and positively homogeneous in $a$, and every multiple $a^+=ca^-$ with $c\in[1,1+\eta]$ is admissible with the same pre-switch record.
\end{proof}

The proposition separates three statements that are easily conflated: that a stop shields the specimen, which is a property of the instrument and is removed by an offset; that information collapses the measurement fibre at a given rate, which is unchanged across the switch when the reaction carries the missing state; and that the constitutive law may change at the switch, which leaves an irreducible floor that no pre-switch measurement removes. In \cref{sec:case-strip}, two strips with critical loads $9.86960$ and $8.74039$ have identical zero-offset records, while a $5\%$ softening link leaves the floor $\pi^2/21$ under infinitely informative pre-switch measurement. The same distinction explains why phase-field damage needs an equilibrium argument: with dead prestress and zero residual stiffness, the phase-field energy of a fully damaged disc vanishes with its radius, because points have zero capacity in two dimensions, so an energy budget alone admits damage that removes every certified post-damage reserve; \cref{thm:static} restores one by bounding the prestress through equilibrium.

\subsection{Information regimes}\label{sec:info-regimes}

\Cref{tab:regimes} assembles the information regimes met in this paper. Each regime is a property of a model class \emph{and} an allowed experiment. It is decided by a mechanical criterion, not by the number of uncertain parameters.

\begin{table}[t]
\centering\small
\caption{Information regimes for certified prediction. ``Rate'' is the worst-case width after $N$ readings.}\label{tab:regimes}
\begin{tabularx}{\textwidth}{>{\raggedright\arraybackslash}p{2.6cm}>{\raggedright\arraybackslash}X>{\raggedright\arraybackslash}p{3.0cm}>{\raggedright\arraybackslash}p{3.0cm}}
\toprule
Regime & Mechanical criterion & Rate & Instance\\
\midrule
Finite count & response in a known finite family; target factors through finitely many invariants & exact after a fixed count & shells (6/10/15); flexoelectric section (3/4)\\
Algebraic & affine readings of a field; critical mode can change & $\Theta(\delta^2/N^2)$ & cold strip (\cref{thm:cold})\\
Factorial & affine stability pencil; visible separated pole; Weyl envelope $|s_j|\lesssim j^{-\alpha}$ & $\exp[-\Theta(N\log N)]$ & warm strip and plate (\cref{thm:warm,thm:navier})\\
Fold & square-root limit point; curvature prior & $q^N$, $q^{2N}$, doubly exponential & StVK plate (\cref{thm:fold-bounded})\\
Joint & two sources in one Schur complement & strictly better than intersection & strip, plate (\cref{prop:joint})\\
Switched & offset reaction carries state; constitutive link & warm rate plus link floor $\eta L/(1+\eta)$ & stop strip (\cref{prop:switch})\\
Obstructed & exact symmetry; null-Lagrangian channel; invisible mode & no decay & gain; free edge; symmetric plate\\
\bottomrule
\end{tabularx}
\end{table}

\section{Information rates for critical loads}\label{sec:rates}

For a fixed body and a fixed prediction, the first critical load, we ask how fast the worst-case width can decrease as readings accumulate, and how the answer depends on what is measured. Two instability types behave differently. Bifurcations, where a compliance has a pole, are treated in \cref{sec:rates-spectral,sec:rates-strip,sec:rates-plate}; folds, where it has a square-root singularity, in \cref{sec:rates-fold}. In brief, cold characterisation of the material certifies a buckling temperature only at an algebraic rate, whereas loading towards the instability and reading one compliance certifies it at a factorial rate whose exponent is fixed by the Weyl law of the buckling spectrum; both rates are sharp, even against adaptive testing, and finite meter precision caps the gain at a sub-power multiple of the error. The warm readings use the Stieltjes structure of \cref{thm:herglotz}.

\subsection{Spectral structure of warm readings}\label{sec:rates-spectral}

Let $K(T)=B-TG$ be an affine stability pencil on a Hilbert space, with $B\succ0$ and $G$ symmetric and compact relative to $B$. Write $s_1>s_2\ge\dots$ for the eigenvalues of $B^{-1/2}GB^{-1/2}$, which may include negative ones. The first critical load is $P=1/s_1$. A \emph{collocated} reading applies a fixed load $f$ at load level $T<P$ and measures the conjugate displacement, $C(T)=\langle f,K(T)^{-1}f\rangle$.

\begin{lemma}[Stieltjes structure and two-reading bound]\label{lem:stieltjes}
With $\varphi_j$ the $B$-orthonormal eigenvectors,
\[
C(T)=\sum_j\frac{w_j}{1-Ts_j},\qquad w_j=\langle f,\varphi_j\rangle^2\ge0 .
\]
The reciprocal $H(T)=1/C(T)=\min_{\langle f,v\rangle=1}\langle v,K(T)v\rangle$ is concave on $[0,P)$. Consequently, for any $0<T<P$,
\[
P\ \le\ \frac{T\,C(T)}{C(T)-C(0)} .
\]
\end{lemma}
\begin{proof}
The expansion is the spectral resolution of $K(T)^{-1}$ in the $B$-inner product. For the variational formula, minimise $\langle v,K(T)v\rangle$ subject to $\langle f,v\rangle=1$; the minimiser is $v=K(T)^{-1}f/C(T)$, with value $1/C(T)$. As a minimum of functions affine in $T$, $H$ is concave. Its chord through $(0,H(0))$ and $(T,H(T))$ therefore lies above $H$ beyond $T$, and the zero of the chord bounds the zero $P$ of $H$ from above. Solving for that zero gives the stated bound.
\end{proof}

\Cref{lem:stieltjes} gives the classical Southwell construction~\cite{southwell1932,ariaratnam1961} a certified form: two safe readings bound the critical load from above, for every stable affine pencil. What is not classical is the rate at which more readings help, and how it depends on the experiment.

\subsection{The restrained thermoelastic strip}\label{sec:rates-strip}

\paragraph{Setting.}
Consider the strip $(0,1)\times\mathbb T_\ell$, simply supported at $x=0,1$, restrained in its plane, with Poisson ratio zero and unit thermal strain per unit temperature. One modulus field $\mu(x)$ multiplies both membrane and bending stiffness. Write $a=1/\mu$ and
\[
\cK_\delta=\Bigl\{a\in L^\infty(0,1):\ \textstyle\int_0^1a=1,\ \|a-1\|_\infty\le\delta\Bigr\}.
\]
Exact membrane equilibrium under uniform heating gives the compressive prestress $\mathrm{diag}(\mu_{\rm h},\mu)$ per unit temperature, where $\mu_{\rm h}=(\int a)^{-1}=1$ is the harmonic mean. The redistribution is therefore exact and identical across $\cK_\delta$. The buckling pencil is
\[
B_\mu(v)=\int\mu|D^2v|^2,\qquad G_\mu(v)=\int(\mu_{\rm h}v_x^2+\mu v_y^2).
\]

\begin{proposition}[Reduction to a string]\label{prop:string}
For $\delta$ small, the first buckling temperature $P(a)$ is the first Dirichlet eigenvalue of
\[
-z''=P\,a\,z\quad\text{on }(0,1),\qquad z(0)=z(1)=0,
\]
where $z=\mu w''$ is the bending moment of the axial mode $w(x)$.
\end{proposition}
\begin{proof}
Transverse modes $e^{iky}$ with $k\ne0$ add $\int\mu k^4|w|^2+2k^2\mu|w'|^2$ to $B_\mu$ but only $k^2\int\mu|w|^2$ to $G_\mu$. For small contrast the first eigenvalue is therefore axial. For $y$-independent $w$, the Euler--Lagrange equation is $(\mu w'')''+Pw''=0$ with simple supports. Setting $z=\mu w''$ gives $z''+Pw''=0$ and $w''=az$, hence $z''+Paz=0$, and the moment vanishes at the supports.
\end{proof}

The worst-case width after $N$ readings is
\[
W_N=\inf_{\text{policies}}\ \sup_{a\in\cK_\delta}\ \diam\{P(b):\ b\in\cK_\delta\ \text{gives the same reports as}\ a\},
\]
where policies may choose each experiment from the previous reports. Two experiment classes are compared. \emph{Cold tests} apply a load prescribed by its bending moment $\varphi$, $f_\varphi(v)=\int\varphi v''$, at zero temperature. Since $u''=a\varphi$, the compliance is $C_\varphi=\int a\varphi^2$, affine in $a$. Any affine reading of $a$ is allowed in the lower bound below. \emph{Warm end-moment tests} apply the end moment $f(v)=-v'(0)$ applied at a temperature $T$ in a safe window $[0,A]$, with $A<\inf_{\cK_\delta}P$. Let $z''+Taz=0$, $z(0)=1$, $z(1)=0$ and $m(T)=-z'(0)$. Then
\begin{equation}\label{eq:stieltjes}
C(T)=\frac{1-m(T)}{T}=\sum_{j\ge1}\frac{w_j}{1-T/P_j},\qquad w_j=\frac{\phi_j'(0)^2}{P_j^2}>0,\quad P_j\asymp j^2,
\end{equation}
with $\phi_j$ the $a$-normalised Dirichlet eigenfunctions. This is the Weyl--Titchmarsh function of a Krein string~\cite{kackrein1974}, with poles at the buckling temperatures.

\begin{theorem}[Cold characterisation]\label{thm:cold}
There are $c,C>0$, independent of $N\ge1$ and of $0<\delta\le\delta_0$, such that
\[
c\,\frac{\delta^2}{(N+1)^2}\ \le\ W_N^{\rm cold}\ \le\ C\,\frac{\delta^2}{(N+1)^2}.
\]
The lower bound holds for arbitrary adaptive affine readings of $a$; the upper bound is attained by a fixed plan.
\end{theorem}

\begin{theorem}[Warm probing]\label{thm:warm}
At fixed, sufficiently small $\delta>0$, end-moment readings at $N$ temperatures satisfy
\[
\log W_N^{\rm warm}=-2N\log N+O(N).
\]
This holds for fixed schedules and for arbitrary deterministic adaptive schedules. It includes policies that enlarge the temperature window from the data while keeping a fixed positive reserve below the first buckling temperature.
\end{theorem}

\begin{theorem}[Meter precision]\label{thm:noise}
Let each end-moment reading carry deterministic relative error at most $\epsilon$, and put $E=\log(1/\epsilon)$. The best width attainable with any finite number of readings satisfies
\[
W_{\infty,\epsilon}=\epsilon\,\exp\!\Bigl[\Theta\Bigl(\frac{E}{\log E}\Bigr)\Bigr]\qquad(\epsilon\to0).
\]
\end{theorem}

\paragraph{Mechanisms of the proofs.}
The full proofs are in \cref{app:proofs}. For the cold upper bound, one reading against the squared nominal mode $z_0^2$ removes the first-order variation of $P$. Cellwise zeroth- and first-moment readings on $m$ cells then cancel the affine Taylor part of $z_a^2-z_0^2$, leaving a residual of order $\delta^2/m^2$. For the cold lower bound, any $N$ linear constraints, together with $\int h=0$ and $\int hz_0^2=0$, leave a bounded field $h$ with $\|hz_0\|_{H^{-1}}\gtrsim1/N$. The fields $1$ and $1+\delta h$ then give identical reports while their buckling temperatures differ by order $\delta^2/N^2$. For the warm upper bound, equal readings at $N$ temperatures give equal reweighted spectral moments up to degree $N-1$. A squared test polynomial vanishing at the largest tail poles compares the first poles through a product of inverse poles, which decays like $[(N/2)!]^{-4}$ because $1/P_j\asymp j^{-2}$. For the warm lower bound, regular Gel'fand--Levitan reconstruction~\cite{hryniv2006,poschel1987} realises two smooth positive fields with the same readings. The length of the strip is preserved by moving the first two eigenvalues with fixed product. The mean stiffness, and hence the prestress, is preserved by a null direction of the readings. For adaptive policies, the reference field is fixed before the test starts. For the precision floor, Chebyshev interpolation with a zero node gives two admissible fields whose report intervals overlap on the \emph{whole} safe window. The extrapolation amplifier $\mathsf T_{N-1}(2z/A-1)$ at the Chebyshev extrema gives the matching upper bound.

\begin{proposition}[Weyl exponent]\label{prop:weyl}
Let a collocated response have inverse poles with $|s_j|\le Dj^{-\alpha}$, uniform first-mode visibility $w_1\ge w_*>0$, a uniform gap $s_1-\sup_{j\ge2}s_j\ge g_*>0$, and a positive safety reserve. Then
\[
\log W_N\le-\alpha N\log N+O(N).
\]
Negative inverse poles are allowed.
\end{proposition}
\noindent The exponent is sharp in the relaxed class of positive spectral measures. A matching lower bound for a specific structure requires two admissible bodies that reproduce the same readings. \Cref{thm:warm} provides them for the strip, and \cref{thm:navier} below for a plate.

\begin{figure}[t]
\centering
\includegraphics[width=\textwidth]{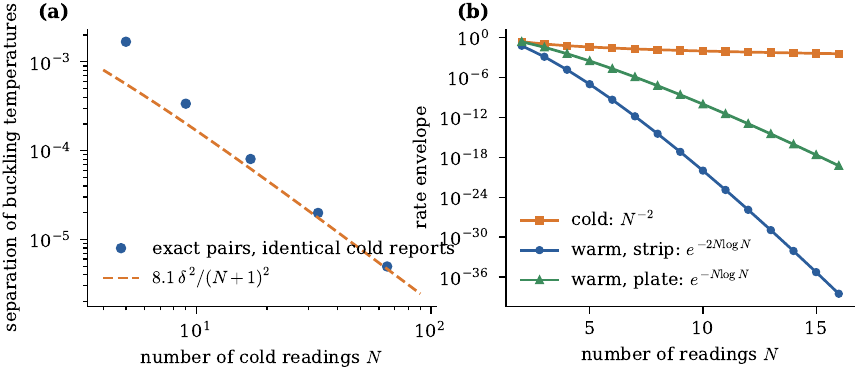}
\caption{Information rates for the restrained strip. (a) Cold characterisation at contrast $\delta=1/20$. Each point is an exact pair of admissible fields with identical reports for $N=2m+1$ cold readings (cell moments and the nominal-mode reading). The ordinate is the difference of their buckling temperatures, computed with 40-digit transfer matrices. The separations follow the $\delta^2/N^2$ law of \cref{thm:cold}. (b) Rate envelopes of the three regimes with constants set to one: cold $N^{-2}$, warm strip $e^{-2N\log N}$, and warm plate $e^{-N\log N}$ (\cref{thm:warm,prop:weyl,thm:navier}).}
\label{fig:rates}
\end{figure}

\begin{remark}[Distributed loads]\label{rem:sine}
For a fixed distributed load proportional to the nominal mode, $f(v)=\int\sin(\pi x)v''$, the warm rate has the same factorial order at fixed contrast. In the ordered limit $\delta\to0$ taken first, the lower and upper bounds match in both the $\delta^2$ prefactor and the coefficient $2$ of $N\log N$. The end moment is therefore not special among warm loads.
\end{remark}

\subsection{Two dimensions: a plate with redistributed prestress}\label{sec:rates-plate}

The strip reduces to a string, and inverse spectral theory supplies the matching pairs. A genuinely two-dimensional pencil needs a different construction.

\begin{theorem}[Navier plate]\label{thm:navier}
Let $\Omega=(0,\pi)^2$ with simply supported bending boundary conditions, in-plane normal restraint on all sides, a fixed Poisson ratio $\nu\in(-1,\tfrac12)$, and a scalar modulus field $\mu$ of mean one, $\|\mu-1\|_\infty\le\delta$. The field scales both the bending stiffness and the plane-stress stiffness, and the thermal prestress is obtained by solving the membrane problem for each field. There is a fixed smooth nonnegative pressure $f$ such that, for fixed sufficiently small $\delta$ and warm collocated readings at temperatures in a safe window,
\[
c\,\delta\exp[-C N\log(N+1)]\ \le\ W_N\ \le\ \exp[-N\log N+O(N)].
\]
The lower bound holds against adaptive temperature selection. For a second fixed pressure, built on a progression-free family of Fourier modes,
\[
1\le\liminf_{N\to\infty}\frac{-\log W_N}{N\log N}\le\limsup_{N\to\infty}\frac{-\log W_N}{N\log N}\le2 .
\]
\end{theorem}
\begin{proof}[Proof sketch]
At the uniform field the membrane solution vanishes, the prestress is the identity, and the sine modes $\psi_{m,n}$ diagonalise the pencil with eigenvalues $p^2$ and $p=m^2+n^2$. The pressure is $f=\sum_jb_j\psi_{m_j,n_j}$. For the first construction the modes are $(m_j,n_j)=(3j,3j^2+1)$, $j\ge1$, together with $(1,1)$, and $b_j=2^{-j-1}/(m_jn_j)$.

For the material direction $q_j=\cos(2m_jx)\cos(2n_jy)$, the derivative of the membrane solution is $\nabla g_j$ with $\Delta g_j=q_j$. The prestress derivative $q_jI-D^2g_j$ is annihilated by the wave vector of the only modal product that reaches the tag $(2m_j,2n_j)$. Hence
\[
DC_T[q_j]=-\frac{b_j^2}{4(p_j-T)^2},\qquad DP[q_0]=\tfrac12,\qquad DP[q_j]=0\ (j\ge1).
\]
The matching Jacobian is a squared Cauchy matrix. Borchardt's identity~\cite{singer2004} bounds its inverse by $\exp(CN\log N)$ uniformly in the temperatures, including coalescing ones. A contraction argument then produces, for any adaptive trace, a field that matches every reading and moves $P$ by a fixed multiple of $\delta\exp(-CN\log N)$.

The upper bound is \cref{prop:weyl} with $\alpha=1$, by a dyadic local-approximation count of the signed spectrum~\cite{birman1967}. With progression-free mode coordinates the eigenloads grow like $j^{1+o(1)}$, which reduces the inverse bound to $\exp[(1+o(1))N\log N]$ and the lower coefficient to $2$. Details are in \cref{app:navier}.
\end{proof}

The theorem establishes the factorial order in two dimensions with genuinely redistributed prestress. The pressure is designed: it excites a sparse set of modes. The exact coefficient, the clamped square, and the nominal-mode pressure on the plate remain open.

\subsection{Folds}\label{sec:rates-fold}

At a limit point (fold) the compliance diverges like $(p_*-p)^{-1/2}$ rather than having a pole, so \cref{lem:stieltjes} does not apply. Finite-strain dead loading also destroys the Stieltjes structure along stable paths. For example, in simple shear of a St Venant--Kirchhoff material, $W(s)=\tfrac{\mu}{2}s^2+\tfrac{\lambda+2\mu}{8}s^4$, the tangent compliance under dead load satisfies $C''(0)=-6c/\mu^4<0$ with $c=(\lambda+2\mu)/2$. A positive Stieltjes function would have $C''\ge0$. Folds therefore need their own theory.

\paragraph{Setting.}
Let $P(x)$ be the equilibrium load as a function of the work-conjugate displacement $x$, with a known stable seed $P(0)=p_0$, $P'(0)=k_0>0$. Write $k=P'$ for the tangent stiffness and $c=-P''$ for the curvature. The first fold is at the unique $x_*>0$ with $k(x_*)=0$, and the target is $p_*=P(x_*)$. A \emph{force-controlled} test sets $p$ on the stable branch and reads $(x,k)$. A \emph{displacement-controlled} test sets $x$ and reads $(P(x),k)$. A test is authorised only if it precedes the fold for every model compatible with the previous reports; this is safety against all compatible models.

\begin{lemma}[Squared tangent as a load coordinate]\label{lem:k2}
Along the stable branch, $\dfrac{d(k^2)}{dp}=-2c(x(p))$. Hence, if $m\le c\le M$, the remaining load satisfies
\[
\frac{k^2}{2M}\ \le\ p_*-p\ \le\ \frac{k^2}{2m}.
\]
\end{lemma}
\begin{proof}
Since $dp=k\,dx$ on the branch, $d(k^2)/dp=2kk'/k=2P''=-2c$. Integrate from $p$ to $p_*$, where $k=0$.
\end{proof}

\begin{theorem}[Folds with bounded curvature]\label{thm:fold-bounded}
In the class $0<m\le c\le M$ on $[0,k_0/m]$, with exact readings, put $q=1-m/M$ and $W_0=\tfrac{k_0^2}{2}(\tfrac1m-\tfrac1M)$. The minimax widths after $N$ safe tests are exactly
\[
W_N=W_0\,q^N\quad\text{(force control)},\qquad W_N=W_0\,q^{2N}\quad\text{(displacement control)},
\]
understood as infima under strict safety. The lower bounds hold against adaptive policies.
\end{theorem}
\begin{proof}
By \cref{lem:k2}, the interval for $p_*$ after a report with tangent $k$ has width $W_0(k/k_0)^2$.

\emph{Upper bound.} Under force control, step by a fraction $\theta<1$ of the guaranteed reserve $k^2/(2M)$. Then $k_{\rm next}^2\le k^2-2m\theta k^2/(2M)=(1-\theta m/M)k^2$. Under displacement control, step by $\theta k/M$, giving $k_{\rm next}\le(1-\theta m/M)k$. Let $\theta\uparrow1$.

\emph{Lower bound.} Run any policy on the slow model $c\equiv m$. At the most advanced tested point, a compatible model may switch to curvature $M$ immediately beyond it. It matches every previous reading and folds after exactly the reserve $k^2/(2M)$ in load, or $k/M$ in displacement. Hence no safe step can exceed these reserves. On the slow model they reduce $k^2$ by the factor $q$ per force step and $k$ by the factor $q$ per displacement step. Tests behind the leading point leave its tangent unchanged. The final report therefore leaves width $W_0(k_N/k_0)^2$, which equals the stated values.
\end{proof}

Displacement control squares the contraction factor because a displacement step uses the reserve in the variable in which the tangent is linear.

\begin{theorem}[Smooth folds]\label{thm:fold-smooth}
For exact readings and adaptive strictly safe tests, the minimax widths satisfy $\log\log(C_0/W_N)=N\log\beta+O(1)$ with the following bases:
\begin{center}\small
\begin{tabular}{lcc}
\toprule
Prior on the load--displacement curve & Force control & Displacement control\\
\midrule
Hölder curvature, exponent $\alpha$ & $\tfrac12(1+\sqrt{1+2\alpha})$ & $\tfrac12(1+\sqrt{1+4\alpha})$\\
Lipschitz curvature ($\alpha=1$) & $1.3660$ & $1.6180$\\
uniform analytic bound & $2$ & $1+\sqrt2=2.4142$\\
\bottomrule
\end{tabular}
\end{center}
With a fixed test window separated from every compatible fold, the analytic rate is only geometric.
\end{theorem}
\noindent The bases are the positive roots of the gap recurrences $U_{i+1}=U_i+sU_{i-1}$ with $s=\alpha/2$ (force) and $s=\alpha$ (displacement), and of $U_{i+1}=2U_i$ and $U_{i+1}=2U_i+U_{i-1}$ in the analytic case. The lower bounds use conservative alternative laws that match every reading of an adaptive trace; see \cref{app:fold}. The recurrences have the structure of secant-type zero finding, and Traub~\cite{traub1964}, Kung and Traub~\cite{kung1974} and Sikorski~\cite{sikorski2001} are the antecedents. The mechanical content lies in three features: the squared tangent is a load coordinate, safety is required against all compatible models, and the rate depends on the controlled variable.

\begin{proposition}[Tangent-noise floor]\label{prop:fold-noise}
Under exact force setting and tangent-only readings with absolute error at most $\epsilon$, in the bounded-curvature class,
\[
\lim_{N\to\infty}W_N^\epsilon=\min\Bigl\{W_0,\ \frac{2\epsilon^2}{m}\Bigr\}.
\]
\end{proposition}
\begin{proof}
\emph{Lower bound.} Take the slow law $c\equiv m$ and a second law that agrees with it until the squared tangent equals $z=\min\{k_0^2,4\epsilon^2/q\}$, and has curvature $M$ afterwards. Their folds differ by $qz/(2m)$. Between the switching point and the earlier fold, the tangent difference increases from $0$ to $\sqrt{qz}\le2\epsilon$. The midpoint of the two tangents is therefore a common report for every safe test.

\emph{Upper bound.} Advance by $k_-^2/(4M)$ with $k_-=(\hat k-\epsilon)_+$ until $k_-$ falls below an arbitrary $\tau>0$. The width is then at most $(2\epsilon+\tau)^2/(2m)$; let $\tau\to0$.
\end{proof}

\begin{remark}[Symmetric specimens and imperfections]\label{rem:unfolding}
A reflection-symmetric specimen can lose stability through an odd mode on which the work-conjugate axial reading has exactly zero overlap. The axial compliance then stays finite through the instability, an instance of \cref{prop:symmetry}. A small imperfection $\eta$ unfolds a subcritical pitchfork into a fold. In the normal form $\alpha(p_{\rm bif}-p)a-\beta a^3-h\eta=0$, the fold load shifts by order $\eta^{2/3}$. The curvature of the load--shortening curve grows like $\eta^{-2/3}$, and the secondary stiffness margin vanishes as $\eta\to0$. The imperfection makes the instability visible, but degrades every constant in \cref{thm:fold-bounded}. \Cref{sec:case-stvk} shows both effects on a finite-strain plate.
\end{remark}

\subsection{What the rates mean for experiment design}\label{sec:rates-design}

\begin{figure}[t]
\centering
\includegraphics[width=0.52\textwidth]{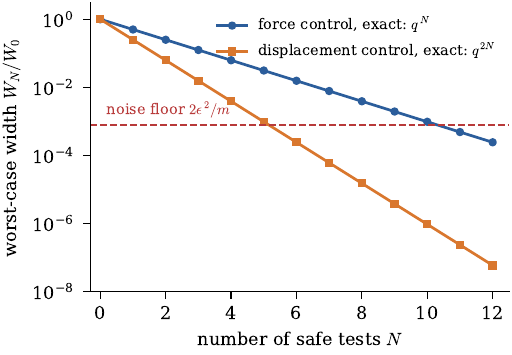}
\caption{Safe testing of a fold with bounded curvature ($q=\tfrac12$): exact minimax widths under force and displacement control (\cref{thm:fold-bounded}), and the floor set by absolute tangent noise (\cref{prop:fold-noise}, $\epsilon=0.02$, $m=1$).}
\label{fig:fold}
\end{figure}

The results of this section translate into design principles. The first is to probe the instability rather than the material: characterising the material certifies a critical load algebraically, whereas probing the response near the instability certifies it factorially at a bifurcation and geometrically to doubly exponentially at a fold. The response read must have first-mode visibility, since the factorial rate needs a load with a uniform projection on the first mode (\cref{prop:weyl}) and symmetry can make this projection vanish exactly (\cref{rem:unfolding}). Each step must stay inside the reserve guaranteed against all compatible models, $k^2/(2M)$ for folds or the safe window for bifurcations, and near folds displacement control squares the contraction factor. Finally, precision must be budgeted as well as readings, because it sets a floor that no number of readings removes: $\epsilon^{1-o(1)}$ for bifurcations and $2\epsilon^2/m$ for folds.

\section{Methodology}\label{sec:method}

This section turns the theory into a procedure. \Cref{alg:loop} is the ASP loop. \Cref{fig:select} shows how a certification mechanism is chosen for a given problem, and \cref{alg:certify} constructs a certified interval. \Cref{alg:setenergy,alg:static} are the two generic certificate constructions of \cref{sec:principles}, one for each principle. \Cref{alg:warm,alg:fold} are the safe testing protocols for the two instability types. \Cref{sec:method-verify} states the verification discipline used for every number in \cref{sec:cases}.

\subsection{The loop}

\begin{algorithm}[t]
\caption{The ASP loop}\label{alg:loop}
\begin{algorithmic}[1]
\Require admissible set $\cL$ (physics, bounds, regularity, instrument model); target $Q$; menu of safe experiments $\mathcal E$; budget $N$; tolerance $w_{\rm tol}$
\State $\cL_0\gets\cL$
\For{$k=1,\dots,N$}
  \State $(L_k,U_k)\gets$ \textsc{Certify}$(\cL_{k-1},Q)$ \Comment{\Cref{alg:certify}}
  \State $(\ell_k^-,\ell_k^+)\gets$ witnesses attaining values near $L_k$ and $U_k$
  \If{$U_k-L_k\le w_{\rm tol}$} \Return $[L_k,U_k]$, witnesses, certificates \EndIf
  \State choose $E_k\in\mathcal E$ safe for every $\ell\in\cL_{k-1}$ that separates the witness pair, or minimises the pair diameter $W_{E}$ (\cref{thm:value})
  \State perform $E_k$, observe $r_k$; \quad $\cL_k\gets\cL_{k-1}\cap\{\ell:\ r_k\in\cR_{E_k}(\ell)\}$
  \If{a certificate shows $\cL_k=\varnothing$} \Return ``admissible set refuted'' \EndIf
\EndFor
\State \Return $[L_N,U_N]$ with witnesses and certificates
\end{algorithmic}
\end{algorithm}

Line 6 of \cref{alg:loop} encodes \cref{thm:value}. When the exact pair diameter is too expensive to evaluate, the current witness pair is a constructive surrogate. An experiment that cannot distinguish $\ell_k^-$ from $\ell_k^+$ cannot reduce the width below $|Q(\ell_k^+)-Q(\ell_k^-)|$.

Safety in line 6 is a constraint on the experiment, not on one model. A test that is safe for the nominal specimen but not for every compatible specimen is not admissible. For instability targets this is what \cref{alg:warm,alg:fold} enforce.

\subsection{Choosing a certification mechanism}

\begin{figure}[t]
\centering
\begin{tikzpicture}[
  q/.style={draw=aspblue, thick, rounded corners=2pt, fill=aspblue!6, align=center, text width=3.7cm, font=\scriptsize, inner sep=3pt, minimum height=0.85cm},
  a/.style={draw=aspgreen, thick, rounded corners=2pt, fill=aspgreen!7, align=center, text width=3.6cm, font=\scriptsize, inner sep=3pt, minimum height=0.85cm},
  arr/.style={-{Stealth[length=2mm]}, thick, aspgrey},
  lab/.style={font=\scriptsize\itshape, text=aspgrey}]
\node[q] (q1) at (0,0) {Is the target an equilibrium energy or compliance, affine in the uncertain variables for a fixed state?};
\node[a] (a1) at (5.6,0) {Positivity: set energy and witness cutting planes (\cref{alg:setenergy}); corners (\cref{prop:corner})};
\node[q] (q2) at (0,-1.85) {Is the target isotone along a certified order, perhaps only near the extreme?};
\node[a] (a2) at (5.6,-1.85) {Corners: two solves; dominance (\cref{thm:dominance})};
\node[q] (q3) at (0,-3.70) {Is there a witness pair whose bound is pointwise convex in the material?};
\node[a] (a3) at (5.6,-3.70) {Field elimination over every measurable field (\cref{thm:support}, \cref{cor:contact})};
\node[q] (q4) at (0,-5.55) {Is the target a lower bound on a critical load over hidden degradation?};
\node[a] (a4) at (5.6,-5.55) {Equilibrium: static, signed or reference-load certificate (\cref{alg:static})};
\node[q] (q5) at (0,-7.40) {Is the reading signed, or the prestress redistributed by the uncertain field?};
\node[a] (a5) at (5.6,-7.40) {Correlated certificates (\cref{thm:twoport,thm:redistribution}); LMI bisection (\cref{prop:quasiconcave})};
\node[q] (q6) at (0,-9.25) {Is the equilibrium nonlinear (finite strain, fold)?};
\node[a] (a6) at (5.6,-9.25) {Branch enclosure per chart (\cref{thm:branch}); fold protocol (\cref{alg:fold})};
\node[a, draw=aspred, fill=aspred!6, text width=3.3cm] (a7) at (10.6,-4.6) {Competing mechanisms: report witnesses and the obstruction; restrict the admissible set or add an experiment};
\foreach \i in {1,...,6} {\draw[arr] (q\i) -- node[lab,above]{yes} (a\i);}
\foreach \i/\j in {1/2,2/3,3/4,4/5,5/6} {\draw[arr] (q\i) -- node[lab,right]{no} (q\j);}
\draw[arr] (q6.south) -- ++(0,-0.4) -| node[lab,pos=0.25,below]{no, or no structure found} (a7.south);
\end{tikzpicture}
\caption{Choosing a certification mechanism. The questions are asked in order of cost; several mechanisms are often combined. The contact plate combines field elimination with a load perturbation, the thermoelastic plate the redistribution bound with a Schur-complement mode test, and the perforated plate the reference-load certificate with symmetry averaging.}
\label{fig:select}
\end{figure}
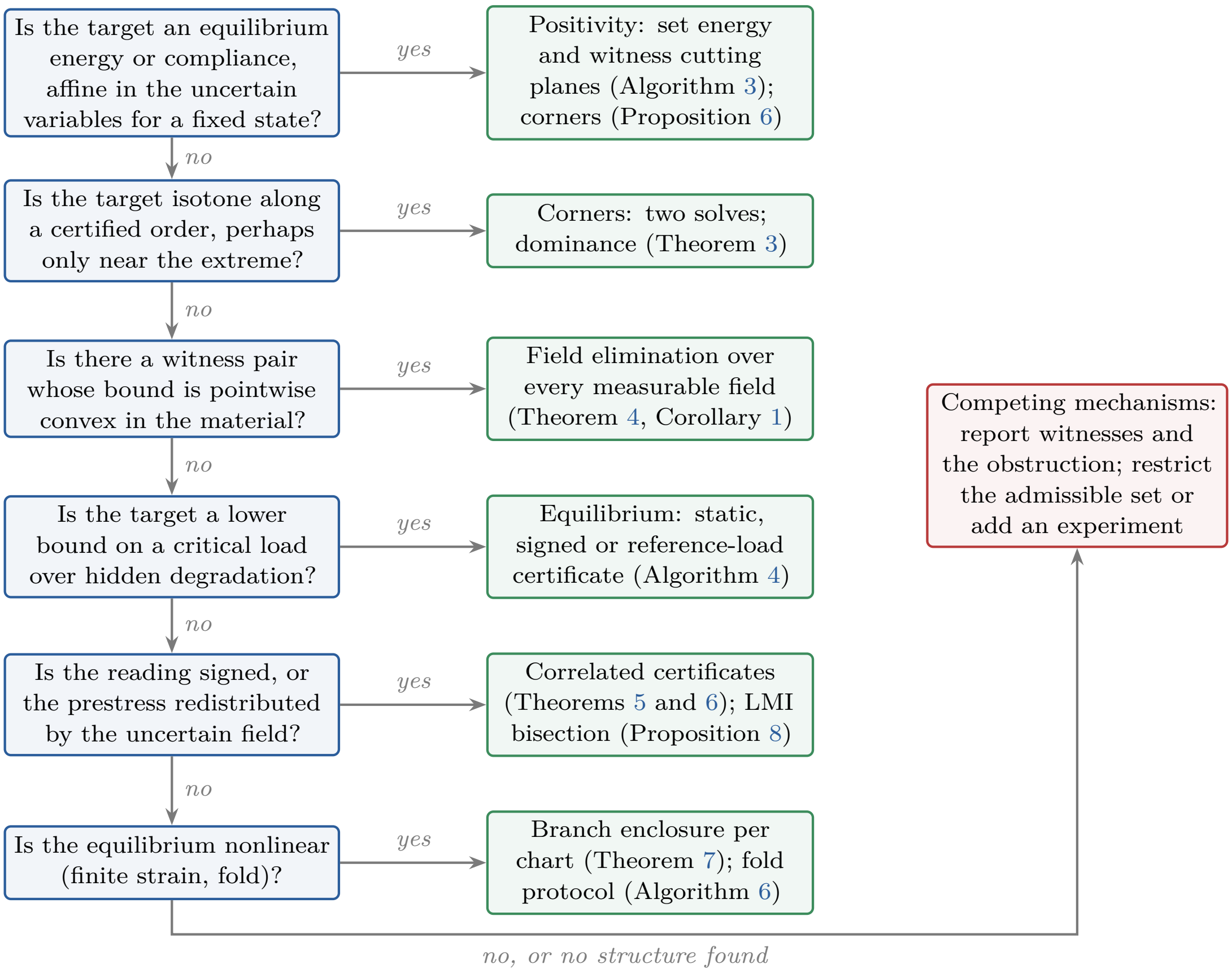

\Cref{alg:certify} constructs one certified interval with its witnesses. Its only problem-dependent step is the choice of certification mechanism, which \cref{fig:select} organises as a sequence of questions about the structure of the target, asked in order of cost. Each affirmative answer leads to a mechanism of \cref{sec:principles} whose cost does not depend on the number of uncertain variables; when every answer is negative, the competing mechanisms are themselves the result, and the admissible set must be restricted or an experiment added before a certificate can exist. Both sides of the interval are always constructed, so that every certificate is accompanied by witnesses that show how far it is from sharp.

\begin{algorithm}[t]
\caption{\textsc{Certify}: a certified interval with witnesses}\label{alg:certify}
\begin{algorithmic}[1]
\Require compatible set $\cL_k$; target $Q$
\State choose mechanisms by \cref{fig:select}
\State \textbf{upper side:} construct a certificate $Q\le U$ on $\cL_k$ (cutting planes, corner solve, field-independent witness pair with pointwise elimination, static stress certificate, signed or redistribution bound, LMI infeasibility, or branch enclosure)
\State \textbf{upper witness:} search $\cL_k$ for $\ell^+$ with large $Q(\ell^+)$; verify that $\ell^+\in\cL_k$ exactly (constraints and readings)
\State \textbf{lower side:} the same with reversed sign, giving $L$ and $\ell^-$
\State evaluate every certificate in outward-rounded interval or exact rational arithmetic
\State \Return $(L,U)$, $(\ell^-,\ell^+)$ and the gaps $U-Q(\ell^+)$ and $Q(\ell^-)-L$
\end{algorithmic}
\end{algorithm}

\subsection{Generic certificate constructions}

\Cref{alg:setenergy,alg:static} are the generic constructions behind the two principles. \Cref{alg:setenergy} uses only the concavity of \cref{prop:reduced}. Its lower end is the set energy of CSM extended by the load polytope, minimised by alternating a linear programme in the description with an equilibrium solve; its value is attained by an admissible description. Its upper end is a cutting-plane method: every computed state $u_i$ supplies an affine upper bound $\Pi(u_i;c,t)$ on the reduced energy, so the linear programme $U_k$ is a certificate whatever the accuracy of the states, and each new solve both sharpens the certificate and supplies a witness. \Cref{alg:static} uses only equilibrium. The data enter through equilibrated states; the barrier and the ratio $\beta$ are proposed by floating-point optimisation, and the inequality \eqref{eq:reference} is then verified over the whole domain and every admissible data pair in exact arithmetic.

\begin{algorithm}[t]
\caption{Set energy and witness cutting planes (positivity)}\label{alg:setenergy}
\begin{algorithmic}[1]
\Require energy $\Pi(u;c,t)=\sum_kc_k\int W_k(\nabla u)-f(t)^{\mathsf T}u$ with $W_k\ge0$; polytope $\cP$ of admissible $(c,t)$ (constitutive data, load box)
\State \textbf{lower end (set energy):} from $u_0$, alternate $(c,t)\gets\arg\min_{\cP}\Pi(u_i;\cdot)$ (a linear programme) and $u_{i+1}\gets$ equilibrium solve at $(c,t)$, until the admissible pair repeats; the value $\Phi(c,t)$ is attained by an admissible description
\State \textbf{upper end:} for states $u_1,\dots,u_k$, solve the linear programme $U_k=\max\{\sigma:\ \sigma\le\Pi(u_i;c,t),\ i\le k,\ (c,t)\in\cP\}$
\State solve equilibrium at the maximiser $(c_k,t_k)$, giving $u_{k+1}$ and the attained value $L_k=\Phi(c_k,t_k)\le\sup_\cP\Phi\le U_k$; stop when $(U_k-L_k)/|L_k|\le w_{\rm tol}$
\State \Return $U_k$ (certificate, valid for any states), $L_k$ and the set-energy value with their admissible witnesses
\end{algorithmic}
\end{algorithm}

\begin{algorithm}[t]
\caption{Static buckling certificate (equilibrium)}\label{alg:static}
\begin{algorithmic}[1]
\Require equilibrated stress data: a measured state $N_1=gQ_1$ and, if available, a reference state $N_0=gQ_0$, with bands on $Q_0,Q_1$; bending lower bound $a=kg$; trial load $p$
\State if no positive reference is available, average a measured state over the symmetry group of the specimen (\cref{prop:average}) and certify its sign by equilibrium
\State propose a barrier $h>0$ and a ratio $\beta$ by a finite linear or semidefinite programme on a grid
\State verify \eqref{eq:reference} on the whole domain for every $(Q_0,Q_1)$ in the bands, using the robust scalar reduction of \cref{app:proofs} and Bernstein subdivision in exact arithmetic
\State if verification fails, lower $p$ and repeat
\State \Return $P_{\rm cr}\ge p$ for every hidden field $g$; pair it with a compatible Ritz witness for the upper end
\end{algorithmic}
\end{algorithm}

\subsection{Safe testing protocols}

\begin{algorithm}[t]
\caption{Safe warm testing of a bifurcation}\label{alg:warm}
\begin{algorithmic}[1]
\Require affine pencil class; collocated load $f$ with certified first-mode visibility; certified lower bound $P_{\min}$ on the first critical load; reserve $\varrho\in(0,1)$; meter error $\epsilon$; budget $N$
\State $A\gets\varrho P_{\min}$ \Comment{safe for every compatible specimen}
\State read $C(0)$; for $i=1,\dots,N$, read $C(T_i)$ at Chebyshev nodes of $[0,A]$
\State upper bound: $P\le\min_i T_iC(T_i)/(C(T_i)-C(0))$ (\cref{lem:stieltjes}), sharpened by the moment test of \cref{prop:weyl}
\State lower bound: minimise the first pole over positive spectral measures that reproduce the readings within $\epsilon$, under the Weyl envelope and the visibility and gap priors
\State optionally update $P_{\min}$ and enlarge $A$, keeping the reserve; repeat
\State \Return the certified interval for $P$
\end{algorithmic}
\end{algorithm}

\begin{algorithm}[t]
\caption{Safe testing of a fold (bounded curvature $m\le c\le M$)}\label{alg:fold}
\begin{algorithmic}[1]
\Require stable seed $(x_0,p_0,k_0)$; curvature bounds $m,M$; control mode; safety factor $\theta<1$
\For{$i=0,1,\dots$}
  \State certified interval: $p_*\in[\,p_i+k_i^2/(2M),\ p_i+k_i^2/(2m)\,]$ \Comment{\cref{lem:k2}}
  \If{width $\le w_{\rm tol}$} \Return interval \EndIf
  \State \textbf{force control:} $p_{i+1}\gets p_i+\theta k_i^2/(2M)$; \quad \textbf{displacement control:} $x_{i+1}\gets x_i+\theta k_i/M$
  \State measure the new equilibrium and its tangent $k_{i+1}$
\EndFor
\end{algorithmic}
\end{algorithm}

\Cref{alg:warm} needs three priors: an affine pencil, a certified lower bound on the first critical load (for safety), and a certified visibility and gap (for the rate). In the case studies these come from \cref{sec:principles}: the redistribution bound, the Schur-complement test and the continuum lower bound of \cref{sec:case-plate}. \Cref{alg:fold} needs a curvature bracket on the relaxed load--displacement curve and positive stiffness in all secondary directions; \cref{sec:case-stvk} certifies both on a finite-strain plate.

\subsection{Verification discipline}\label{sec:method-verify}

Three rules govern every number reported in \cref{sec:cases}. First, certificates are evaluated in certified arithmetic: every bound is computed in outward-rounded interval arithmetic, in exact rational arithmetic, or, for polynomial inequalities on a domain, by Bernstein subdivision; floating-point optimisation is used only to propose witnesses, barriers and multipliers, never to establish bounds. Second, agreement between two computations that share an error source, such as the same code, discretisation or derivation, is not counted as validation, and each key number is reproduced by a separately written solver with a different discretisation or with exact arithmetic. Third, a certificate on a finite-element space is stated as a certificate for that space, and a continuum statement is made only when the argument is mesh-independent, as for \cref{thm:support,thm:static} or the continuum bounds of \cref{sec:case-plate}.
\Cref{app:verification} lists, for each case study, what was certified, by which method, and how it was independently confirmed.

\section{Case studies}\label{sec:cases}

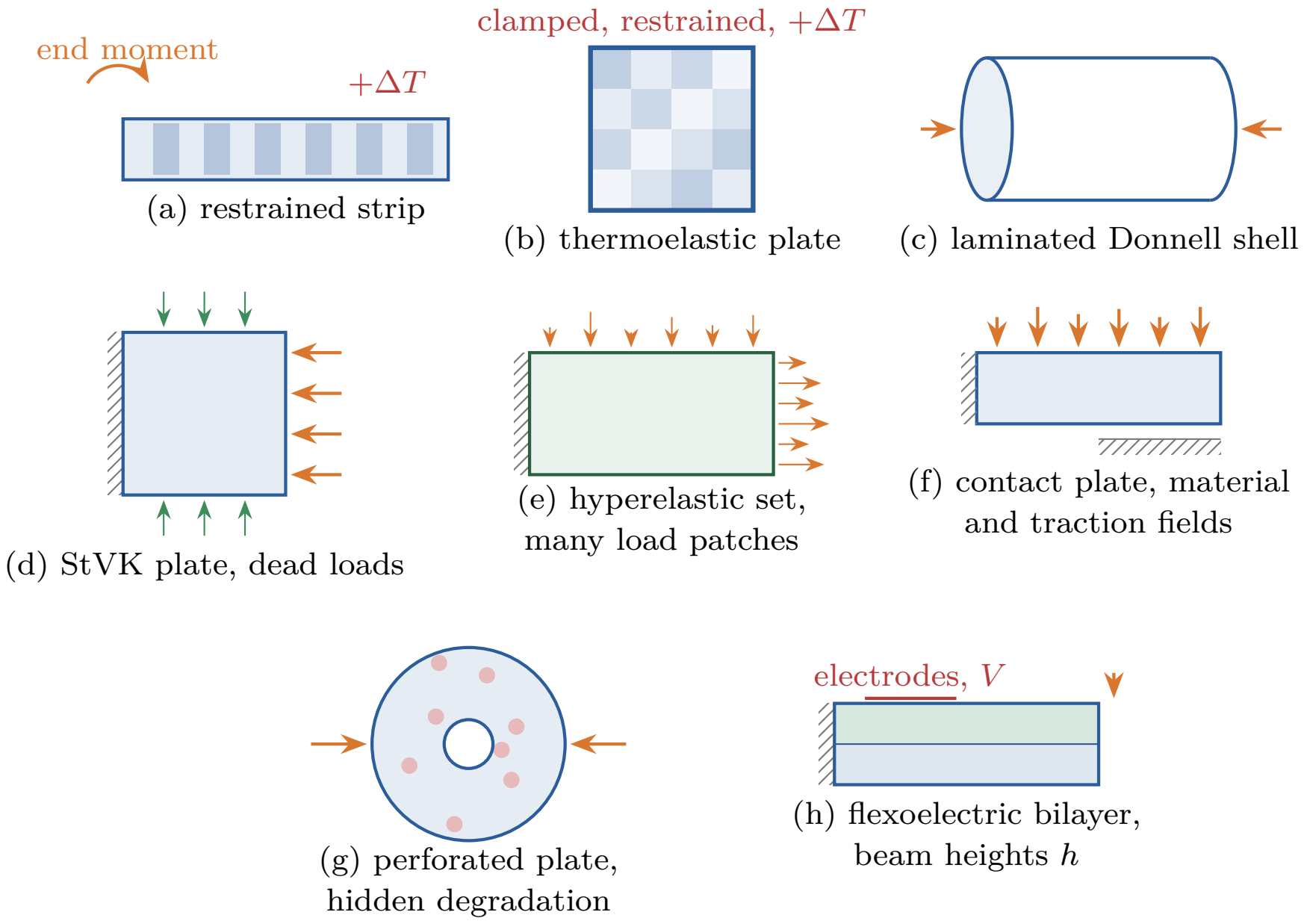
\begin{figure}[t]
\centering
\begin{tikzpicture}[scale=0.9, every node/.style={font=\scriptsize}]
\def\hatchwall#1#2#3{\fill[pattern=north east lines, pattern color=aspgrey] (#1-0.15,#2) rectangle (#1,#3);}
\begin{scope}[shift={(0,0)}]
  \fill[aspblue!12] (0,0) rectangle (3.2,0.6); \draw[aspblue,thick] (0,0) rectangle (3.2,0.6);
  \foreach \x in {0.3,0.8,...,2.9} \fill[aspblue!35] (\x,0.05) rectangle (\x+0.25,0.55);
  \draw[-{Stealth},thick,asporange] (-0.35,0.95) arc (150:30:0.35);
  \node[asporange] at (0.05,1.3) {end moment};
  \node[aspred] at (2.6,0.95) {$+\Delta T$};
  \node at (1.6,-0.3) {(a) restrained strip};
\end{scope}
\begin{scope}[shift={(4.6,-0.3)}]
  \foreach \i in {0,...,3} \foreach \j in {0,...,3} {\pgfmathsetmacro\c{mod(\i*7+\j*3,5)*6+6}\fill[aspblue!\c] (\i*0.4,\j*0.4) rectangle (\i*0.4+0.4,\j*0.4+0.4);}
  \draw[aspblue,very thick] (0,0) rectangle (1.6,1.6);
  \node[aspred] at (0.8,1.85) {clamped, restrained, $+\Delta T$};
  \node at (0.8,-0.3) {(b) thermoelastic plate};
\end{scope}
\begin{scope}[shift={(8.5,0.5)}]
  \draw[aspblue,thick,fill=aspblue!10] (0,0) ellipse (0.25 and 0.7); \draw[aspblue,thick] (0,0.7) -- (2.2,0.7); \draw[aspblue,thick] (0,-0.7) -- (2.2,-0.7);
  \draw[aspblue,thick] (2.2,0.7) arc (90:-90:0.25 and 0.7);
  \draw[-{Stealth},thick,asporange] (2.9,0) -- (2.5,0); \draw[-{Stealth},thick,asporange] (-0.65,0) -- (-0.3,0);
  \node at (1.1,-1.1) {(c) laminated Donnell shell};
\end{scope}
\begin{scope}[shift={(0,-3.1)}]
  \hatchwall{0}{0}{1.6}
  \fill[aspblue!12] (0,0) rectangle (1.6,1.6); \draw[aspblue,thick] (0,0) rectangle (1.6,1.6);
  \foreach \y in {0.2,0.6,1.0,1.4} \draw[-{Stealth},thick,asporange] (2.15,\y) -- (1.65,\y);
  \foreach \x in {0.4,0.8,1.2} {\draw[-{Stealth},aspgreen] (\x,2.0) -- (\x,1.65); \draw[-{Stealth},aspgreen] (\x,-0.4) -- (\x,-0.05);}
  \node at (0.8,-0.7) {(d) StVK plate, dead loads};
\end{scope}
\begin{scope}[shift={(4.0,-2.9)}]
  \hatchwall{0}{0}{1.2}
  \fill[aspgreen!12] (0,0) rectangle (2.4,1.2); \draw[aspgreen!70!black,thick] (0,0) rectangle (2.4,1.2);
  \foreach \y/\l in {0.1/0.45,0.3/0.3,0.5/0.5,0.7/0.35,0.9/0.42,1.1/0.28} \draw[-{Stealth},asporange] (2.45,\y) -- (2.45+\l,\y);
  \foreach \x/\l in {0.2/0.2,0.6/0.35,1.0/0.15,1.4/0.3,1.8/0.22,2.2/0.32} \draw[-{Stealth},asporange] (\x,1.25+\l) -- (\x,1.25);
  \node[align=center] at (1.3,-0.45) {(e) hyperelastic set,\\ many load patches};
\end{scope}
\begin{scope}[shift={(8.4,-2.7)}]
  \fill[aspblue!12] (0,0.3) rectangle (2.4,1.0); \draw[aspblue,thick] (0,0.3) rectangle (2.4,1.0);
  \hatchwall{0}{0.3}{1.0}
  \fill[pattern=north east lines, pattern color=aspgrey] (1.2,0.0) rectangle (2.4,0.15); \draw[aspgrey] (1.2,0.15) -- (2.4,0.15);
  \foreach \x/\l in {0.2/0.3,0.6/0.4,1.0/0.33,1.4/0.38,1.8/0.3,2.2/0.4} \draw[-{Stealth},thick,asporange] (\x,1.05+\l) -- (\x,1.05);
  \node[align=center] at (1.2,-0.45) {(f) contact plate, material\\ and traction fields};
\end{scope}
\begin{scope}[shift={(3.4,-5.55)}]
  \fill[aspblue!12] (0,0) circle (0.95); \fill[white] (0,0) circle (0.24);
  \foreach \a/\r in {20/0.5,75/0.7,140/0.42,200/0.62,260/0.8,320/0.55,110/0.85,350/0.33} \fill[aspred!35] (\a:\r) circle (0.08);
  \draw[aspblue,thick] (0,0) circle (0.95); \draw[aspblue,thick] (0,0) circle (0.24);
  \draw[-{Stealth},thick,asporange] (-1.55,0) -- (-1.0,0); \draw[-{Stealth},thick,asporange] (1.55,0) -- (1.0,0);
  \node[align=center] at (0,-1.35) {(g) perforated plate,\\ hidden degradation};
\end{scope}
\begin{scope}[shift={(7.0,-5.95)}]
  \hatchwall{0}{0}{0.8}
  \fill[aspgreen!20] (0,0.4) rectangle (2.6,0.8); \fill[aspblue!15] (0,0) rectangle (2.6,0.4); \draw[aspblue,thick] (0,0) rectangle (2.6,0.8);
  \draw[aspblue] (0,0.4) -- (2.6,0.4);
  \draw[-{Stealth},thick,asporange] (2.75,1.1) -- (2.75,0.85);
  \draw[aspred,thick] (0.3,0.85) -- (1.2,0.85); \node[aspred] at (0.75,1.05) {electrodes, $V$};
  \node[align=center] at (1.3,-0.5) {(h) flexoelectric bilayer,\\ beam heights $h$};
\end{scope}
\end{tikzpicture}
\caption{Case studies. (a) Restrained strip whose modulus field controls bending and redistributed prestress (\cref{sec:case-strip}). (b) Clamped restrained plate under heating (\cref{sec:case-plate}). (c) Laminated cylinder under axial compression (\cref{sec:case-shell}). (d) Left-clamped St Venant--Kirchhoff plate under dead tractions (\cref{sec:case-stvk}). (e) Plate with an admissible set of hyperelastic laws under many independent dead-load patches (\cref{sec:case-hyper}). (f) Elastic plate in unilateral contact with uncertain material and traction fields (\cref{sec:case-contact}). (g) Perforated plate with a hidden degradation field (\cref{sec:case-kirsch}). (h) Clamped piezo-flexoelectric bilayer read by a voltmeter of unknown gain and offset (\cref{sec:case-flexo}).}
\label{fig:cases}
\end{figure}

Eight case studies show the framework at work across different mechanics (\cref{fig:cases}). They are ordered from information to certification: the first three concern what experiments can certify about critical loads, the next three certify predictions over high- or infinite-dimensional admissible sets of materials and loads, and the last two concern hidden degradation and the measuring instrument. Each states its admissible set, readings and target, reports witnesses beside certificates, and closes with what it establishes. \Cref{tab:cases} summarises them by the dimension of the admissible set and the cost of certification.

\subsection{Restrained strip: information rates, joint data and switches}\label{sec:case-strip}

\paragraph{Setting.}
The restrained strip of \cref{sec:rates-strip} has admissible set $\cK_\delta$, cold moment-prescribed compliances or warm end-moment compliances as readings, and the first buckling temperature as target. The example checks the ingredients of the rate theorems with independent solvers, and then uses the same strip to test how data combine and how information crosses a contact switch.

\paragraph{Stieltjes structure.}
For the smooth admissible field $a\propto1+0.03\sin2\pi x+0.02\cos3\pi x+0.015x^2$, the end-moment compliance was computed by shooting on the reduced string equation, by a cubic-Hermite finite-element solution of the full bending problem $\int\mu u''v''-T\int u'v'=-v'(0)$, and by the modal sum \eqref{eq:stieltjes} over the first 40 string eigenpairs. \Cref{tab:strip-check} reports the results. The two direct methods agree to the finite-element error. The modal sum differs by a temperature-independent $5.04\times10^{-3}$, which equals the omitted tail $\sum_{j>40}2/(\pi^2j^2)\approx5.07\times10^{-3}$. The identity $C=(1-m)/T$ holds to all digits.

\begin{table}[t]
\centering\small
\caption{End-moment compliance of a heterogeneous strip by three independent methods.}\label{tab:strip-check}
\begin{tabular}{lccc}
\toprule
$T$ & string ODE & Hermite FE (400 elements) & modal sum, 40 poles\\
\midrule
0 & 0.337371440794 & 0.337371444734 & 0.3323310887\\
3 & 0.432308410752 & 0.432308423272 & 0.4272677474\\
7 & 0.850334297757 & 0.850334298388 & 0.8452932192\\
9.5 & 5.525127636096 & 5.525119149358 & 5.5200862980\\
\bottomrule
\end{tabular}
\end{table}

\begin{figure}[t]
\centering
\includegraphics[width=\textwidth]{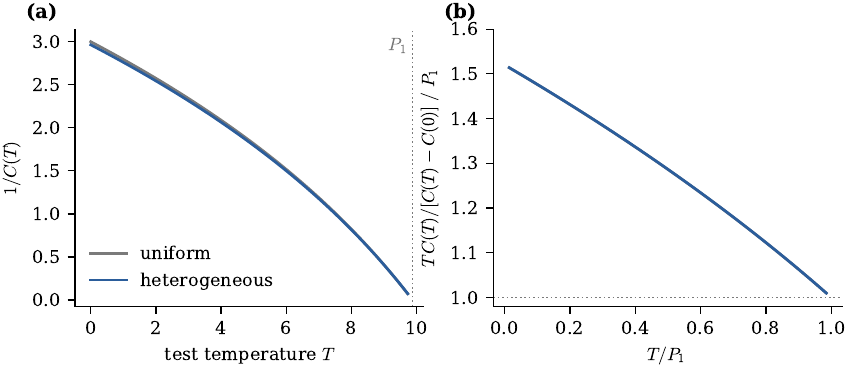}
\caption{Warm end-moment readings on the restrained strip. (a) Reciprocal compliance $1/C(T)$ for a uniform and a heterogeneous admissible field; it is concave and vanishes at the first buckling temperature. (b) The certified two-reading upper bound $T\,C(T)/[C(T)-C(0)]$ of \cref{lem:stieltjes}, normalised by the true buckling temperature.}
\label{fig:strip-warm}
\end{figure}

\Cref{fig:strip-warm}(a) shows that $1/C(T)$ is concave and vanishes at the buckling temperature. The heterogeneous and uniform fields are within $0.1\%$ of each other, $P_1=9.87687$ against $\pi^2=9.86960$. \Cref{fig:strip-warm}(b) shows the two-reading bound of \cref{lem:stieltjes}. It holds for every second temperature and approaches $P_1$ as the test approaches the instability. This is the elementary form of the warm advantage.

\paragraph{Cold pairs.}
At $\delta=1/20$, the fields described in \cref{app:cold} have identical cold reports for $N=2m+1$ readings. Their buckling temperatures were computed with 40-digit transfer matrices for the piecewise-constant string. The separations are $1.68\times10^{-3}$, $3.38\times10^{-4}$, $8.05\times10^{-5}$, $1.99\times10^{-5}$ and $4.96\times10^{-6}$ for $m=2,4,8,16,32$. The quantity $m^2\cdot\text{separation}/\delta^2$ tends to $2.03$ (\cref{fig:rates}a), so the $\delta^2/N^2$ law of \cref{thm:cold} is visible already at modest $N$. For the sine load of \cref{rem:sine}, the second-order limit $(\pi^2-P)/\delta^2$ for a two-term admissible field, computed by an independent eigenvalue solver, is $3.15764$, $3.15812$ and $3.15823$ at $\delta=0.02$, $0.01$ and $0.005$, against the predicted limit $3.158273$.

\paragraph{Joint cold--warm certificate.}
Consider a two-phase strip with reciprocal bending moduli $a\in\{1,2\}$, every measurable layout admitted, in which a cold test fixes the volume fraction $1/5$ of the stiff phase and one warm compliance reading is taken at the safe load $t=2/5$. \Cref{prop:joint} certifies the critical load in $[0.615385,\ 0.617418]$. Physical witnesses show that the best certificate from the warm reading alone has width at least $0.005170$ and from the cold datum alone at least $0.1034$; the joint certificate is narrower by factors of at least $2.54$ and $50.9$, and it excludes a part of the intersection of the two separate intervals. The Navier-supported square plate gives $[0.685401,\ 0.698379]$ with factors $1.57$ and $13.8$. A second reading at the jointly safe load $0.614$ for the strip, or $0.682$ for the plate, contracts the certified width by at least $99.6$ and $27.4$ times, respectively. The advantage over the separate certificates persists under an absolute reading error of $5\times10^{-6}$, and the next loads remain safe within that error budget.

\paragraph{Information across a contact switch.}
Add a unilateral rotational stop at one end, with $1-\delta\le a\le1+\delta$, $\delta=1/5$. With zero offset, the uniform field and $a=1-\delta\cos2\pi x$, with critical loads $9.86960$ and $8.74039$, give identical engaged reports at every subcritical load, as \cref{prop:switch}(i) states. With an offset $d=10^{-5}$ the engaged reactions at $T=1$ are $1.0279402\times10^{-3}$ and $1.0286311\times10^{-3}$, and the lift-off loads $2.02569$ and $2.02585$ differ, so the reaction carries the free compliance and the warm rate applies before lift-off. A $5\%$ softening link after release leaves, for the uniform reference, the floor $\pi^2/21=0.469981$ under infinitely informative pre-switch measurement.

\paragraph{What it establishes.}
Both readings are physical and inexpensive, and both see the same field; the difference in information is structural. The warm compliance is a Stieltjes function whose poles are the buckling temperatures, whereas the cold compliance is a moment of the field. Cold and warm data enter one Schur complement, so their combination is worth more than the intersection of what each certifies. A contact switch is crossed by the reaction channel when the instrument has an offset, and a constitutive change at the switch leaves a floor that no prior measurement removes.

\subsection{Thermoelastic plates with indeterminate prestress}\label{sec:case-plate}

\paragraph{Setting.}
A clamped square plate is restrained in its plane and heated uniformly, and one modulus field $\mu$ scales both the bending and the membrane stiffness, so that the field redistributes the thermal prestress. The admissible set contains every field with pointwise contrast $\pm\delta$ about the uniform plate, either as 256 element moduli on a $16\times16$ conforming discretisation or as every measurable field, and the target is the first critical temperature relative to the uniform plate. The question is whether the buckling temperature can be certified over the whole class, and how much two bulk readings buy.

\begin{figure}[t]
\centering
\includegraphics[width=0.55\textwidth]{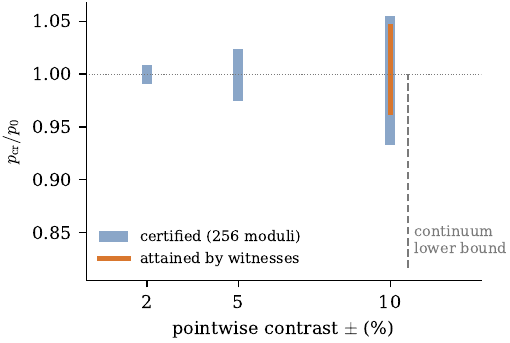}
\caption{Certified intervals for the first critical temperature of the clamped thermoelastic plate (256 element moduli) against pointwise contrast. The narrow bar shows the interval attained by witnesses at $\pm10\%$; the dashed line is the continuum lower bound for every measurable field.}
\label{fig:thermo}
\end{figure}

\paragraph{Certified intervals.}
The pencil is not affine, so \cref{prop:quasiconcave} does not apply. The certificate combines the signed redistribution bound of \cref{thm:redistribution}, a compatible Schur-complement test that splits off the nominal first mode, and a signed quadratic bound that uses the same material coordinates in the diagonal and mode-adaptation terms, so that the correlation between bending and redistribution is retained. \Cref{tab:thermo} and \cref{fig:thermo} report the results. At $\pm10\%$ the certified interval $[0.933,1.0553]$ contains the attained witness interval $[0.9631,1.0455]$, so the certificate is within a few per cent of the true range. Treating the prestress as frozen, or as locally determined by the field, overstates the width by a factor of $2.2$--$2.4$: redistribution is correlated with bending, and ignoring the correlation is costly.

\begin{table}[t]
\centering\small
\caption{Thermoelastic plate with indeterminate prestress: first critical temperature relative to the uniform plate.}\label{tab:thermo}
\begin{tabular}{p{6.4cm}ll}
\toprule
Admissible set & Certified interval & Attained by witnesses\\
\midrule
256 element moduli, $\pm10\%$ & $[0.933,\ 1.0553]$ & $[0.9631,\ 1.0455]$\\
256 element moduli, $\pm5\%$ & $[0.9750,\ 1.0237]$ & \\
256 element moduli, $\pm2\%$ & $[0.9910,\ 1.0087]$ & \\
every measurable field, $\pm10\%$ (continuum) & lower bound $0.81706$ & \\
every measurable field, $\pm10\%$, two bulk readings (continuum) & $[0.99264,\ 1.00696]$ & \\
\bottomrule
\end{tabular}
\end{table}

\paragraph{Continuum certificate and bulk readings.}
Without any discretisation of the field, a continuum certificate gives $p_{\rm cr}/p_0\ge0.81706$ for every measurable field in the $\pm10\%$ class, from a Gagliardo--Nirenberg bound for the redistribution term and the two-channel correlation of \cref{thm:redistribution}. Let $\theta_a$ be the normalised relaxed thermal membrane energy and $\bar\mu$ the mean modulus. Membrane equilibrium and the divergence inf--sup inequality on the square~\cite{costabel2015} give
\[
0.19438\,\|\mu-\bar\mu\|_{L^2}^2\ \le\ \bar\mu-\theta_a\ \le\ \tfrac{13}{18}\,\|\mu-\bar\mu\|_{L^2}^2
\]
for every measurable field in the class, so two bulk readings constrain the whole field in mean square without reconstructing it. As a declared synthetic calibration, take an exact mean and a certified energy gap of at most $10^{-5}$. The RMS variation is then at most $0.718\%$, while pointwise contrast can still be $10\%$, and the continuum buckling interval contracts to $[0.99264,1.00696]$. Witness fields with ratios $(\bar\mu-\theta_a)/\|\mu-\bar\mu\|^2$ between $0.42$ and $0.61$ confirm that the two constants are not loose by orders of magnitude. The prediction is certified, but the field is not identified.

\paragraph{Warm readings and the Navier square.}
For a fixed collocated pressure, \cref{lem:stieltjes} applies to the plate, and two safe readings bound the critical temperature from above; a certified uniform envelope $|s_j|\le2.371/j$ for the inverse critical temperatures of the clamped plate gives $\alpha=1$ in \cref{prop:weyl}. The key step of \cref{thm:navier}, the cancellation of the prestress derivative at the matching tags, was checked independently with a spectral Galerkin model that solves the membrane problem for each field, with $18\times19$ functions per membrane component, a $14\times14$ sine basis for the plate and $144^2$ quadrature points (\cref{tab:navier}).

\begin{table}[t]
\centering\small
\caption{Navier plate: material derivatives of warm compliance, full model (finite differences) against the closed form $-b_j^2/[4(p_j-T)^2]$.}\label{tab:navier}
\begin{tabular}{llccc}
\toprule
direction & $T$ & full model & closed form & $DP$ (closed form)\\
\midrule
$q_0$, tag $(2,2)$ & 0 & $-0.0625000$ & $-1/16$ & \multirow{3}{*}{$\tfrac12$ (FD: $0.50000000$)}\\
 & 1 & $-0.2500000$ & $-1/4$ & \\
 & 1.7 & $-2.777778$ & $-25/9$ & \\
\midrule
$q_1$, tag $(6,8)$ & 0 & $-1.73611\times10^{-7}$ & $-1.73611\times10^{-7}$ & \multirow{3}{*}{$0$ (FD: $0.00000000$)}\\
 & 1 & $-1.88380\times10^{-7}$ & $-1.88380\times10^{-7}$ & \\
 & 1.7 & $-1.99857\times10^{-7}$ & $-1.99869\times10^{-7}$ & \\
\bottomrule
\end{tabular}
\end{table}

\paragraph{What it establishes.}
Thermal buckling with indeterminate prestress can be certified over every field in a contrast class, discrete or continuum, provided the certificates respect the shared field. Bulk readings constrain the field in an averaged norm that suffices for the prediction, and the information-rate theory of \cref{sec:rates} carries over to two dimensions.

\subsection{Laminated cylindrical shells}\label{sec:case-shell}

\paragraph{Setting.}
The admissible set contains homogeneous laminates in a stiffness box, symmetric orthotropic, symmetric, or with extension--bending coupling, on a Donnell cylinder under axial compression. Each cold modal pressure reading returns $P(u,v)$ of \eqref{eq:donnell} at one wave vector, and the target is the first axial buckling load on the periodic lattice of wave vectors. The question is how many readings certify the load whatever the stacking sequence, and why.

\begin{figure}[t]
\centering
\includegraphics[width=0.55\textwidth]{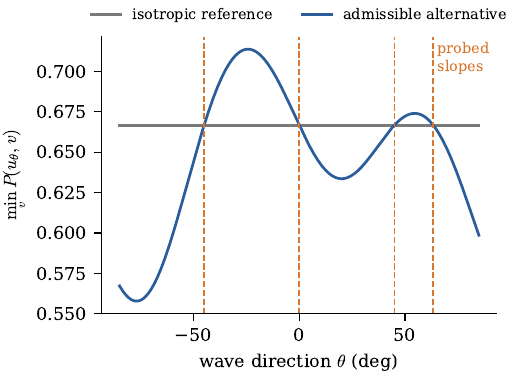}
\caption{Direction-resolved critical load $\min_vP(u_\theta,v)$ for the isotropic reference laminate and an admissible alternative. The alternative's bending quartic is perturbed by a quartic vanishing at the four probed slopes ($\tan\theta=-1,0,1,2$). The two coincide at every probed direction, at every radial scale, while the minimum of the alternative is lower.}
\label{fig:shell}
\end{figure}

\paragraph{Results.}
Formula \eqref{eq:donnell} agrees with a brute-force condensation of the in-plane amplitudes for 200 random positive laminates, half with coupling, to a maximum relative difference of $7.7\times10^{-16}$, and the isotropic case gives the classical value $1/\sqrt{3(1-\nu^2)}$. The reading plans of \cref{cor:counts} recover the critical load to $4\times10^{-15}$ for thickness ratios from $10^{-2}$ to $10^{-5}$. With reading errors of relative size $\epsilon=10^{-3}$, the error in the critical load stays below $5.2\epsilon$, $3.9\epsilon$ and $2.8\epsilon$ for orthotropic, symmetric and coupled laminates, with no growth as the shell gets thinner. Readings at four directions leave an admissible alternative whose critical load is lower by $16\%$ at every thickness (\cref{fig:shell}). At a single radial scale with $\xi=0.2$, the readings match to nine digits while the critical-load ratio is $0.98601$, the continuous value. The threshold equivalence of \cref{prop:threshold} held in all 1200 tested cases, 300 random coupled laminates at four thresholds each.

\paragraph{What it establishes.}
The minimal admissible information for laminated shell buckling is three quartic forms on the circle: 15, 10 or 6 numbers depending on the laminate class, independent of the number of plies and uniform in thickness. Deciding a threshold needs only five readings. Both counts are sharp, and the obstructions show which experimental diversity, angular or radial, each reading supplies.

\subsection{A finite-strain St Venant--Kirchhoff plate}\label{sec:case-stvk}

\paragraph{Setting.}
The specimen is the unit square in plane strain, with St Venant--Kirchhoff density, shear modulus $1$ and normalised Lam\'e parameter $\lambda=\tfrac32$, clamped on its left edge. The nominal state $F_0=\operatorname{diag}(0.95,1)$, a $5\%$ compression, is held by the tractions $P(F_0)n$ on the free sides, with axial traction $-0.16209375$ and top traction $-0.073125$. The admissible set contains element modulus fields, a common multiplier of both Lam\'e coefficients with mean one, together with the two dead-load amplitudes. The question is whether certification survives a nonlinear equilibrium in which order, convexity and even stability are not given in advance, and how the fold theory of \cref{sec:rates-fold} applies to an actual finite-element plate.

\paragraph{Order and its end.}
Along the certified branch, the derivative of the axial reading with respect to the horizontal load has a certified sign (\cref{lem:adjoint}). The effect of the top load, by contrast, reverses with the material field, so that coordinate must stay in a joint comparison. The minimum of the axial reading is attained at a vertex. Its maximiser is interior and near-uniform: on a $32\times32$ mesh, for the tested two-mode family, every maximiser has coefficients with $|s|+|t|<0.02$, as positivity predicts for a concave reading.

\paragraph{Compatible branch certificates.}
\Cref{thm:branch}, with a contraction on compatible gradients, certifies the cases in \cref{tab:branch}. In each, the branch exists and is locally unique and stable over the whole box, with bounded readings and bounded true tangent sensitivities. The pointwise material tangent at the compressed state has a negative eigenvalue, $-0.120625$, yet the assembled compatible operator is provably positive. Attained witnesses show that the certified reading widths overestimate the true widths by at most $7\%$. Under refinement, the certifiable radius in this norm shrinks like $1/\log n$ for rough fields, which motivates the continuum statements below.

\begin{table}[t]
\centering\small
\caption{Compatible branch certificates for the StVK plate.}\label{tab:branch}
\begin{tabular}{lccc}
\toprule
Reference state & Parameters & Radius & Certified margin relative to $K_0$\\
\midrule
$5\%$ compression & 128 & $\pm1\%$ & $0.4190$\\
$5\%$ compression & 288 & $\pm1\%$ & $0.2284$\\
$30\%$ extension, $30\%$ transverse compression & 128 & $\pm1\%$ & $0.3422$\\
\bottomrule
\end{tabular}
\end{table}

\begin{figure}[t]
\centering
\includegraphics[width=0.82\textwidth]{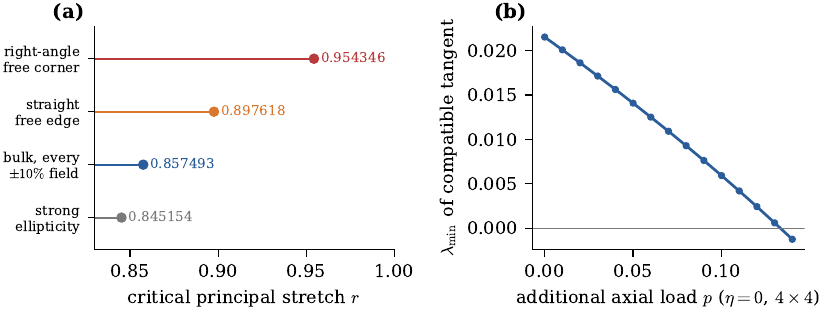}
\caption{StVK plate: stability. (a) Exact critical stretches of the four stability mechanisms (\cref{tab:hierarchy}). (b) Centred loading ($\eta=0$, $4\times4$ mesh): smallest eigenvalue of the compatible tangent against the additional axial load; its mode is exactly odd and invisible to the axial reading.}
\label{fig:stvk}
\end{figure}

\paragraph{A hierarchy of stability mechanisms.}
Material uncertainty interacts with stability through four distinct mechanisms, each with an exact threshold (\cref{tab:hierarchy}, \cref{fig:stvk}a).

\begin{theorem}[Sharp bulk coercivity]\label{thm:bulk}
For the two-dimensional StVK material with common multiplier $m\in[1-\delta,1+\delta]$ and normalised Lam\'e parameter $\lambda\ge0$, consider deformation gradients with smallest principal stretch at least $r$. The sharp universal coercivity constant of the compatible tangent over every measurable field is
\[
c(r,\delta)=(2+\lambda-\delta)\,r^2-(1+\lambda).
\]
A compatible checkerboard attains it, with rotation in the stiff phase and traceless shear in the soft phase.
\end{theorem}
\begin{proof}[Proof sketch]
On compatible fields with zero trace, $\int\det\nabla v=0$, so the tangent may be translated by $2\tau\det\nabla v$ for any $\tau$. One then optimises the pointwise inequality $mA(F)[H,H]+2\tau\det H\ge c|H|^2$ over $\tau$ and $m$~\cite{ball1977}. The checkerboard realises equality in the limit of fine phases.
\end{proof}

For a free wedge of opening $\alpha$ and the homogeneous form $\int a|\nabla v|^2+b(\operatorname{div}v)^2-2s\det\nabla v$, the sharp coercivity constant is
\[
c_\alpha=a-\tfrac14\Bigl(\sqrt{B_\alpha^2+8bs(1+\nu_\alpha)}-B_\alpha\Bigr),\qquad \nu_\alpha=\frac{|\sin\alpha|}{\alpha},\quad B_\alpha=(3-\nu_\alpha)b-2s .
\]
The proof reduces the Mellin problem to two scalar determinants. Their nonzero-frequency zeros cannot precede the zero-frequency one, because $\sinh(\omega\alpha)>\omega\alpha$. An independent Mellin computation agrees with the formula to $10^{-4}$ at four openings.

\begin{table}[t]
\centering\small
\caption{Critical principal stretch under equibiaxial compression ($\lambda=1.5$; contrast $\delta=0.1$ where the field is uncertain). All values are exact.}\label{tab:hierarchy}
\begin{tabular}{lll}
\toprule
Mechanism & Critical stretch & Character\\
\midrule
pointwise strong ellipticity & $\sqrt{5/7}=0.845154$ & constitutive\\
bulk, every $\pm10\%$ field & $\sqrt{25/34}=0.857493$ & material field (\cref{thm:bulk})\\
straight free edge, homogeneous material & $0.897618$ & boundary\\
right-angle free corner, homogeneous material & $0.954346$ & boundary (wedge formula)\\
\bottomrule
\end{tabular}
\end{table}

Two consequences matter for certification. Local stability does not imply stability over an uncertain field: at stretch $0.85$ every material point is strongly elliptic, yet a mean-one checkerboard has compatible tangent quotient tending to $-0.0435$, a quotient invariant under rescaling into an arbitrarily small region. Nor do local tests imply global stability: a $3{:}1$ plate at the same nominal state passes every bulk, edge and corner test, but an explicit compatible bending variation has tangent energy $-830077/144400<0$. A certificate must therefore combine constitutive, field, boundary and global spectral information. Loss of ellipticity through microstructure is classical~\cite{geymonat1993}; what is specific here is the exact constant over the admissible class, together with its attaining compatible field.

\paragraph{Continuum coercivity and its limit.}
At the nominal state, for every measurable modulus field with $0.9\le m\le1.1$ and every compatible variation satisfying the clamp,
\[
\int_\Omega mA(F_0)[\nabla v,\nabla v]\dd x\ \ge\ 0.02\int_\Omega|\nabla v|^2\dd x .
\]
The certificate uses the wedge inequality on the complement of 98 coarse-cell averages, closed by equilibrated flux witnesses, and its size is independent of the number of material parameters. A uniform bound on the largest strain of the predictor is, by contrast, impossible over measurable fields: the admissible field $1+\delta\cos2\theta$ on an annulus $\varepsilon<\rho<R$ produces a central gradient of order $\delta c_2\log(R/\varepsilon)$, with $c_2\ge5187/438640$. Nonlinear certification over rough fields must therefore control mechanically relevant quantities, such as stretch floors and compressive stress in the current configuration, rather than every gradient component.

\begin{figure}[t]
\centering
\includegraphics[width=\textwidth]{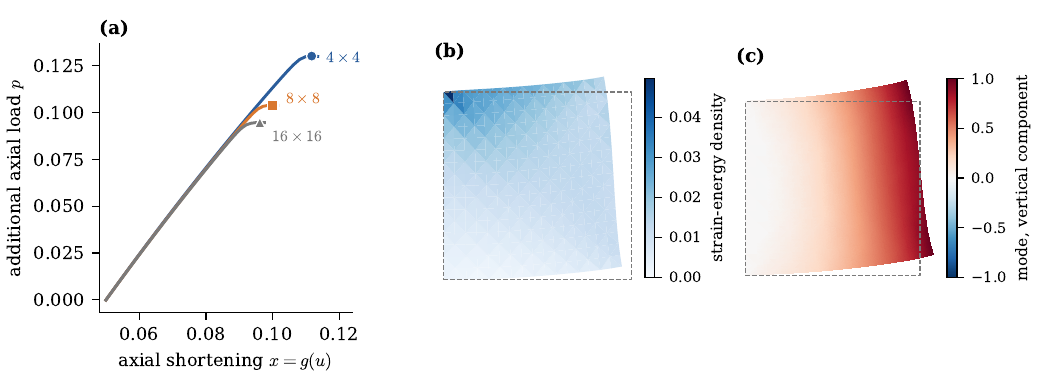}
\caption{StVK plate, mechanics of the fold. (a) Additional axial load against axial shortening under the biased loading on three meshes; dots mark the folds. (b) Deformed $16\times16$ plate at the fold ($p=0.094618$), coloured by strain-energy density; the undeformed outline is dashed. (c) Centred loading on the $16\times16$ mesh: the critical mode at $p=0.10081$, a lateral sway coloured by its vertical component; it is odd under reflection about the horizontal midline and orthogonal to the axial load.}
\label{fig:stvk-mech}
\end{figure}

\paragraph{A certified fold, and a symmetry obstruction.}
On the centred loading, reflection through the horizontal midline is a symmetry. On a $4\times4$ P1 mesh with alternating diagonals, the lowest tangent mode is exactly odd, with parity $-1.000$ and overlap with the axial load of order $10^{-16}$, and it crosses zero between $p=0.13$ and $0.14$ of additional axial load (\cref{fig:stvk}b). The axial reading is blind to this instability, as \cref{rem:unfolding} predicts. On the $16\times16$ mesh the centred instability occurs at $p=0.10081$, with the odd sway mode shown in \cref{fig:stvk-mech}(c).

A top-edge bias $\eta=6\times10^{-4}$, within the original load allowance, breaks the symmetry, and the instability becomes a fold visible in the axial shortening $x=g(u)$ (\cref{fig:stvk-mech}a). \Cref{tab:fold} reports the validated fold loads. On both validated meshes, interval checks establish the full finite-element equilibrium, positive stiffness in all secondary directions $\ker g$, and positive curvature of the relaxed load--shortening curve, so the safe-testing bounds of \cref{thm:fold-bounded} apply with the certified curvature brackets. An independent P1 implementation, with analytic tangent, bordered continuation and bisection on $\dd p/\dd x$, reproduces both enclosures to all certified digits and gives the $16\times16$ value. The fold load decreases under refinement, with differences shrinking by a factor of about $2.8$; the certificates are for each discrete space, and the continuum fold is not certified. \Cref{fig:stvk-mech}(b) shows the deformed plate at the $16\times16$ fold with its strain-energy density, which concentrates at the upper clamped corner.

\begin{table}[t]
\centering\small
\caption{Validated fold of the biased StVK plate ($\eta=6\times10^{-4}$): additional axial load $p_*$, curvature of the load--shortening curve, and smallest secondary stiffness.}\label{tab:fold}
\setlength{\tabcolsep}{4pt}
\begin{tabular}{lcccc}
\toprule
Mesh & certified $p_*$ & independent $p_*$ & curvature (certified; FD) & secondary stiffness\\
\midrule
$4\times4$ & $[0.130084129,\ 0.130084132]$ & $0.130084131$ & $[69,236]$; $152$ & $>0.0059$; $0.0110$\\
$8\times8$ & $[0.103890552,\ 0.103890554]$ & $0.103890553$ & $[6.8,186]$; $96$ & $>0.0059$; $0.0130$\\
$16\times16$ & -- & $0.094618$ & --; $76$ & --; $0.0141$\\
\bottomrule
\end{tabular}
\end{table}

\paragraph{What it establishes.}
At finite strain, certificates must be compatible, with branch enclosures rather than pointwise tangents, and they must combine several stability mechanisms with distinct exact thresholds. The fold theory applies to an actual finite-element plate once the branch and the secondary stiffness are certified. The symmetric benchmark is exactly the case in which the natural work-conjugate reading cannot see the instability; an imperfection makes it visible, at the price of weaker certification constants.

\subsection{An admissible set of hyperelastic laws under many dead loads}\label{sec:case-hyper}

\paragraph{Setting.}
This example carries the constitutive sets of CSM~\cite{lone2026csm} to finite strain and joins them with a high-dimensional load description. A plane-strain plate $(0,2)\times(0,1)$, clamped on its left edge, is loaded by dead tractions on its right and top edges. The strain-energy density is $W(F;c)=\sum_{k=1}^nc_kW_k(F)$ with the basis
\[
W_k\in\Bigl\{\tfrac1p\kappa_1^p,\ \tfrac1p\kappa_2^p,\ \kappa_3^p\Bigr\}_{p=1}^{P},\qquad \kappa_1=I_1-3-2\ln J,\quad \kappa_2=I_2-3-4\ln J,\quad \kappa_3=(\ln J)^2 ,
\]
with three-dimensional invariants at $C_{33}=1$ and $n=3P$. Every $W_k$ is nonnegative and stress-free in the reference state, so \cref{prop:reduced} applies: the minimised energy $\Phi(c,t)$ is jointly concave in the material coefficients and the load amplitudes and nondecreasing in every $c_k$. The constitutive set is defined by data, as in CSM: synthetic stress records of stretch tests $F=\operatorname{diag}(\lambda,\lambda^{-0.4})$ with $\lambda=1.05$--$1.2$, equibiaxial tests with $\lambda=1.05$, $1.1$ and simple-shear tests with $\gamma=0.1$--$0.3$, generated by the law with $c_1=1$, $c_2=0.2$, $c_3=1.5$, $c_4=0.3$ and all other coefficients zero, with every law admitted whose $18$ nonzero stress values lie within $2\%+0.002$ of the records and whose coefficients lie in $[0,5]$. Since stresses are linear in $c$, this is a polytope. The loads are split into $m$ patches with independent amplitudes in boxes: right-edge normal traction in $[0.25,0.35]$, top normal traction in $[-0.03,0]$, and tangential tractions within $\pm0.01$ on both edges. The target is the equilibrium (minimum potential) energy over every admissible law and every admissible load field.

\paragraph{Certificates.}
\Cref{alg:setenergy} computes both ends, and they have different status. The upper end is the maximum of a concave function over a polytope. Every computed state $u_i$ gives the bound $\Phi(c,t)\le\Pi(u_i;c,t)$ for every admissible pair, so the cutting-plane value $U_k$ is a certified upper bound on the largest equilibrium energy over the whole admissible set, whatever the accuracy of the states; the solves only tighten it. The attained value $L_k$ is the energy of the computed equilibrium at the maximiser of the linear programme, a stable state whose lowest tangent eigenvalue at the worst case is $1.9\times10^{-3}$; taking it as the energy minimiser, $U_k-L_k$ bounds the distance of $U_k$ from the true maximum, and we use the relative gap $(U_k-L_k)/|L_k|$ as the stopping criterion. The lower end is the minimum of a concave function over a polytope, a problem without a cheap certificate. Its value, the minimised set energy, is attained by an admissible law and load and is therefore an inner witness of the interval; that it is the global minimum is confirmed from three random starts, not certified. The certified statement is thus one-sided: no admissible law and load field gives an energy above $U_k$, and the admissible description found by the set energy shows that energies down to the lower end occur.

\begin{table}[t]
\centering\small
\caption{Hyperelastic constitutive set under $m$ independent dead-load patches. The lower end is attained by an admissible law and load (set energy); the upper end is certified. The last four columns give the number of witness solves after which the certified relative gap $(U_k-L_k)/|L_k|$ falls below the stated tolerance. Every case also uses one nominal solve (four load steps, 16 Newton iterations) and two set-energy solves; every witness and set-energy solve is warm-started from a computed state and takes one load step and five Newton iterations. The nominal energy is $-0.01372$.}\label{tab:hyper}
\begin{tabular}{rrrcccccc}
\toprule
& & & & & \multicolumn{4}{c}{witness solves to relative gap}\\
\cmidrule(l){6-9}
$n$ & $m$ & mesh & lower end, attained & upper end, certified & $10^{-2}$ & $10^{-3}$ & $10^{-4}$ & $10^{-6}$\\
\midrule
3 & 2 & $32\times16$ & $-0.020331$ & $-0.0088639$ & 2 & 2 & 2 & 2\\
12 & 2 & $32\times16$ & $-0.020425$ & $-0.0088246$ & 2 & 2 & 2 & 2\\
24 & 24 & $32\times16$ & $-0.022888$ & $-0.0081174$ & 4 & 6 & 8 & 10\\
24 & 80 & $32\times16$ & $-0.022888$ & $-0.0081166$ & 4 & 6 & 8 & 11\\
12 & 48 & $64\times32$ & $-0.022915$ & $-0.0081209$ & 4 & 6 & 8 & 11\\
24 & 160 & $64\times32$ & $-0.022915$ & $-0.0081208$ & 4 & 6 & 8 & 11\\
3 & 160 & $64\times32$ & $-0.022827$ & $-0.0081567$ & 4 & 6 & 8 & $>40^{\dagger}$\\
\bottomrule
\multicolumn{9}{l}{\footnotesize $^{\dagger}$The gap levels off at $1.7\times10^{-6}$, the accuracy of the linear programmes for this case.}
\end{tabular}
\end{table}

\begin{figure}[t]
\centering
\includegraphics[width=\textwidth]{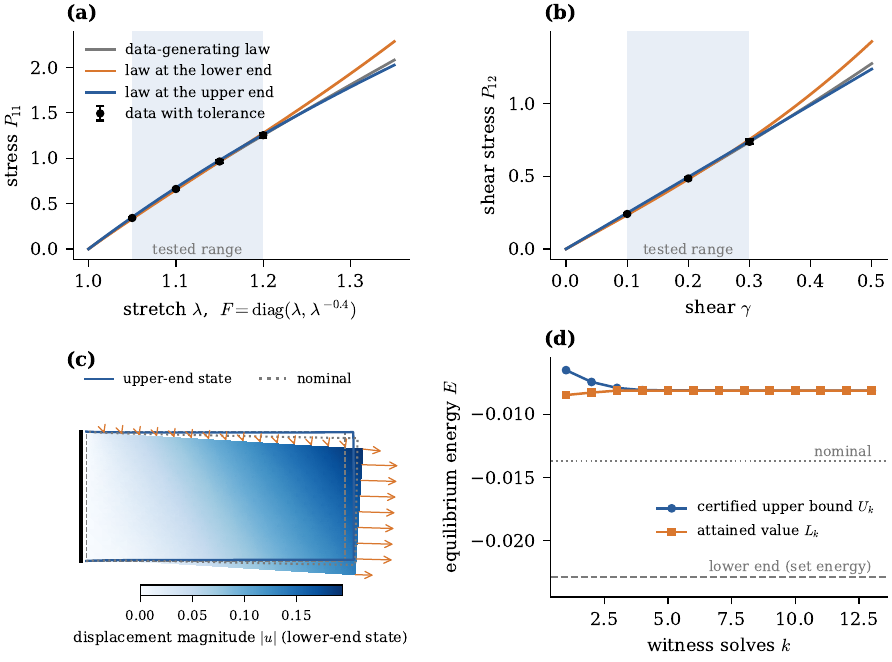}
\caption{Hyperelastic constitutive set with $n=24$ coefficients and $m=72$ load patches ($32\times16$ mesh). (a, b) The admissible set seen through the tests: stress responses of the data-generating law and of the laws attaining the two ends of the energy interval, in the stretch test $F=\operatorname{diag}(\lambda,\lambda^{-0.4})$ and in simple shear, with the data and their tolerances; the laws are indistinguishable in the tested ranges (shaded) and separate outside them. (c) Deformed plate at the lower end of the interval, coloured by displacement magnitude, with its load field (arrows), the deformed boundary of the upper-end state and of the nominal state, and the reference configuration (dashed). (d) Cutting-plane iteration of \cref{alg:setenergy}: certified upper bound $U_k$ and attained value $L_k$ against the number of witness solves, with the set-energy value and the nominal energy.}
\label{fig:hyper}
\end{figure}

\paragraph{Results.}
\Cref{tab:hyper} reports the intervals and their cost. A certified upper bound exists before any witness solve: the nominal state alone gives one, $10$--$20\%$ above the final value. The witness solves only tighten it, and the cost of tightening is the same in every case with distributed loads: four solves to a relative gap of $10^{-2}$, six to $10^{-3}$ and eight to $10^{-4}$, for $3$ to $24$ constitutive coefficients, $24$ to $160$ load patches and both meshes. With two load resultants the bound closes exactly after two witness solves. Including the nominal and set-energy solves, a certified interval at $0.1\%$ costs nine nonlinear solves, or $50$ Newton iterations, about three times the $16$ iterations of the nominal analysis alone. The interval widens from $[-0.0204,\,-0.0088]$ to $[-0.0229,\,-0.0081]$ as the load description goes from two resultants to distributed patches, which quantifies how much the resultant description understates the uncertainty. For the case $n=24$, $m=72$ of \cref{fig:hyper}, whose interval is $[-0.022888,\,-0.0081166]$, forty random admissible pairs give energies in $[-0.01597,\,-0.01143]$, well inside it, and no sampling scheme would have found its ends. \Cref{fig:hyper}(a, b) shows why the interval is wide although every admissible law reproduces the tests: the laws at the two ends agree with the data within tolerance in the tested ranges and differ beyond them, where the structure takes them, and each is combined with the load field that puts every patch at the end of its box that most increases or decreases the work of the loads.

\paragraph{What it establishes.}
Positivity of the strain-energy basis makes the equilibrium energy jointly concave in constitutive coefficients and load amplitudes, at finite strain. The cost of a certified bound is then governed by the convex geometry of the problem rather than by its dimension: the same number of equilibrium solves reaches a given relative accuracy from $3$ to $24$ constitutive coefficients and from $2$ to $160$ load patches. The upper end is certified; the lower end is attained, and its certification as a global minimum remains open. The same structure makes the extremes interpretable as admissible physical states.

\subsection{Contact plate: material and traction fields}\label{sec:case-contact}

\paragraph{Setting.}
A plane-strain plate $(0,2)\times(0,1)$, clamped on its left edge, rests on a rigid flat foundation under the bottom edge for $x\in[1,2]$, with initial gap $0.1$, and is loaded by a downward traction on its top edge; the model uses $80\times40$ P1 elements. The reading is the mean leftward displacement of the top tenth of the right edge, of order $2\times10^{-2}$. The elasticity tensor is $\mu(x)C_0$, with $C_0$ the small-strain tangent of a neo-Hookean law. The contact set changes across the admissible set, which is the usual source of combinatorial complexity.

\paragraph{Patch moduli and load amplitudes.}
With $32$ patch moduli in $[0.8,1.2]$ and ten load amplitudes, \cref{thm:dominance} certifies a corner as the exact maximiser over the full box, with first-order coefficients from the adjoint and the quadratic term from mutual compliances; with contact-work weights in the comparison it remains exact on boxes over which the contact set provably changes. \Cref{prop:contact} with field-independent witnesses and the elimination of \cref{cor:contact} covers $32$, $128$ and $512$ patch moduli, with every load amplitude varying, in one bound.

\begin{figure}[t]
\centering
\includegraphics[width=0.92\textwidth]{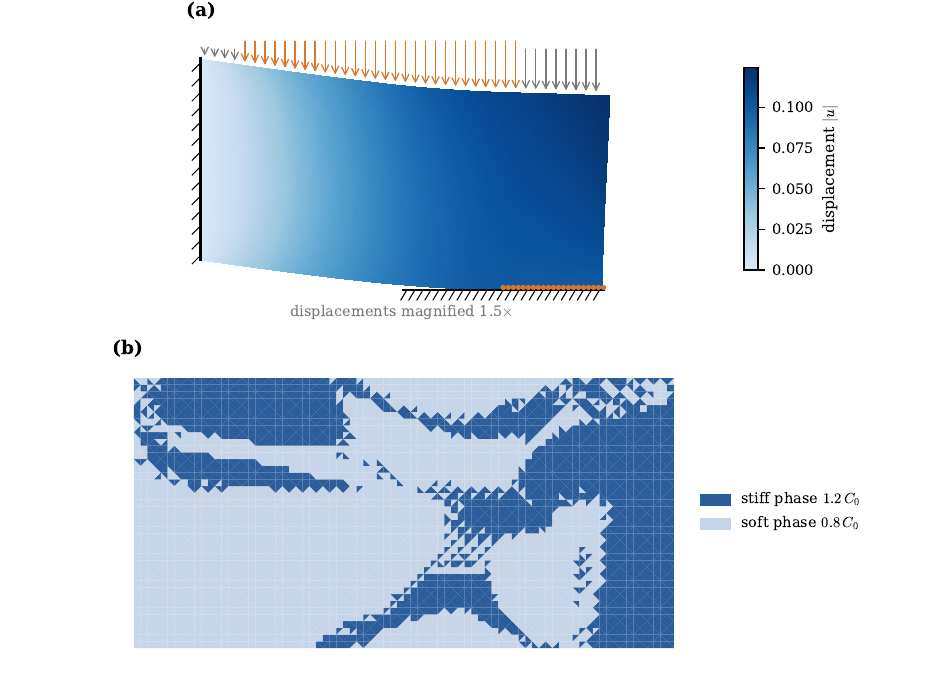}
\caption{Contact plate. (a) Deformed configuration (displacements magnified) of the attained extremal description, coloured by displacement magnitude, with the rigid foundation, the active contact points and the top traction, whose arrows mark segments at the upper bound $0.05$ (orange) and the lower bound $0.04$ (black). (b) The extremal material layout: the bang-bang selection between the stiff ($1.2C_0$) and soft ($0.8C_0$) phases that attains the maximum of the reading.}
\label{fig:contact}
\end{figure}

\paragraph{Every material field and every traction field.}
The admissible set is now enlarged to every measurable modulus field $0.8\le\mu\le1.2$ and every top traction field $t(x)$ with $0.04\le t\le0.05$, the latter represented on the 80 top elements, so that any subdivision into load patches is a subspace. The witnesses of \cref{prop:contact} are built at a reference corner load $t_c$ and perturbed linearly in the load, $\Sigma=\Sigma_0+\tau s_0C_0e(v)$, $H=H_0+\tau v$, $\xi=\xi_0+\tau\eta$, where $v$ solves the reference bang-bang medium with the $21$ active contact nodes clamped. The material is eliminated pointwise as in \cref{cor:contact}, the part of the bound linear in the load perturbation is maximised exactly by one adjoint, and the quadratic part is bounded entrywise. The witness feasibility margins on the contact constraints are $1.15\times10^{-2}$ and $1.51\times10^{-2}$. The certified bound is
\[
\sup_{\mu,\,t}\ q(u_{\mu,t})\ \le\ -0.019146752,
\]
composed of the field cap $-0.019442730$ at the reference load, a first-order load term $1.34\times10^{-4}$ and a quadratic term $1.62\times10^{-4}$. The value $-0.019648804$ is attained by a two-phase material with $512$ patches and a corner load whose sign pattern is the same for $10$, $20$, $40$ and $80$ load segments, and a joint ascent over intermediate materials and tractions attains $-0.019596821$. The certified interval end is thus within $2.6\%$ of the attained value, over an admissible set of infinite dimension in both material and load, while ten random admissible samples reach at most $-0.0265$. \Cref{fig:contact} shows the deformed plate, its contact points and the extremal material layout.

\paragraph{What it establishes.}
Contact does not obstruct certification. The reflected-load identity is exact whatever the active set, it pairs an equilibrated stress with a compatible displacement, and its pointwise convexity in the material removes the material dimension from the cost. A load perturbation of the same witnesses removes the load dimension as well: the cost is two variational inequality solves, one linear solve and one adjoint, independent of the number of material patches and of load segments.

\subsection{A perforated plate with hidden degradation}\label{sec:case-kirsch}

\begin{figure}[t]
\centering
\includegraphics[width=\textwidth]{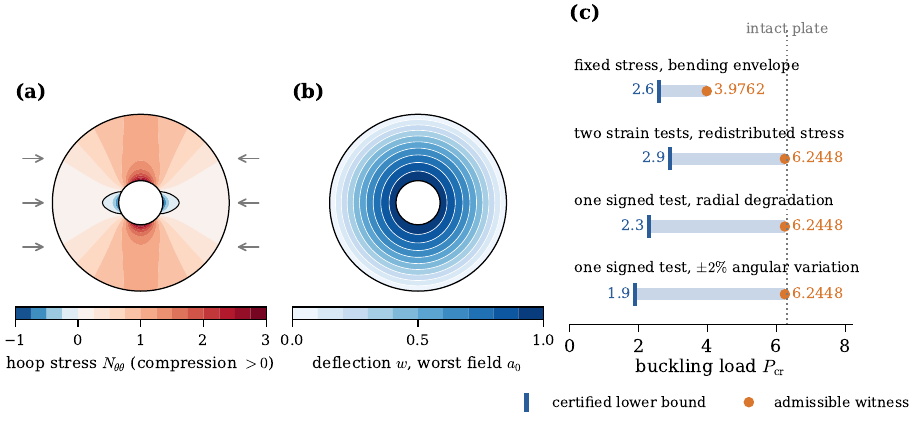}
\caption{Perforated plate. (a) Hoop membrane stress of the Kirsch field under uniaxial compression (arrows), compression positive: $3$ at the top and bottom of the hole and tension $1$ at its sides; the black line is the zero contour. (b) Critical deflection of the worst admissible bending field $a_0$, at $P_{\rm cr}=3.97625$. (c) Certified lower bounds and admissible witnesses for the four information settings of \cref{sec:case-kirsch}; the dotted line is the intact plate.}
\label{fig:kirsch}
\end{figure}

\paragraph{Setting.}
A Kirchhoff plate occupies the annulus $\tfrac14<r<1$, with zero deflection and free slope on the outer edge and a free hole, and carries the membrane stress of a uniaxial compression. In the coordinates $s=(4r)^{-2}$, $c=\cos2\theta$, the classical Kirsch field has components
\[
N_{rr}=\tfrac12\bigl[(1-s)+(1-4s+3s^2)c\bigr],\quad N_{\theta\theta}=\tfrac12\bigl[(1+s)-(1+3s^2)c\bigr],\quad N_{r\theta}=-\tfrac12(1+2s-3s^2)\sin2\theta ,
\]
which is equilibrated and traction-free at the hole. At the rim the hoop stress is $1-2\cos2\theta$: compressive with value $3$ and tensile with value $1$ (\cref{fig:kirsch}a), so the stress is signed and \cref{thm:static} does not apply to it directly. The bending modulus is degraded by a hidden field, and the target is the buckling load over every admissible degradation. Two admissible sets are considered: one in which the stress is held fixed, and one in which the degradation also redistributes the stress and is observed only through strain measurements.

\paragraph{Fixed stress, bending envelope.}
Admit every measurable $a$ with $a_0(r)=\tfrac12(1+s)\le a\le1$. The Lam\'e field $U=\operatorname{diag}(1-s,1+s)$ is equilibrated, positive and traction-free at the hole, and $M=\tfrac32U\succeq N$ is an equilibrated majorant with $M\preceq3aI$. Since $N_{\theta\theta}=3$ at the rim and $a\le1$, no majorant does better: $\chi^*=3$ for every field, and \cref{prop:majorant} with the disc barrier gives $P_{\rm cr}\ge\pi^2/12=0.8225$. \Cref{thm:signed} with $\beta=\tfrac34$, $p=\tfrac{13}{5}$ and a polynomial barrier, verified on the whole annulus by Bernstein subdivision in exact arithmetic, gives $P_{\rm cr}\ge2.6$. Because the stress is fixed, the worst field is $a_0$, and a rational trial deflection with exactly integrated energy gives $P_{\rm cr}(a_0)\le3.9762455549$, so that
\[
2.6\ \le\ \inf_aP_{\rm cr}(a)\ \le\ 3.9762456,
\]
a factor $1.53$; the intact plate has $6.3180$. A Ritz computation over all four parity sectors confirms the worst field at $3.976246$, with the lowest mode in the even cosine sector (\cref{fig:kirsch}b).

\paragraph{Redistributed stress from two strain measurements.}
Let a scalar field $0\le g\le1$ multiply the membrane and bending stiffness alike ($\nu=0$, $a=g$), frozen during two membrane tests and the subsequent buckling load. Test 0 applies an equibiaxial reference load and test 1 the uniaxial load; their compression-signed strains, transformed to stresses with the intact law, are $Q_0$ and $Q_1$, and the true stresses are $N_i=gQ_i$. The declared measurement bands are $0.97U\preceq Q_0\preceq1.03U$ and $|Q_1-K|_F\le0.11$, with $K$ the Kirsch field; no lower bound on $g$, no damage law and no parametrisation of the field are assumed. \Cref{cor:reference} with $\beta=\tfrac78$ and $p=2.9$, verified for every pair in the bands by the robust scalar reduction and Bernstein subdivision, gives $P_{\rm cr}\ge2.9$ for every admissible field. A physical witness is the layered field $g=\tfrac{19}{25}$ for $r<\tfrac12$ and $g=\tfrac45$ outside, whose two elastic states were solved exactly with layer-wise Airy functions; its strains lie in both bands, as proved in rational arithmetic, and its buckling load is $6.24479$. Hence $2.9\le\inf_gP_{\rm cr}\le6.2448$ (\cref{fig:kirsch}c).

\paragraph{What a single test and a weaker reference buy.}
With an absolute band of radius $0.06$ on the reference strain, together with a separately certified sign of $Q_0$, for instance from radial equilibrium, the bound $2.9$ persists; a layered specimen with $g=\tfrac45$ and $\tfrac{31}{40}$ belongs to this absolute class but violates the relative band, so the class is genuinely larger. Without the reference test, \cref{prop:average} produces a positive equilibrated reference from the signed test itself: the angular average of the measured stress is axisymmetric and equilibrated, and radial equilibrium fixes its sign. With the same signed band $|Q_1-K|_F\le0.11$, the averaged reference deviates from $U$ by at most $0.22$ when the degradation is radial and by at most $16/49<0.33$ when it varies by up to $\pm2\%$ about its ring mean; this gives $P_{\rm cr}\ge2.3$ and $P_{\rm cr}\ge1.9$, respectively, again with no floor on $g$. With exact data, the signed strain of one test identifies the degradation: equilibrium glues the constants across internal stress-rank curves and the outer traction fixes their common value. The certificates above do not need this identification.

\paragraph{What it establishes.}
A lower bound on a buckling load over every hidden degradation field follows from equilibrium, not from identification. The measured strains enter only through the equilibrated states they reveal, and a second load case, or a symmetry of the specimen, makes the unknown degradation cancel from the certificate. The comparison of the four settings prices the experiments: the reference test raises the certified load from $2.3$ to $2.9$, and angular control of the degradation is what a single test needs.

\subsection{Flexoelectric bilayer with instrument nuisance}\label{sec:case-flexo}

\paragraph{Setting.}
Size-dependent electromechanical readings of a nanoscale beam are confounded by the voltmeter's unknown gain and offset. The specimen is a clamped piezo-flexoelectric bilayer with finite surface skins~\cite{nanthakumar2017,zhuang2020,li2025b}, loaded by an end force. The reading is the signed voltage per unit force, in \textmu V/nN, at several beam heights between 400 and 50\,nm, through a channel with unknown positive gain $g$ and offset $z$, $r_h=g(y_h+e_h)+z$ with $|e_h|\le\eta$. The admissible set contains bulk and surface material descriptions, studied here on a certified one-parameter compensation line between two endpoint materials A and B, and the target is the response at a held-out size: a disclosed 100\,nm proxy is used for design, and one further size is kept sealed for a blind test. By \cref{prop:gain}, no number of size readings identifies the intrinsic coupling scale without an independent electrical reference, so the correct observable is invariant under the nuisance.

\begin{proposition}[Exact invariant interval]\label{prop:triple}
For ordered responses $y_a<y_b<y_c$, put $n=y_b-y_a$ and $d=y_c-y_a$, and assume both adjacent gaps exceed $2\eta$. The reading $R=(r_b-r_a)/(r_c-r_a)$ is independent of $g$ and $z$, and its exact range is $[(n-2\eta)/d,\ (n+2\eta)/d]$. Two descriptions can produce a common report if and only if their intervals overlap.
\end{proposition}
\begin{proof}
Gain and offset cancel in $R$. The partial derivatives of $R$ in $(e_a,e_b,e_c)$ have signs $(-,+,-)$, so the extremes are attained with $e_a=e_c=\mp\eta$ and $e_b=\pm\eta$; then the denominator is unchanged and the numerator moves by $\pm2\eta$. If two invariant intervals overlap, a positive affine map carries one perturbed triple to the other, so the raw reports coincide.
\end{proof}

\begin{figure}[t]
\centering
\includegraphics[width=0.55\textwidth]{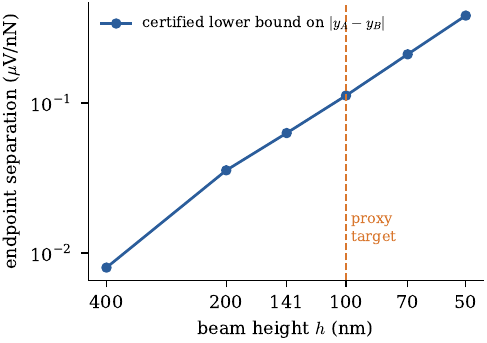}
\caption{Certified lower bound on the separation between the voltage-per-force responses of the two endpoint materials, against beam height. The separation grows rapidly at small sizes, which is where invariant readings carry information about the held-out response.}
\label{fig:flexo}
\end{figure}

\paragraph{Designs and their limits.}
One unknown gain requires at least two positive readings, and a gain together with an offset at least three. With the offset removed independently, the pair $200/50$\,nm at $90$\,ppm relative error certifies the proxy with worst-case width at most $0.0979$\,\textmu V/nN; with gain and offset, the triple $400/141/50$\,nm at an input error of $0.002$\,\textmu V/nN gives at most $0.0983$\,\textmu V/nN. At an input error of $0.05$\,\textmu V/nN, the two endpoint materials can match all five sizes of the design menu after gain and offset, so no design from that menu certifies the target; this is an instrument requirement, derived before any physical test. \Cref{fig:flexo} shows why the small sizes carry the information: the certified separation between the endpoint materials grows by a factor of about 50 from 400 to 50\,nm. In a separate positive-energy piezo-flexoelectric sectional model, two signed size readings do not determine a third, three are locally necessary and sufficient, and four determine the whole rational size-response function.

\paragraph{What it establishes.}
The instrument belongs to the admissible set. Its symmetry decides which observables are meaningful, and the certified widths become precision requirements for the instrument. A negative result is as useful as a positive one when it is derived before the experiment.

\begin{table}[p]
\centering\footnotesize
\caption{Dimension of the admissible set and cost of certification in the case studies. ``Nominal dimension'' counts the uncertain variables of the admissible set; $\infty$ denotes every measurable field in a class. ``Mechanics structure'' is the property that removes the dimension from the cost. All certificates hold over the whole admissible set stated.}\label{tab:cases}
\setlength{\tabcolsep}{4pt}\renewcommand{\arraystretch}{1.15}
\begin{tabularx}{\textwidth}{>{\raggedright\arraybackslash}p{2.1cm}>{\raggedright\arraybackslash}p{2.35cm}>{\raggedright\arraybackslash}p{1.25cm}>{\raggedright\arraybackslash}p{2.6cm}>{\raggedright\arraybackslash}X>{\raggedright\arraybackslash}p{2.15cm}}
\toprule
Problem, quantity & Admissible uncertainty & Nominal dimension & Mechanics structure & Certificate and its cost & Dependence on the dimension\\
\midrule
Restrained strip, buckling temperature (\S\ref{sec:case-strip}) & modulus field with contrast and mean constraints & $\infty$ & Stieltjes structure of the warm compliance (positivity in load) & $N$ readings; sharp rates $\Theta(\delta^2/N^2)$ cold, $e^{-2N\log N+O(N)}$ warm; joint cold--warm certificate & none: no field discretisation\\ \addlinespace
Thermoelastic plate, buckling temperature (\S\ref{sec:case-plate}) & modulus field controlling bending and redistributed prestress & 256 or $\infty$ & signed redistribution bound with correlated certificates & nominal modes and membrane responses; continuum bound $\ge0.817$; two bulk readings tighten it & none: same bound for 256 moduli and every measurable field\\ \addlinespace
Laminated shell, axial buckling load (\S\ref{sec:case-shell}) & every laminate in a stiffness box & grows with plies & span of activated modal sensitivities (three quartic forms) & 6, 10 or 15 modal readings; threshold decided by 5 & none: independent of ply number and thickness\\ \addlinespace
StVK plate, branch, critical stretch, fold load (\S\ref{sec:case-stvk}) & element moduli and two dead-load amplitudes & 128 or 288 (\cref{tab:branch}) & positive compatible tangent; certified fold curvature & validated branch enclosure per chart; validated fold & not established: certifiable radius shrinks like $1/\log n$ for rough fields\\ \addlinespace
Hyperelastic set, equilibrium energy (\S\ref{sec:case-hyper}) & 3--24 constitutive coefficients from data; 2--160 load patches & 5--184 & joint concavity of the reduced energy (positivity) & upper bound from the nominal state alone; 9 nonlinear solves to $10^{-3}$ relative gap, 11 to $10^{-4}$; lower end attained & none over the tested range\\ \addlinespace
Contact plate, local displacement (\S\ref{sec:case-contact}) & every material field and every traction field in a band & $\infty+\infty$ & compatible and equilibrated witness pair, pointwise convex in the material & 2 variational-inequality solves, 1 linear solve, 1 adjoint & none\\ \addlinespace
Perforated plate, buckling load (\S\ref{sec:case-kirsch}) & every hidden degradation field, strain bands & $\infty$ & equilibrium: signed stress, reference-load cancellation & one barrier, verified in exact arithmetic; Ritz witness & none: no damage parametrisation\\ \addlinespace
Flexoelectric bilayer, held-out voltage (\S\ref{sec:case-flexo}) & compensation line; voltmeter gain and offset & small & invariance under the instrument nuisance & 2 or 3 readings & not a dimensionality example\\
\bottomrule
\end{tabularx}
\end{table}

\section{Discussion}\label{sec:discussion}

\paragraph{The core: two principles.}
The certificates of this paper look varied: corner solves, field elimination, cutting planes, branch enclosures, rates for critical loads, barriers for buckling over hidden damage. They rest on two principles. Positivity of the energy makes every reduced energy concave in the material and the load and every collocated compliance a Herglotz function; this yields the order and corner results, the set energy and its cutting planes, the elimination of whole material fields and, on the load slice, the Stieltjes structure behind the warm rates and the joint cold--warm certificate. Equilibrium supplies what positivity cannot, a lower bound on a critical load over every hidden degradation field, and it is equally the reason why measured strains certify without identification. In each case a witness lives in compatible fields and a certificate in equilibrated fields, so that the gap between the two ends of a certified interval is a duality gap of mechanics. This is the structure of the kinematic and static theorems of limit analysis~\cite{drucker1952}, of complementary-energy output bounds~\cite{paraschivoiu1997,ladeveze2005} and of the analytic method for composite bounds~\cite{bergman1978,milton2002}, which appear here as special cases or slices of one framework. What ASP adds is that the admissible set ranges over the physical descriptions themselves, so that the same duality certifies predictions, prices experiments and bounds their rates.

\paragraph{Certification without enumeration.}
The introduction asked when a prediction can be certified over a high- or infinite-dimensional admissible set at a cost independent of its dimension. The answer is: whenever the mechanics supplies concavity in the uncertain variables, a certified order, a witness pair whose bound is pointwise convex in the material, an equilibrated stress paired with a barrier, or a reading whose variational type gives an exact comparison. \Cref{tab:cases} collects the evidence. In five of the eight case studies the cost of the certificate is independent of the dimension of the admissible set, which ranges up to whole material, traction and degradation fields; in the hyperelastic example it is the same over $5$ to $184$ variables (nine nonlinear solves for a relative gap of $10^{-3}$), and in the contact example it is two variational-inequality solves, one linear solve and one adjoint for every material field together with every traction field in a band. The StVK plate is the case where this is not established: for rough fields the certifiable radius of a branch enclosure shrinks under mesh refinement. The structures that remove the dimension are specific and checkable: joint concavity from positivity, a certified order, a witness pair whose bound is pointwise convex in the material, equilibrated stresses with a barrier, and the span of activated sensitivities. Where none of them is available the problem may be genuinely hard; the exact certification of shielding networks encodes combinatorial problems. Where the structures break, through shielding, competing channels or signed readings, the obstruction is itself a mechanical statement, and correlated certificates such as the redistribution bound or the reference-load rule recover tractability in the cases treated here.

\paragraph{Information and rates.}
What an experiment can certify is decided by the span of target sensitivities over every mode the admissible set can activate, the fibres of the measurement map, the growth of the critical mode, the symmetries shared by description and instrument, the structure that couples different data sources, and the channels that cross a change of active set. For a critical load the rate is a property of the experiment: cold characterisation gives $\Theta(\delta^2/N^2)$, warm collocated readings give $\exp[-\Theta(N\log N)]$ with the Weyl exponent setting the coefficient, folds give geometric or doubly exponential rates depending on the controlled variable, and finite precision sets a floor that no number of readings removes. The comparison with eigenvalue complexity is instructive. Point samples of a smooth potential determine the first Sturm--Liouville eigenvalue to accuracy $\eta$ with $\Theta(\eta^{-1/2})$ samples~\cite{pw2005}, whereas a quantum algorithm needs only $O(\log(1/\eta))$ queries~\cite{bessen2006}. The cold count of \cref{thm:cold}, $N\asymp\delta\eta^{-1/2}$, has the classical exponent, and the warm count, $N\sim\log(1/\eta)/(2\log\log(1/\eta))$, is logarithmic, with classical, scalar and static readings: changing what is measured changes the complexity class of the prediction.

\paragraph{Scope.}
Every guarantee is relative to a declared admissible set; physics outside the set is not covered, and an empty compatible set is an output that refutes the declared class. The intervals are worst-case statements and carry no probability; they can be combined with probabilistic reasoning but do not need it. Certificates on finite-element spaces hold for those spaces, and continuum statements are made only where the argument is mesh-independent: field elimination, the static and signed buckling certificates, the continuum plate bounds, and the strip and Navier theorems. The StVK fold loads change by about $30\%$ between the $4\times4$ and $16\times16$ meshes, so discrete certificates must not be read as continuum certificates. The lower end of the hyperelastic interval is attained but not certified as the global minimum of a concave function over a polytope; it is confirmed by restarts. The examples are idealised specimens with synthetic data, chosen so that every certificate can be checked independently; the measurement bands of the perforated plate in particular are declared, not derived from an imaging procedure. Application to a real specimen requires such bands to be established by calibrated metrology.

\paragraph{Relation to classical theory.}
Many ingredients are classical: optimal recovery and information-based complexity~\cite{micchelli1977,traub1988}, support functions and minimax theorems, complementary-energy bounds~\cite{paraschivoiu1997,ladeveze2005}, limit analysis~\cite{drucker1952}, the analytic method for composites~\cite{bergman1978,milton2002}, validated numerics~\cite{rump2010,nakao2019}, inverse spectral theory of strings~\cite{kackrein1974,poschel1987,hryniv2006}, multipoint Pad\'e approximation~\cite{gonchar1978}, secant-type zero finding~\cite{traub1964,kung1974,sikorski2001}, and the Southwell and vibration-correlation methods~\cite{southwell1932,ariaratnam1961,abramovich2021}. Equilibrium-based identification of damage from full-field measurements is also established~\cite{claire2004}; here equilibrium is used as an admissibility constraint for a certified prediction, not to select a damage field. The contribution of this paper is the organisation of these tools around the two principles into a theory of certified prediction and experiment value whose objects are mechanical, together with the specific results: the joint concavity and Herglotz structure in material and load, the static and signed buckling certificates with reference-load cancellation, the joint cold--warm certificate, the two switch channels, the redistribution bound, the activation and threshold results for shells, the growth-order law, the cold and warm rates with physical adaptive lower bounds, the fold rates, and the case-study certificates.

\paragraph{Open questions.}
Several questions remain open. For clamped plates and natural loads, a physical lower bound matching \cref{prop:weyl} and the exact logarithmic coefficient for the Navier square are not known, nor is the sharp joint dependence of warm rates on budget, meter error and contrast. At finite strain, branch and fold certificates over the full measurable material class, built from stretch floors and current-configuration stress control, and the continuum fold of the StVK plate are open, as are certification strategies for admissible sets that contain both a pitchfork and a fold. For hidden degradation, the reference-load certificate extends to anisotropic laminates and to phase-field damage once the degradation multiplies membrane and bending stiffness through a common field; without that common field, or with residual stiffness tending to zero under dead prestress, the energy budget alone gives no certificate, and the role of equilibrium in closing this gap deserves a systematic treatment. Whether the worst signed one-test problem without angular control has a positive certified buckling load is open. For multiphysics, the full bulk and surface flexoelectric set beyond the compensation line needs a physically calibrated electrical reference. Above all, the framework needs blind tests on fabricated specimens with prediction intervals fixed before the target is measured: the sealed flexoelectric size, a withheld buckling onset for a graded plate, and a perforated laminate with measured strain fields.

\section{Conclusions}\label{sec:conclusions}

Admissible-set physics computes what the evidence supports without selecting a model. The admissible set of physical descriptions is kept whole; a prediction is the exact range of the target over the compatible descriptions, bounded by witnesses and certificates; and an experiment is valued by the largest target difference it leaves unresolved. Its admissible sets include fields, loads, boundary data, prestress, contact and instruments, and its certificates are generated by mechanics.

Two principles make it tractable. Positivity of the energy makes reduced energies jointly concave in material and load, makes collocated compliances Herglotz functions, and places witnesses in compatible fields; equilibrium places certificates in equilibrated fields and bounds buckling loads over every hidden degradation field. Together they remove the number of uncertain variables from the cost of a certificate, as the hyperelastic constitutive set under up to $160$ load patches and the contact plate over every material and traction field show. The same structure decides what an experiment can certify and how fast: cold characterisation certifies a critical load algebraically and warm probing factorially; cold and warm data combine through one Schur complement into a certificate narrower than either alone; and information crosses a contact switch only through an informative reaction or a constitutive link. Strain measurements certify the buckling load of a perforated plate over every hidden degradation field without identifying it, and a second load case is what makes the degradation cancel.

Every certified number was confirmed by an independent computation. The practical message for computational mechanics is that validation can be computed: not as agreement of one model with data, but as a certified statement about every description the data admit, together with a quantitative choice of the next experiment.

\section*{CRediT authorship contribution statement}
\textbf{Altaf Ahmad Lone:} Conceptualization, Methodology, Software, Validation, Formal analysis, Investigation, Writing -- original draft, Visualization.
\textbf{R.\,T.\ Durai Prabhakaran:} Supervision, Writing -- review \& editing.
\textbf{Xiaoying Zhuang:} Supervision, Writing -- review \& editing.
\textbf{Timon Rabczuk:} Conceptualization, Methodology, Supervision, Writing -- review \& editing.

\section*{Declaration of competing interest}
The authors declare that they have no known competing financial interests or personal relationships that could have appeared to influence the work reported in this paper.

\section*{Data availability}
The code and data that support the findings of this study are available from the corresponding author on request.

\appendix
\counterwithin*{equation}{section}
\titleformat{\section}{\normalfont\bfseries}{Appendix \thesection.}{0.5em}{}
\renewcommand{\thesubsection}{\Alph{section}.\arabic{subsection}}
\renewcommand{\theequation}{\Alph{section}.\arabic{equation}}
\section{Proofs}\label{app:proofs}

\subsection{Robust form of the reference-load certificate (\cref{cor:reference})}\label{app:robust}

Let $U\succeq0$ be a known positive field and suppose the reference band is relative, $(1-\eta_0)U\preceq Q_0\preceq(1+\eta_0)U$, and the signed band absolute, $|Q_1-K|_F\le\eta_1$. Put
\[
L=-U:D^2h,\qquad F_H=\bigl|U^{1/2}D^2h\,U^{1/2}\bigr|_F^2,\qquad W=|K+\beta U|_F^2 .
\]
Writing $Q_0-U=U^{1/2}EU^{1/2}$ with $\|E\|_{\rm op}\le\eta_0$, the trace pairing is bounded by $\eta_0$ times the nuclear norm of $U^{1/2}D^2hU^{1/2}$, which is at most $\sqrt2$ times its Frobenius norm in two dimensions; hence $-Q_0:D^2h\ge L-\eta_0\sqrt{2F_H}$. Diagonalising $U$ gives $|Q_0-U|_F\le\eta_0|U|_F$, so $|Q_1+\beta Q_0|_F\le\sqrt W+\eta_1+\beta\eta_0|U|_F$. Condition \eqref{eq:reference} therefore holds for every pair in the bands if, pointwise,
\begin{equation}\label{eq:robust}
L\ \ge\ \eta_0\sqrt{2F_H}+\frac{p}{4\beta k}\bigl(\sqrt W+\eta_1+\beta\eta_0|U|_F\bigr)^2h .
\end{equation}
For the Lam\'e field of \cref{sec:case-kirsch}, $|U|_F\le2$. Multiplying \eqref{eq:robust} by a positive power of $r$ and squaring the radicals after isolating them gives polynomial inequalities on the annulus in the variables $(r^2,\cos2\theta)$, which are verified by Bernstein subdivision in rational arithmetic. With an absolute reference band $|Q_0-U|_F\le\eta_0$ and a separately certified sign $Q_0\succeq0$, the first term on the right of \eqref{eq:robust} is replaced by $\eta_0|D^2h|_F$ and $\beta\eta_0|U|_F$ by $\beta\eta_0$.

\subsection{Ring averaging (\cref{prop:average}) on the annulus}

For a stress $T$ equilibrated on the annulus with zero traction on the hole, the angular averages of its polar components, $\bar T_{rr}(r)$ and $\bar T_{\theta\theta}(r)$, satisfy $(r\bar T_{rr})'=\bar T_{\theta\theta}$ with $\bar T_{rr}(\tfrac14)=0$, and the averaged shear vanishes. Hence $\bar T_{\theta\theta}\ge0$ on $(\tfrac14,1)$ implies $\bar T_{rr}\ge0$, and the averaged field is a positive equilibrated reference whenever its hoop component is. With the degradation varying by at most a fraction $\alpha$ about its ring mean and an absolute strain band $\eta$, the averaged measured stress differs from the averaged reference by at most $(2\eta+5\alpha)/(1-\alpha)$ in Frobenius norm, which enters \eqref{eq:robust} in place of the relative band.

Throughout this appendix, $s(a)=1/P(a)$ denotes the largest eigenvalue of the compact operator associated with the string, characterised by
\begin{equation}\label{eq:rayleigh}
s(a)=\sup_{0\ne z\in H^1_0(0,1)}\frac{\int_0^1a z^2}{\int_0^1(z')^2}.
\end{equation}
Being a supremum of linear functionals of $a$, $s$ is convex. Let $z_a$ be the maximiser normalised by $\int(z_a')^2=1$. Then $s(b)\ge s(a)+\int(b-a)z_a^2$ for all $a,b$. Let $z_0=\sqrt2\sin(\pi x)/\pi$ be the uniform-field mode, with $s_0=s(1)=\pi^{-2}$.

\subsection{Cold characterisation (\cref{thm:cold})}\label{app:cold}

\paragraph{Upper bound.}
Take $m$ cells $I_k$ of length $1/m$ with midpoints $x_k$. The reading plan consists of $\int az_0^2$, $\int_{I_k}a$ and $\int_{I_k}a\,(x-x_k)$, $k=1,\dots,m$, so $N=2m+1$. Each is a cold compliance $\int a\varphi^2$ (\cref{app:strip}), with $\varphi^2=z_0^2$, $\mathbf 1_{I_k}$ and $(x-x_k+\tfrac1{2m})\mathbf 1_{I_k}$, the last after subtracting a multiple of the cell reading.

Let $a,b\in\cK_\delta$ give the same reports, and put $h=a-b$. Then $\int hz_0^2=0$, and $h$ is orthogonal to every cellwise affine function. By convexity,
\[
\int hz_b^2\ \le\ s(a)-s(b)\ \le\ \int hz_a^2 .
\]
Write $\int hz_a^2=\int h\,(z_a^2-z_0^2-\pi_m)$, where $\pi_m$ is the cellwise affine interpolant of $z_a^2-z_0^2$. From $z_a''=-P_a a z_a$, the second derivative $(z_a^2-z_0^2)''=2[(z_a')^2-(z_0')^2]-2[P_aaz_a^2-P_0z_0^2]$ is bounded in $L^\infty$ by $C\delta$, since $\|z_a-z_0\|_{W^{1,\infty}}=O(\delta)$ and $|P_a-P_0|=O(\delta)$. The interpolation error is therefore at most $C\delta/(8m^2)$, and $|\int hz_a^2|\le2\delta\cdot C\delta/(8m^2)$. The same holds for $z_b$. Since $P=1/s$ with $s$ near $s_0$, $|P(a)-P(b)|\le C'\delta^2/m^2\le C''\delta^2/(N+1)^2$.

\paragraph{Lower bound.}
Let a policy issue affine readings $\ell_1,\dots,\ell_N$ of $a$, possibly adaptively. Run it on the reference $a=1$; its trace fixes the functionals. Any $b=1+\delta h$ with $\ell_i(h)=0$ for all $i$ reproduces the trace exactly, because the readings are affine.

Place $2(N+2)$ disjoint bumps $\phi_j(x)=\phi((x-x_j)/w)$ of width $w=1/(8(N+2))$ in $(\tfrac14,\tfrac34)$, where $z_0\ge c_0>0$, with $0\le\phi\le1$. Consider $h=\sum_jc_j\phi_j$ with $|c_j|\le1$ subject to the $N+2$ linear constraints $\ell_i(h)=0$, $\int h=0$ and $\int hz_0^2=0$. The feasible set is a nonempty polytope of dimension at least $N+2$. At a vertex, at least $N+2$ coefficients satisfy $|c_j|=1$.

Test $hz_0$ against $v=\sum_{|c_j|=1}c_j\psi_j$, where $\psi_j$ are hat functions of height $w$ on the supports of the saturated bumps. Then $\int hz_0v\ge c_1(N+2)w^2$ and $\|v'\|_2^2\le c_2(N+2)w$, so
\[
\|hz_0\|_{H^{-1}}^2\ \ge\ \frac{c_1^2(N+2)^2w^4}{c_2(N+2)w}=c_3(N+2)w^3\ \ge\ \frac{c_4}{(N+2)^2}.
\]

It remains to show that this norm controls the change of $s$, uniformly in $N$. Let $\varphi\in H^1_0$ solve $-\varphi''=hz_0-\gamma z_0''$, with $\gamma$ chosen so that $\int\varphi'z_0'=0$. Since $\int hz_0^2=0$, $\gamma=0$ and $\|\varphi'\|_2=\|hz_0\|_{H^{-1}}$. Take the trial function $z_0+\lambda\delta\varphi$ in \eqref{eq:rayleigh}. Because $\int z_0\varphi=s_0\int z_0'\varphi'=0$, the Rayleigh quotient of $a=1+\delta h$ is at least
\[
s_0+\delta^2\bigl[2\lambda\|\varphi'\|_2^2-\lambda^2(s_0\|\varphi'\|_2^2-\|\varphi\|_2^2)\bigr]-\delta^3\lambda^2\|\varphi\|_2^2-O(\delta^4)\|\varphi'\|_2^2 .
\]
Since $\|\varphi\|_2^2\ge0$, the choice $\lambda=1/s_0$ makes the bracket at least $\pi^2\|\varphi'\|_2^2$. The remainders are at most $C\delta\cdot\delta^2\|\varphi'\|_2^2$, with $C$ independent of $N$ because $\|\varphi\|_\infty\le\|\varphi'\|_2$ and $|h|\le1$. Hence $s(1+\delta h)-s_0\ge(\pi^2-C\delta)\delta^2\|hz_0\|_{H^{-1}}^2\ge c\,\delta^2/(N+2)^2$ for $\delta\le\delta_0$, with $\delta_0$ independent of $N$. The pair $(1,1+\delta h)$ satisfies the hypothesis of \cref{lem:pairs}. \qed

\subsection{Warm probing (\cref{thm:warm})}\label{app:warm}

\paragraph{Upper bound.}
Write $C_a(T)=\int\dd\eta_a(s)/(1-Ts)$ with $\eta_a=\sum_jw_j^a\delta_{s_j^a}$ and $0<s_j^a\le s_1^a$. Suppose $a$ and $b$ give equal readings at distinct temperatures $T_1,\dots,T_N\in[0,A]$, and put $D(s)=\prod_i(1-T_is)$. Then $D>0$ on the supports.

For every polynomial $p$ of degree at most $N-1$, the partial-fraction expansion $p/D=\sum_ic_i/(1-T_is)$ shows
\[
\int\frac{p}{D}\dd\eta_a=\int\frac{p}{D}\dd\eta_b .
\]
Let $u=s_1^a\le v=s_1^b$ (the other case is symmetric), and let $t_2\ge t_3\ge\dots$ be the tail poles of $b$. With $k=\lfloor(N-2)/2\rfloor$, take
\[
p(s)=(s-u)\prod_{j=2}^{k+1}(s-t_j)^2 .
\]
On the support of $\eta_a$, which lies in $(0,u]$, $p\le0$, so the left side is nonpositive. On the right, the atom at $v$ contributes $w_1^b(v-u)\prod_j(v-t_j)^2/D(v)$. The cancelled atoms contribute nothing. The remaining atoms lie in $(0,t_{k+2}]$, where $|s-t_j|\le t_j$, and contribute at most $\sum_jw_j^b\prod_{j=2}^{k+1}t_j^2/\min D$ in absolute value. With visibility $w_1^b\ge w_*$, gap $v-t_j\ge g_*$, $\min D\ge(1-A/P_{\min})^N$ and $t_j\le D_W j^{-2}$,
\[
v-u\ \le\ \frac{C^N}{w_*g_*^{2k}}\prod_{j=2}^{k+1}\frac{D_W^2}{j^4}\ =\ \frac{C'^N}{((k+1)!)^4}.
\]
Since $k\approx N/2$, $\log(v-u)\le-2N\log N+O(N)$. The same bound holds for $|P(a)-P(b)|=|1/u-1/v|$. Replacing $j^{-2}$ by $j^{-\alpha}$, and allowing signed poles with $|s|$ in place of $s$ in the tail estimate, gives \cref{prop:weyl}.

\paragraph{Lower bound.}
In optical coordinates the string $-z''=Paz$ becomes a Schr\"odinger operator $-\psi''+q\psi=P\psi$ on $[0,L]$. Here $a=\rho^4$, $x=\int_0^y\rho^{-2}$ and $q=\rho''/\rho$, and $L$ is fixed by $\int_0^L\rho^{-2}=1$. The end-moment weights are $w_j=p^2\gamma_j/P_j^2$, with $p=\rho(0)$ and $\gamma_j$ the norming constants.

Fix a smooth reference field with a small, fixed asymmetry. Regular Gel'fand--Levitan theory~\cite{poschel1987,hryniv2006} realises any small perturbation of finitely many eigenvalues and norming constants of a smooth potential by a smooth potential. The construction then proceeds as follows.
\begin{enumerate}
\item Move $P_1$ by $d>0$ and $P_2$ so that $P_1P_2$ is fixed. This keeps the trace identity that fixes $L$, hence the physical length.
\item Correct the norming constants of the next $N$ tail modes by Lagrange interpolation, so that $\sum_jw_j/(1-T_i/P_j)$ is unchanged at every test temperature. The corrections are of size $d\cdot\exp[O(N)]$ times the reciprocal of the Cauchy determinant at the nodes, and stay admissible if $d\le\exp[-2N\log N-CN]$.
\item Restore the unit mean $\int a=1$, and with it the prestress, along a null direction of the readings, using an intermediate-value argument on the mass residual.
\end{enumerate}
For an adaptive policy, the reference is fixed before the test. The policy's temperatures are determined by the reference trace, and steps 1--3 are carried out for that trace. The alternative reproduces every reading and every stopping decision, and \cref{lem:pairs} applies. \qed

\subsection{Meter precision (\cref{thm:noise}): outline}

\paragraph{Lower bound.}
Interpolate with nodes at $0$ and at the $n-1$ Chebyshev roots transported to $[0,r]$, $r=A/P_0$. The nodal polynomial $B_n$ satisfies
\[
\sup_{[0,r]}\frac{|B_n|}{B_n(1)}=\frac{r}{\mathsf T_{n-1}(2/r-1)}\le2rQ^{n-1},\qquad Q=\frac{1-\sqrt{1-r}}{1+\sqrt{1-r}} .
\]
The residual identity of the interpolation shows that two admissible spectral data sets constructed as in \cref{app:warm} have compliance difference at most $(\sup|B_n|/B_n(1))$ times an $\exp[O(n\log n)]$ factor, uniformly over the \emph{whole} safe window. Choosing $n\approx E/(2\log E)$ makes this smaller than $\epsilon$, while the first-pole difference is $\epsilon\exp[cE/\log E]$. A mass correction keeps both fields admissible.

\paragraph{Upper bound.}
At the Chebyshev extrema of $[0,A]$, the error amplification of extrapolating to a pole at $z>A$ equals $\mathsf T_{N-1}(2z/A-1)$. Combined with the moment comparison of \cref{app:warm}, this gives a width of at most $\epsilon\,\Phi^{N}+C^N/((N/2)!)^4$, with $\Phi=\Phi(U;A)$. Optimising over $N$ gives the stated rate. \qed

\subsection{The Navier plate (\cref{thm:navier})}\label{app:navier}

\paragraph{Nominal state.}
On $U=\{u\in H^1(\Omega;\R^2):u\cdot n=0\text{ on }\partial\Omega\}$ the membrane equation at unit temperature is $\int\mu(e(u)-I):e(v)=0$. For $\mu=1$, $\int I:e(v)=\int\operatorname{div}v=0$, so $u=0$ and the prestress is $\Sigma_1=I$. The normalised sine modes $\psi_{m,n}=(2/\pi)\sin mx\sin ny$ diagonalise $B_1$ and $G_1$ with eigenvalues $p^2$ and $p=m^2+n^2$.

\paragraph{Material derivatives.}
For $h=q_j=\cos(2m_jx)\cos(2n_jy)$, let $g=-h/(4p_j)$, so $\Delta g=h$. Then $\nabla g\in U$, and $D^2g-hI$ is divergence-free with zero tangential traction on the sides, so the membrane derivative is $\nabla g$ and $\Sigma'[h]=hI-D^2g$. Its Fourier coefficient at the wave vector $k=(\pm2m_j,\pm2n_j)$ is a multiple of $I-kk^{\mathsf T}/|k|^2$, which annihilates $k$.

For the pressure modes $(m_j,n_j)=(3j,3j^2+1)$, a residue argument modulo 3 shows the following. The only modal product that reaches the tag $(2m_j,2n_j)$ is the self-product of mode $j$, whose two wave vectors both equal $k/2$; the nominal tag $(2,2)$ is reached only by the self-product of $(1,1)$. The prestress derivative therefore contributes nothing to these diagonal works. The bending term gives $\int q_j|D^2\psi_{m_j,n_j}|^2=p_j^2/4$, and the nominal deflection coefficient is $b_j/[p_j(p_j-T)]$. Hence
\[
DC_T[q_j]=-\frac{b_j^2}{4(p_j-T)^2},\qquad DP[q_0]=\tfrac12,\qquad DP[q_j]=0\quad(j\ge1).
\]
The same formulas hold for $\nu\in(-1,\tfrac12)$ after the rescaling $\mathbb C_\nu E=(1-\nu)E+\nu(\operatorname{tr}E)I$.

\paragraph{Uniform inverse.}
In Newton divided differences, the matching Jacobian in the directions $q_1,\dots,q_N$ has entries proportional to $(p_j-T_i)^{-2}$, a squared Cauchy matrix. By the Cauchy determinant and Borchardt's identity~\cite{singer2004}, replacing column $j$ by a point $z$ on a contour separated from the window changes the determinant by a ratio bounded by
\[
\prod_{\ell\ne j}\frac{|z-p_\ell|}{|p_j-p_\ell|}\ \prod_i\frac{p_j-T_i}{|z-T_i|}\ \max_i\frac{p_j-T_i}{|z-T_i|}\ \le\ \exp[CN\log(N+1)] .
\]
Contour integration then gives $\|J^{-1}\|\le\exp[CN\log(N+1)]$, uniformly in the temperatures, including coalescing ones.

\paragraph{Matching.}
Write $\mu=1+a\,q_0+\sum_jy_jq_j$ and solve the matching equations for $y$ by a contraction. With $a=c\,\delta/(K_N^2H_N^2)$, where $K_N$ bounds $\|J^{-1}\|$ and $H_N=\exp[O(N)]$ bounds the second derivatives, the matched field reproduces every reading. It satisfies the mean and contrast constraints and moves $P$ by at least $a/4$.

\paragraph{Upper bound and the denser family.}
The upper bound is \cref{prop:weyl} with $\alpha=1$, by a dyadic local-approximation count of the signed spectrum~\cite{birman1967}. With mode coordinates in $6S+4$, for a progression-free set $S$ of density $R^{1-o(1)}$~\cite{behrend1946}, the tag isolation persists and the eigenloads grow like $j^{1+o(1)}$. This reduces the inverse bound to $\exp[(1+o(1))N\log N]$ and gives the coefficient range $[1,2]$. \qed

\subsection{Smooth folds (\cref{thm:fold-smooth})}\label{app:fold}

\paragraph{Upper bounds.}
Use strictly increasing tests. From the last two readings, the secant $a_i=(k_{i-1}-k_i)/(x_i-x_{i-1})$ is the average curvature over the last interval. Every point between $x_i$ and any compatible fold lies within $k_{i-1}/m$ of that interval. Hölder continuity therefore brackets the curvature through the fold within $a_i\pm H(k_{i-1}/m)^\alpha$, clipped to $[m,M]$. Stepping by the lower reserve of this bracket gives the gap recurrences
\[
r_{i+1}\le Cr_ir_{i-1}^{\alpha/2}\quad\text{(force)},\qquad d_{i+1}\le Cd_id_{i-1}^{\alpha}\quad\text{(displacement)}.
\]
For $U_i=-\log(\cdot)$ these become $U_{i+1}\ge U_i+sU_{i-1}-C$. After a bounded number of geometric steps, comparison with $\beta^i$, $\beta^2=\beta+s$, gives the stated bases.

In the analytic case, matched readings create double zeros of $P-\tilde P$ at every tested displacement. The maximum principle gives $|p_*-\tilde p_*|\le C^{i+1}\prod_jd_j^2$, which leads to $U_{i+1}=2U_i$ (force) and $U_{i+1}=2U_i+U_{i-1}$ (displacement).

\paragraph{Lower bounds.}
Fix a quadratic reference $P_0=p_0+k_0x-c_0x^2/2$ with $m<c_0<M$, and run the policy on it. Two conservative perturbations match every reading.
\begin{itemize}
\item \emph{Future.} Subtract $h_f(x)=\eta(x-b)_+^{2+\alpha}/((1+\alpha)(2+\alpha))$, which matches all values, tangents and curvatures up to the leading point $b$.
\item \emph{Last interval.} Subtract $h_\ell(x)=\eta\ell^{2+\alpha}\psi((x-a)/\ell)$, with $\psi(t)=t^3(1-t)^2/2$ on $[0,1]$ and $(t-1)^2/2$ for $t\ge1$. This function is $C^2$ with $\psi''(1)=1$ and matches $P$ and $k$ at both ends of the last interval.
\end{itemize}
Both stay in the class for a fixed $\eta>0$. They move the fold by $Cd^{1+\alpha}$ and $Cd\ell^\alpha$ in displacement, and by $Cd^{2+\alpha}$ and $Cd^2\ell^\alpha$ in load. Tracking the two smallest gaps gives the reverse recurrences, hence the matching lower bases. When exact curvature is also read, only the future perturbation is admissible, and the bases become $1+\alpha/2$ and $1+\alpha$. \qed

\section{Model derivations}\label{app:models}

\subsection{Modal load of a laminated Donnell cylinder}\label{app:donnell}

\paragraph{Setting and normalisation.}
Take a cylinder of radius $R=1$ and thickness $h=\tau$, with axial coordinate $x$ and circumferential coordinate $y$. Shallow-shell (Donnell) kinematics are used. The laminate stiffnesses are written as $\tau A$, $\tau^2B$ and $\tau^3D$, with $A$, $B$, $D$ dimensionless and normalised by a reference modulus $E$. The resultant stiffness acting on the generalised strain $e=(\varepsilon,\kappa)$ is
\[
\mathsf K=\begin{pmatrix}\tau A&\tau^2B\\ \tau^2B^{\mathsf T}&\tau^3D\end{pmatrix}.
\]
For a lattice mode of wave vector $k=(k_x,k_y)$, write $k=|k|\,u$ with $|u|=1$, and define the radial scale $v=\tau|k|^4/k_x^2$. The modal load is the critical axial resultant normalised by $E\tau^2/R$.

\paragraph{Condensation.}
For the mode $w=\hat w\,e^{ik\cdot x}$ with in-plane amplitudes $(\hat u_x,\hat u_y)$, the Fourier amplitudes of the membrane strains and curvatures are
\[
\hat e=\mathsf G\hat U+\mathsf g_0\hat w,\qquad
\mathsf G\hat U=\bigl(ik_x\hat u_x,\ ik_y\hat u_y,\ i(k_y\hat u_x+k_x\hat u_y),0,0,0\bigr),\qquad
\mathsf g_0=\bigl(0,\ 1,\ 0,\ k_x^2,\ k_y^2,\ 2k_xk_y\bigr).
\]
The second entry of $\mathsf g_0$ is the hoop strain $w/R$. The work of the axial resultant $N$ is $N k_x^2|\hat w|^2$. Minimising the strain energy over the in-plane amplitudes gives
\[
N_{\rm cr}(k)=\frac{1}{k_x^2}\ \min_{\hat U}\ \overline{\hat e}^{\mathsf T}\mathsf K\,\hat e\quad(\hat w=1).
\]
The minimum is a Schur complement of $\mathsf K$. Its evaluation is simplest in the semi-inverted variables: membrane force $\hat N$ and curvature $\hat\kappa$. Membrane equilibrium $k^{\mathsf T}\hat N=0$ forces $\hat N=\varphi\,c$, with the Airy vector $c=(u_y^2,u_x^2,-u_xu_y)$. Compatibility of the membrane strains with the hoop term fixes $\varphi$. Put
\[
b=(u_x^2,u_y^2,2u_xu_y),\qquad S=c^{\mathsf T}A^{-1}c,\qquad H=c^{\mathsf T}A^{-1}Bb,\qquad F=b^{\mathsf T}(D-B^{\mathsf T}A^{-1}B)b .
\]
The bending energy then becomes $vF$ in the normalised load. The membrane energy, with the coupling-induced membrane strain $-A^{-1}B\kappa$ added to the hoop strain, becomes $(1+vH)^2/(vS)$. This gives \eqref{eq:donnell}:
\[
P(u,v)=vF(u)+\frac{\bigl(1+vH(u)\bigr)^2}{vS(u)} .
\]
The three terms are the bending energy of the reduced stiffness $D-B^{\mathsf T}A^{-1}B$, the stretching forced by the hoop strain, and its modification by extension--bending coupling. For an isotropic shell, $S=1-\nu^2$, $H=0$ and $F=1/[12(1-\nu^2)]$ for every $u$. Then $\min_vP=2\sqrt{F/S}=1/\sqrt{3(1-\nu^2)}$, the classical value.

\paragraph{Counts.}
A homogeneous quartic on the circle has five coefficients. A symmetric orthotropic laminate has $B=0$, so $H=0$, and $F$ and $S$ are even in each of $u_x$ and $u_y$: three coefficients each, six in total. A general symmetric laminate has $H=0$ and two full quartics: ten. A laminate with coupling has three: fifteen. These are the counts of \cref{cor:counts}. The forms depend only on the homogenised stiffnesses, not on the number of plies.

\paragraph{Verification.}
The minimisation over $\hat U$ was carried out numerically from $\mathsf K$, $\mathsf G$ and $\mathsf g_0$ as written above. It was done for 200 random positive laminates obtained by through-thickness integration, half of them with coupling, thickness ratios $\tau\in[10^{-4},10^{-1.5}]$ and random wave vectors. The maximum relative difference from \eqref{eq:donnell} is $7.7\times10^{-16}$.

\subsection{Restrained strip: readings in string form}\label{app:strip}

With $a=1/\mu$ and $\int a=1$ as in \cref{sec:rates-strip}, membrane equilibrium under uniform heating with the edges restrained gives the uniform axial force $\mu_{\rm h}=(\int a)^{-1}=1$ per unit temperature. The prestress is therefore identical for every field in $\cK_\delta$. The mean constraint is what makes this so: without it, the field would change the prestress as well as the bending stiffness.

\paragraph{Cold readings.}
For a load prescribed by its bending moment $\varphi$ at zero temperature, $\mu u''=\varphi$, so $u''=a\varphi$ and the work-conjugate compliance is
\[
C_\varphi=\int_0^1u''\varphi=\int_0^1a\,\varphi^2 .
\]
Every cold reading is thus a nonnegative linear functional of $a$. Differences of two cold readings span all affine functionals with bounded density, which is the class used in the lower bound of \cref{thm:cold}.

\paragraph{Warm readings.}
At temperature $T$, the end-moment problem $(\mu w'')''+Tw''=0$, $w(0)=w(1)=0$, $\mu w''(0)=1$, $\mu w''(1)=0$ becomes $z''+Taz=0$, $z(0)=1$, $z(1)=0$ for the moment $z=\mu w''$. The work-conjugate end rotation is $-w'(0)$. Integrating $w''=az$ twice with the support conditions and using $z''=-Taz$,
\[
-w'(0)=\int_0^1(1-x)\,a\,z\,\dd x=-\frac1T\int_0^1(1-x)z''\,\dd x=\frac{1+z'(0)}{T}=\frac{1-m(T)}{T},\qquad m(T)=-z'(0),
\]
where the last step integrates by parts and uses $z(0)=1$, $z(1)=0$. Expanding the resolvent in the $a$-normalised Dirichlet eigenfunctions $\phi_j$ gives the Stieltjes form \eqref{eq:stieltjes}, with weights $w_j=\phi_j'(0)^2/P_j^2$. All weights are positive, because $\phi_j'(0)\ne0$ for a Dirichlet eigenfunction.

\paragraph{Verification.}
\Cref{tab:strip-check} compares three independent evaluations of the warm compliance for a heterogeneous field. The first shoots on the string equation. The second solves the full fourth-order bending problem with cubic Hermite elements. The third sums \eqref{eq:stieltjes} over 40 poles. The first two share no code and no discretisation. The third differs from them by the omitted tail, as expected.

\section{Independent verification}\label{app:verification}

Every certified number in \cref{sec:cases} and every numerical illustration of \cref{sec:information,sec:rates} was checked by a computation that shares no code, discretisation or modelling shortcut with the computation that produced it. This is the second rule of \cref{sec:method-verify}. Agreement between computations that share an error source is not counted as verification. \Cref{tab:verification} lists the checks.

{\small
\begin{longtable}{>{\raggedright\arraybackslash}p{3.0cm}>{\raggedright\arraybackslash}p{3.7cm}>{\raggedright\arraybackslash}p{4.6cm}>{\raggedright\arraybackslash}p{2.6cm}}
\caption{Independent checks. ``Primary'' is the computation that produced the stated result; ``independent'' is the check, built separately.}\label{tab:verification}\\
\toprule
Result & Primary & Independent & Agreement\\
\midrule
\endfirsthead
\multicolumn{4}{l}{\small\itshape \Cref{tab:verification}, continued}\\
\toprule
Result & Primary & Independent & Agreement\\
\midrule
\endhead
\bottomrule
\endlastfoot
Donnell modal load \eqref{eq:donnell} & closed-form condensation & numerical condensation of the $3\times3$ Fourier system, 200 random laminates & $7.7\times10^{-16}$\\
Shell recovery, \cref{cor:counts} & linear recovery of quartic coefficients & critical load recomputed from recovered forms, $\xi=10^{-2}$--$10^{-5}$ & $4\times10^{-15}$\\
Threshold count, \cref{prop:threshold} & quartic positivity & direct minimisation over wave vectors, 1200 cases & 0 mismatches\\
Growth law, \cref{prop:growth} & asymptotic analysis & flat-minimum family, fitted exponent & $\rho^{4/3}$ observed\\
Strip compliance, \eqref{eq:stieltjes} & shooting on the string & cubic Hermite FE of the bending problem; 40-pole modal sum & $\le9\times10^{-6}$; tail $5.04\times10^{-3}$\\
Cold pairs, \cref{thm:cold} & construction of \cref{app:cold} & 40-digit transfer matrices for piecewise-constant strings & identical reports; drops in \cref{sec:case-strip}\\
Warm witness, \cref{thm:warm} & Gel'fand--Levitan construction ($N=5$) & readings recomputed by direct ODE solve & to working precision\\
Noise construction, \cref{thm:noise} & Chebyshev nodal identities & 50-digit evaluation & $10^{-45}$\\
Navier derivatives, \cref{thm:navier} & closed form & spectral Galerkin with membrane solve, finite differences & \cref{tab:navier}\\
Navier Jacobian bound & Borchardt identity & direct log-norm of the inverse, $N\le10$ & ratio to $N\log N$ decreasing\\
Sine-load limit, \cref{rem:sine} & second-order perturbation & independent eigensolver, $\delta\to0$ & $3.15823$ vs $3.158273$\\
Fold rates, \cref{thm:fold-bounded} & recurrence analysis & explicit adversarial pairs; noise-floor family & ratio $1$; floor exact\\
Tag isolation (Navier modes) & residue argument & exhaustive product check, 79 modes & 0 violations\\
StVK branch, \cref{tab:branch} & interval contraction & attained witness fields & widths within $7\%$\\
StVK hierarchy, \cref{tab:hierarchy} & exact formulas & Mellin computation (wedge); checkerboard quotient & $10^{-4}$; $-0.0435$\\
StVK fold, \cref{tab:fold} & validated bordered system & own P1 code: analytic tangent, bordered continuation, bisection on $dp/dx$ & all certified digits\\
StVK symmetry obstruction & reflection argument & lowest eigenvector parity and load overlap & $-1.000$; $10^{-16}$\\
Joint cold--warm certificate, \cref{prop:joint} & Schur root bound, continuum witnesses & own sine-Galerkin solver (600 modes, strip; $36^2$ modes, plate) & intervals reproduced\\
Switch channels, \cref{prop:switch} & complementarity formulas & 30-digit transfer matrices & reactions, lift-off loads to all digits\\
Hyperelastic set, \cref{tab:hyper} & set energy and cutting planes & cutting planes rebuilt with a separately written energy evaluator and an interior-point LP ($n=24$, $m=80$); 40 random admissible pairs, three random starts, tangent spectrum ($m=72$) & $-0.0081166$; inside interval; same set energy; $\lambda_{\min}=1.9\times10^{-3}$\\
Contact corner, \cref{sec:case-contact} & dominance test & exhaustive vertex enumeration (32 patches, 10 loads) & exact\\
Contact load field, \cref{sec:case-contact} & perturbed reflected-load witnesses, field and load elimination & separate evaluation of the witness bound from its definition at sampled materials and tractions: equilibrium, admissibility, complementarity, exact identity of \cref{prop:contact}; attained corners for 10--80 segments; joint primal ascent & equilibrium residual $10^{-12}$; identity to $10^{-10}$; $q\le B_C\le U$ in every sample; attained values below bound\\
Static certificates, \cref{thm:static,thm:signed} & proofs; Bernstein subdivision & own Cartesian Hessians on $500^2$--$700^2$ grids & residuals $\ge0.098$\\
Perforated plate loads, \cref{sec:case-kirsch} & rational trial deflections; layered Airy solution & own polar Ritz, four parity sectors; own $8\times8$ Airy system & $3.976246$, $6.318000$, $6.2447857$\\
Flexo invariant interval, \cref{prop:triple} & closed form & sampling of gain, offset and errors & interval attained\\
\end{longtable}}

All computations use double precision unless stated otherwise. Interval enclosures use outward rounding. The scripts were run in isolated environments with fixed inputs, and the numbers in the tables are reproduced from their output files.

\end{document}